\newcommand{\CombinedBuild}{}
\documentclass[12pt]{article}
\usepackage[letterpaper,margin=1in]{geometry}
\usepackage{amsmath,amssymb,amsthm}
\usepackage{newtxtext,newtxmath}
\usepackage{booktabs,graphicx,setspace,float}
\usepackage[authoryear,round]{natbib}
\usepackage[hidelinks]{hyperref}
\hypersetup{
  pdftitle={Text, Not Demand: Why Market Size Does Not Steer AI Progress across Languages},
  pdfauthor={Yukun Zhang, Ziting Yang},
  pdfsubject={Directed technical change in multilingual AI capability},
  pdfkeywords={directed technical change, induced innovation, market size, public goods, data, artificial intelligence, language models}
}
\usepackage{enumitem}
\usepackage{adjustbox}
\usepackage{titlesec}
\usepackage{xurl}
\usepackage{caption}
\usepackage[section]{placeins}

\titleformat{\section}{\normalfont\normalsize\scshape\centering}{\thesection.}{0.5em}{}
\titleformat{\subsection}{\normalfont\normalsize\itshape}{\thesubsection.}{0.5em}{}
\titleformat{\subsubsection}[runin]{\normalfont\normalsize\itshape}{\thesubsubsection.}{0.5em}{}[.---]
\titlespacing*{\section}{0pt}{2.0ex plus 1ex}{1.0ex}
\titlespacing*{\subsection}{0pt}{1.6ex plus 1ex}{0.6ex}
\renewcommand{\thesection}{\Roman{section}}
\renewcommand{\thesubsection}{\Alph{subsection}}
\renewcommand{\thesubsubsection}{\arabic{subsubsection}}
\makeatletter
\renewcommand{\p@subsection}{\thesection.}
\makeatother

\DeclareCaptionLabelSeparator{aerdash}{---}
\newcommand{\tabnote}[1]{\par\vspace{3pt}\begin{minipage}{\linewidth}\footnotesize\setstretch{1.0}\textit{Notes:} #1\end{minipage}}
\newcommand{\tabsource}[1]{\par\vspace{1pt}\begin{minipage}{\linewidth}\footnotesize\setstretch{1.0}\textit{Sources:} #1\end{minipage}}

\graphicspath{{figures/}}

\newcommand{\nModels}{113}
\newcommand{\nLangs}{16}
\newcommand{\nLabs}{27}
\newcommand{\relStart}{July 2024}
\newcommand{\relEnd}{March 2026}

\newcommand{\homeP}{0.120}

\newcommand{\bCoding}{0.054}
\newcommand{\bCodingP}{0.888}

\newcommand{\orShareFirst}{10.3}
\newcommand{\orShareLate}{45.5}

\newcommand{\nFamilies}{90}
\newcommand{\riCCp}{$<$0.001}

\newcommand{\loloCCmin}{$-$0.325}
\newcommand{\loloCCmax}{$-$0.272}

\newcommand{\csCCeighteen}{$-$0.309}

\newcommand{\csWikiFifteen}{$-$0.264}

\newcommand{\homeZhLang}{$-$0.066}

\newcommand{\homeZhCtrl}{$-$0.058}
\newcommand{\homeZhCtrlP}{0.136}

\newcommand{\nLangsX}{109}

\newcommand{\nModelsPIQA}{139}
\newcommand{\xCC}{$-$0.175}
\newcommand{\xSp}{0.048}

\newcommand{\deltaX}{0.057}

\newcommand{\dLag}{0.032}

\newcommand{\eVerif}{1.01}
\newcommand{\eAgentic}{0.791}
\newcommand{\eAll}{$-$0.284}

\newcommand{\tNat}{$-$0.218}
\newcommand{\tTr}{$-$0.224}
\newcommand{\tDiff}{$-$0.006}
\newcommand{\tDiffP}{0.880}
\newcommand{\sPiqaCC}{0.462}
\newcommand{\sPiqaSp}{$-$0.097}
\newcommand{\sAACC}{$-$0.261}

\newcommand{\gTarget}{0.063}
\newcommand{\gTargetCC}{0.076}

\newcommand{\nLines}{56}
\newcommand{\nModelsG}{150}

\newcommand{\wtpLo}{0.621}
\newcommand{\wtpHi}{1.43}

\newcommand{\sgNonweb}{$-$0.499}
\newcommand{\sgNonwebP}{0.074}

\newcommand{\wbBotBele}{$-$0.042}

\newcommand{\wbHumBele}{$-$0.152}
\newcommand{\wbBotTr}{$-$0.009}

\newcommand{\wbHumTr}{$-$0.139}
\newcommand{\wbBotBase}{0.012}

\newcommand{\wbHumBase}{$-$0.265}

\newcommand{\fdAll}{$-$0.087}

\newcommand{\stPost}{$-$0.020}
\newcommand{\stSe}{0.028}

\newcommand{\exRaw}{$-$0.131}
\newcommand{\exRawP}{0.008}
\newcommand{\exCtl}{$-$0.001}
\newcommand{\exCtlSe}{0.044}

\newcommand{\mdeGov}{0.079}

\newcommand{\mdeOpen}{0.030}

\newcommand{\nCommon}{61}
\newcommand{\mdeSp}{0.047}

\newcommand{\loSp}{0.015}
\newcommand{\loAi}{0.005}

\newcommand{\mdeCommonMax}{0.131}
\newcommand{\mdeCommonMin}{0.058}
\newcommand{\commonTextMin}{$-$0.256}
\newcommand{\commonTextMax}{$-$0.185}
\newcommand{\commonDemMin}{0.008}
\newcommand{\commonDemMax}{0.086}

\newcommand{\wRatioMed}{8.30}

\newcommand{\beSwMed}{16.1}
\newcommand{\beSwInc}{1.13}
\newcommand{\beHiMed}{5.44}
\newcommand{\beHiInc}{1.00}

\newcommand{\beZhMed}{0.10}
\newcommand{\beZhInc}{0.05}
\newcommand{\lossYoMed}{7.54}
\newcommand{\lossYoInc}{1.27}
\newcommand{\lossHiInc}{0.36}
\newcommand{\lossEsMed}{0.37}

\newcommand{\altBeSwBoth}{2.84}

\newcommand{\altBeHiBoth}{2.09}
\newcommand{\altBeZhAi}{0.90}
\newcommand{\altBeZhAiLo}{0.29}
\newcommand{\altBeZhBoth}{0.45}
\newcommand{\altSwZh}{167}
\newcommand{\altSwZhAi}{45}
\newcommand{\altSwZhBoth}{6.3}
\newcommand{\altHiZhBoth}{4.6}
\newcommand{\altZhShare}{1.59}
\newcommand{\altZhShareAi}{14.90}
\newcommand{\altMyShare}{0.00}
\newcommand{\altMyShareAi}{0.19}

\newcommand{\tOneAi}{0.060}
\newcommand{\tOneInc}{0.053}
\newcommand{\tOneWild}{$-$0.001}
\newcommand{\tOneArena}{$-$0.020}

\newcommand{\tmInMixAbs}{0.165}
\newcommand{\tmBAbs}{0.035}
\newcommand{\tmScratchAbs}{0.064}

\newcommand{\facD}{0.079}
\newcommand{\facDse}{0.038}
\newcommand{\facT}{$-$0.256}
\newcommand{\facShare}{75.0}
\newcommand{\conBefore}{$-$0.137}

\newcommand{\conAfter}{$-$0.180}

\newcommand{\aaPerLog}{$-$0.116}
\newcommand{\pqPerLog}{$-$0.058}
\newcommand{\thrTlo}{$-$0.200}
\newcommand{\thrThi}{$-$0.172}
\newcommand{\reasX}{$-$0.011}
\newcommand{\reasXse}{0.025}

\newcommand{\prPairs}{16}
\newcommand{\prAllAbs}{0.25}

\newcommand{\prBaseLvl}{$-$0.270}
\newcommand{\prBaseLvlSe}{0.067}
\newcommand{\prBaseLvlTw}{0.061}
\newcommand{\prBaseLvlPair}{0.033}
\newcommand{\prRel}{$-$0.003}
\newcommand{\prRelSe}{0.060}
\newcommand{\prRiP}{$<$0.001}

\newcommand{\prYbT}{0.674}
\newcommand{\prYbO}{0.878}
\newcommand{\prTokMed}{26.0}

\newcommand{\wpTok}{26.0}

\newcommand{\wpPct}{23.7}
\newcommand{\wpYoV}{2.44}
\newcommand{\wpEsV}{0.78}
\newcommand{\wpHiV}{1.14}

\newcommand{\orCat}{478}

\newcommand{\orRegPanel}{5}
\newcommand{\orRegPPM}{0.657}

\newcommand{\orWeeks}{178}

\newcommand{\orTokQuad}{2.38}

\newcommand{\arLangs}{12}
\newcommand{\arVotes}{135,634}

\newcommand{\arVal}{0.330}
\newcommand{\arValSe}{0.373}

\newcommand{\arCn}{0.204}
\newcommand{\arCnSe}{0.081}

\newcommand{\eraDemLo}{0.020}
\newcommand{\eraDemHi}{0.045}

\newcommand{\eraTxtLo}{$-$0.051}
\newcommand{\eraTxtHi}{$-$0.080}

\newcommand{\eraAAreas}{$-$0.026}

\newcommand{\dsCn}{$-$0.021}
\newcommand{\dsCnP}{0.91}

\newcommand{\dsCnLo}{$-$0.075}
\newcommand{\dsCnHi}{0.000}
\newcommand{\dsShFirst}{11}
\newcommand{\dsShLast}{55}

\newcommand{\dsC}{0.01}
\newcommand{\dsDelta}{0.048}

\newcommand{\dsLnT}{$-$0.005}
\newcommand{\dsLnTse}{0.011}
\newcommand{\dsLnRel}{$-$0.044}
\newcommand{\dsLnRelSe}{0.015}
\newcommand{\dsLnRelP}{0.022}
\newcommand{\dsDeltaMin}{0.048}
\newcommand{\dsDeltaMax}{0.138}

\newcommand{\exDem}{$-$0.036}
\newcommand{\exDemSe}{0.078}

\newcommand{\exDemSp}{0.218}

\newcommand{\exElas}{0.942}
\newcommand{\exElasSe}{0.072}
\newcommand{\exLines}{23}

\newcommand{\exCells}{299}

\newcommand{\dsDeltaHi}{0.098}
\newcommand{\dsChi}{0.3}

\newcommand{\exDemSpP}{0.056}

\newcommand{\predHinNewLo}{$-$0.13}
\newcommand{\predHinNewHi}{$-$0.04}

\newcommand{\supLo}{0.22}
\newcommand{\supHi}{42}

\newcommand{\drNoZh}{$-$0.045}

\newcommand{\drNoZhP}{0.073}

\newcommand{\drMainNoZh}{$-$0.264}
\newcommand{\drMainNoZhSe}{0.071}

\newcommand{\drMainPub}{$-$0.251}

\newcommand{\hfRel}{132}
\newcommand{\hfOrgs}{20}
\newcommand{\hfLangs}{151}

\newcommand{\hfTxt}{0.084}
\newcommand{\hfTxtSe}{0.019}
\newcommand{\hfDem}{0.040}
\newcommand{\hfDemSe}{0.013}

\newcommand{\hfDemAi}{0.050}
\newcommand{\hfDemAiSe}{0.018}

\newcommand{\hfQrel}{29}
\newcommand{\hfDlShare}{5.0}
\newcommand{\hfSelfN}{961}
\newcommand{\hfShare}{4.8}
\newcommand{\hfCohLo}{0.016}
\newcommand{\hfCohHi}{0.062}

\newcommand{\hfLinks}{8,646}

\newcommand{\hfDlBase}{3.5}
\newcommand{\hfMedT}{9}
\newcommand{\hfMedAll}{3}
\newcommand{\hfTgtN}{19,082}
\newcommand{\hfDerivN}{394,108}
\newcommand{\hfTgtLangs}{226}
\newcommand{\hfPpmlTxtAi}{0.265}
\newcommand{\hfPpmlTxtAiSe}{0.350}
\newcommand{\hfPpmlDem}{1.480}
\newcommand{\hfPpmlTxt}{0.772}
\newcommand{\hfNeed}{13,435}
\newcommand{\hfGot}{13,426}
\newcommand{\hfOk}{10,933}
\newcommand{\hfGated}{2,254}
\newcommand{\hfGone}{239}
\newcommand{\hfCovPct}{99.9}

\newcommand{\lyOrgRatioSp}{0.36}

\newcommand{\lyUsrRatioSp}{0.51}

\newcommand{\lyPubRatioSp}{0.28}

\newcommand{\lyComRatioSp}{0.39}

\newcommand{\lyPubRatioAi}{0.63}

\newcommand{\lyComRatioAi}{0.71}

\newcommand{\ocAuth}{7,635}
\newcommand{\ocOrgs}{953}
\newcommand{\ocN}{801}
\newcommand{\ocPublic}{121}
\newcommand{\ocCompany}{148}
\newcommand{\ocCommunity}{39}
\newcommand{\ocUnknown}{493}

\newcommand{\shPubDer}{4.3}
\newcommand{\shPubDl}{5.4}
\newcommand{\shComDer}{3.3}
\newcommand{\shComDl}{16.4}
\newcommand{\shUsrDer}{80.7}
\newcommand{\shUsrDl}{58.3}

\newcommand{\frPubEarlyN}{34}
\newcommand{\frPubEarlyLlMi}{30}
\newcommand{\frPubLateN}{23}
\newcommand{\frPubLateQwen}{13}

\newcommand{\hzPubSpTxt}{0.962}
\newcommand{\hzPubSpTxtSe}{0.218}
\newcommand{\hzPubSpDem}{0.193}
\newcommand{\hzPubSpDemSe}{0.226}

\newcommand{\hzPubSpN}{151}
\newcommand{\hzPubSpEv}{52}

\newcommand{\pubOrgsN}{119}
\newcommand{\pubCty}{43}
\newcommand{\pubTopTwentyShare}{81}

\newcommand{\tTwoSp}{$-$0.016}
\newcommand{\tTwoCC}{$-$0.308}

\newcommand{\wdBeSwLo}{5.17}
\newcommand{\wdBeSwIncLo}{0.36}
\newcommand{\wdBeHiLo}{1.75}
\newcommand{\wdBeHiIncLo}{0.32}
\newcommand{\wdBeZhLo}{0.03}
\newcommand{\wdBeZhIncLo}{0.02}
\newcommand{\blpAlpha}{0.186}
\newcommand{\blpAlphaSe}{0.076}

\newcommand{\blpIdxMean}{2.708}
\newcommand{\blpN}{15,390}
\newcommand{\blpT}{138}
\newcommand{\blpProducts}{448}
\newcommand{\blpWtpLo}{0.621}
\newcommand{\blpWtpHi}{1.43}
\newcommand{\blpLogAlpha}{0.190}
\newcommand{\blpLogAlphaSe}{0.076}
\newcommand{\tTwoCCAbs}{0.308}
\newcommand{\xCCAbs}{0.175}
\newcommand{\gEffectAbs}{0.178}
\newcommand{\homeAbs}{0.091}
\newcommand{\exImpliedAbs}{0.012}
\newcommand{\exImpliedHiAbs}{0.021}
\newcommand{\gImpliedAbs}{0.011}
\newcommand{\gImpliedFamAbs}{0.005}
\newcommand{\mCCAbs}{0.236}

\newcommand{\AuthorName}{Yukun Zhang and Ziting Yang}

\ifdefined\CombinedBuild
\newcommand{\oaref}[1]{\ref{#1}}
\newcommand{\mref}[1]{\ref{#1}}
\else
\newcommand{\xref}[2]{\ifcsname #1@#2\endcsname\csname #1@#2\endcsname\else\textbf{??}\fi}
\newcommand{\oaref}[1]{\xref{oa}{#1}}
\newcommand{\mref}[1]{\xref{mn}{#1}}
\InputIfFileExists{oa_labels}{}{}
\InputIfFileExists{main_labels}{}{}
\fi

\begin{document}

\ifdefined\CombinedBuild\else
\documentclass[12pt]{article}

\begin{document}
\fi

\begin{titlepage}
\renewcommand{\thefootnote}{\fnsymbol{footnote}}
\begin{singlespace}
\centering
{\large\textbf{Text, Not Demand: Why Market Size Does Not Steer\\AI Progress across Languages}}\\[1.5em]
{\normalsize Yukun Zhang}\\[0.1em]
{\normalsize\textit{The Chinese University of Hong Kong}}\\[0.1em]
{\normalsize 215010026@link.cuhk.edu.cn}\\[0.8em]
{\normalsize Ziting Yang}\\[0.1em]
{\normalsize\textit{Renmin University of China}}\\[0.1em]
{\normalsize yang.zt@ruc.edu.cn}\\[0.6em]
{\normalsize December 2026}\\[2.5em]
\end{singlespace}

\begin{minipage}{0.88\linewidth}
\setstretch{1.5}
\noindent Larger markets attract more innovation in many industries, but not in the languages in which AI models
improve, at least in the knowledge and comprehension that standard benchmarks measure. Across up to \nLangsX{} languages,
a model's error rate relative to English tracks the stock of human-written text in the language; holding text fixed, languages with more speakers, more AI users or more chatbot traffic do not
get better models. Continued pretraining on a language cuts its relative error by about a fifth, yet the training mixes
that developers disclose follow the existing stock of web text, and labs respond to demand only on margins that move
quality little. Government corpora and national adaptations of open models have reached few users. Because text is
nonrival across labs, it is underprovided in low-resource languages, and policy should pay both for new human text and
for its inclusion in widely used models.
\end{minipage}

\vspace{2em}
\begin{minipage}{0.88\linewidth}
\setstretch{1.2}
\end{minipage}
\end{titlepage}

\onehalfspacing
\setcounter{page}{1}
\setcounter{footnote}{0}

Economists have argued since \citet{hicks1932} and \citet{schmookler1966} that invention follows the market. The theory
of directed technical change formalizes the idea \citep{acemoglu2002}, and studies of pharmaceuticals
\citep{acemoglulinn2004,finkelstein2004,dubois2015}, energy \citep{popp2002} and agriculture \citep{moscona2023} find
that research effort moves toward larger markets. The same theory also gives a role to the cost of improvement, and in
some fields that cost depends on inputs that firms cannot easily buy \citep{aghion2019ai}.

Language models offer an unusually clean setting in which to weigh demand pull against the cost of improvement. On
the demand side, use is large, observed almost in real time and very uneven across languages; on the supply side,
models learn from written text, and the stock of text available differs across languages by orders of magnitude.
Public benchmarks score many models in many languages at once, mostly in multiple-choice form, so they measure
knowledge and comprehension rather than conversational style; within that scope, the direction of progress can be
observed directly. This paper asks whether the quality of AI in a language follows the market for it or the text available to
train it.

I assemble model-by-language scores from five benchmarks. Archived snapshots of the Artificial Analysis (AA)
multilingual index cover \nModels{} frontier models in \nLangs{} languages; published results from Global PIQA,
MMLU-ProX, Belebele and M-GATE extend the sample to \nLangsX{} languages and to models released from 2022 to 2026. The
outcome is a model's error rate in a language divided by its error rate in English. I relate it to predetermined
measures of text and to five measures of demand, ranging from the number of speakers to the language of real chatbot
conversations. I also use the languages each developer declares as supported, the training mixes that developers
disclose, three kinds of shocks to text, the adaptation of open models on Hugging Face, and demand estimates for
language-model APIs from a companion paper \citep{companion2026worth}, whose specification and estimates are reported
in Online Appendix~\oaref{app:blp}.

The quality of models follows text. A one-standard-deviation larger Common Crawl share lowers log relative error by
\tTwoCCAbs{} among frontier models and by \xCCAbs{} across \nLangsX{} languages. Once text is controlled for, the
coefficient on every demand measure is close to zero or positive, which is the wrong sign for demand pull. For speakers
and for AI users the confidence intervals exclude any effect in the direction of demand pull. The result holds on
natively written and on translated test items, with text measured before large language models existed, with a latent
demand factor, and among models released in 2025 and 2026.

Text matters because models learn a language from training on it. Several regional developers have taken an open model
(Llama, Gemma, Qwen or Mistral) and continued its pretraining on text in their own languages; SEA-LION, Sailor2 and Poro
2 are examples. In \prPairs{} such adapter--base pairs, the adapted model's relative error in the target language falls
by \prAllAbs{} log points, about a fifth, compared with its other languages, and related languages do not improve.
How much a model trains on each language, however, is set by the text that exists. In the training mixes that
developers disclose, a language's share rises almost one for one with its share of web text and does not rise with AI
use. Labs do react to demand in cheaper ways, such as the list of languages they declare as supported. These reactions
change quality little: through declared support, a standard deviation more demand lowers log relative error by at
most \gImpliedAbs{}, about a twentieth of the effect of text.

Public efforts to add text have not changed this. Millions of Wikipedia articles generated by bots are worth a small
fraction of human-written text. Releases of open web corpora, which repackage text that large labs already crawl, had
no effect. Government corpora for some forty languages had no measurable effect either, because only regional models
trained on them, and those models carry less than one token in a million on OpenRouter. Open weights made a cheaper
route possible. Communities now adapt released models to their languages, more often where there are more speakers, and
universities and public institutes in many countries do the same, since 2025 mostly with Qwen. But the first public
adaptation of a language comes earlier where there is more text, not where there is more demand, and adapted models are
downloaded about \hfDlBase{} percent as often as the base models they start from.

These results need three qualifications. Web text is itself the product of decades of economic and online activity by
a language's speakers, so market size can still raise AI quality indirectly, through the text it has already produced;
I take that inherited stock as given and estimate only the direct effect of current demand, leaving as a policy
question whether public action can substitute for this slow historical channel. The evidence on mechanisms, in turn,
comes mostly from open models, whose training data and adaptations can be observed, while closed frontier models enter
only through the cross-section. And the benchmarks themselves measure knowledge and comprehension, which depend mainly
on pretraining text, whereas human ratings of conversations also reward post-training alignment, style and instruction
following, margins on which labs do appear to respond to their home markets: Chinese developers' models are preferred
in Chinese conversations, although their benchmark advantage in Chinese is not significant. On the knowledge and
comprehension that the benchmarks measure, however, I find no sign that this kind of effort closes the gaps.

These gaps carry a real welfare cost. Combining the benchmark estimates with demand estimates for language-model APIs,
I value training the models people use on a substantial corpus in a language at a median \$\wpEsV{} per million tokens
of use in Spanish, \$\wpHiV{} in Hindi and \$\wpYoV{} in Yoruba. Because published text is a public good that every lab
can train on, no single lab captures its full value, so the optimal subsidy is close to that full social value; per
word it is at least an order of magnitude higher for Swahili or Hindi than for Chinese under either an income
adjustment or an alternative usage weight alone, and still five to six times higher under both at once. Subsidizing
corpus creation is not enough on its own, however, unless the resulting text is actually incorporated into the models
that serve mainstream traffic.

The paper is closest to the market-size-and-innovation literature, which documents that
research follows demand in pharmaceuticals, energy and agriculture \citep{acemoglulinn2004,
popp2002,moscona2023}. This setting differs in a way the theory of directed technical change
makes salient: there the binding input can be bought, whereas here the input that limits
improvement is a stock of text accumulated over decades and available to every lab, so a large
and well-measured demand shifter does not direct progress. Computational linguists have
documented inequality in language technology \citep{joshi2020,blasi2022,romanou2025include,burkert2026mgate,
hakimov2026language}, but they have neither separated text from demand nor valued the gaps.
The paper also builds on the economics of nonrival data \citep{jones2020nonrivalry,
farboodi2020longrun,farboodi2026model}, which motivates the policy rule, and connects to the
market for language models \citep{demirer2025} and to the dependence of multilingual
performance on training data and tokenization \citep{conneau2020xlmr,chang2024curse,
he2025scaling,petrov2023tokenizers}. Section~\ref{sec:lang} tests the home-market effect
\citep{krugman1980,costinot2019} directly.

Section~\ref{sec:framework} presents a model of directed capability and Section~\ref{sec:data} the data.
Section~\ref{sec:lang} compares text and demand across languages, Section~\ref{sec:mech} asks why market size fails to
steer capability, and Section~\ref{sec:shocks} asks whether policy can supply text. Section~\ref{sec:calib} values the
gaps and derives the policy rule. The Online Appendix gives further results and the data sources.

\section{A Model of Directed Capability}\label{sec:framework}

In the model, a lab gains from improving its model in a language in proportion to the size of that market, and the
cost of improving it depends on how much text exists in the language. The model gives the estimating equations used
below and a rule for subsidizing text.

\subsection{Setup}
Lab $j$ sells a model in markets $l=0,1,\dots,L$, where $l=0$ is English. The model's error rate in market $l$ is
\begin{equation}
\ln \varepsilon_{jl} = \lambda_l \ln \varepsilon_{j0} + c_l - \delta \ln D_l - \eta \ln e_{jl},
\label{eq:tech}
\end{equation}
where $\varepsilon_{j0}$ is the error in English, set by the lab's general capability; $\lambda_l$ measures how much
of a general improvement carries over to $l$; $c_l$ is the intrinsic difficulty of $l$; $D_l$ is the stock of
informative text in $l$, inherited from the web and available to all labs; and $e_{jl}\ge1$ is effort targeted at
$l$ (instruction data, native-speaker feedback, evaluation). The parameters $\delta>0$ and $\eta\ge0$ are the
elasticities of error with respect to text and to targeted effort. Lab $j$ values a unit fall in log error in
market $l$ at $\omega_{jl}M_l$, where $M_l$ is the market's size and $\omega_{jl}$ the lab's access to it, and pays
one unit per unit of effort.

\subsection{Text and market size}
With $\lambda_l=1$ and interior effort, $e_{jl}=\eta\,\omega_{jl}M_l$, and the error relative to English is
\begin{equation}
y_{jl}\equiv\ln\frac{\varepsilon_{jl}}{\varepsilon_{j0}} = \tilde c_l-\delta\ln D_l-\eta\ln M_l-\eta\ln\omega_{jl}.
\label{eq:rel}
\end{equation}

\textit{Proposition 1 (horse race).} Holding the lab fixed, the coefficient on $\ln M_l$ identifies $\eta$ and the
coefficient on $\ln D_l$ identifies $\delta$, provided $\tilde c_l$ is uncorrelated with both conditional on the other.
Demand pull is $\eta>0$; text push is $\delta>0$. A demand shock $\Delta\ln M_l$ lowers relative error by
$\eta\,\Delta\ln M_l$, and a lab with privileged access to a home market does better there by
$\eta\ln(\omega^{H}/\omega^{F})$.

\textit{Direct and historical channels.} The text stock $D_l$ is not independent of the market. Web text in a language
accumulates from decades of economic and online activity by its speakers, so market size can also affect AI quality
through the text it has already produced. The model takes $D_l$ as given and asks whether, given the text that exists,
labs direct effort toward larger markets. The total effect of market size on quality is
$-\eta - \delta\,\partial\ln D_l/\partial\ln M_l$. I estimate the first term and treat the second as part of the
inherited stock.

\subsection{Fixed costs and threshold targeting}
Targeting a language also has fixed costs: evaluation sets, annotators, policies and a public commitment to quality.
Let the lab pay $F_l=F(D_l)$, with $F'<0$, to target $l$; otherwise it exerts the baseline effort that comes with
general training, normalized to $e_{jl}=1$. Targeting raises the lab's payoff by
\begin{equation}
\Delta\pi_{jl}=\omega_{jl}M_l\,\eta\left[\ln(\eta\,\omega_{jl}M_l)-1\right]+1-F(D_l),
\end{equation}
which increases in $\omega_{jl}M_l$ when $\eta\,\omega_{jl}M_l>1$, so the lab targets $l$ if $\omega_{jl}M_l$ exceeds a
threshold $\bar M(D_l)$ that falls with text.

\textit{Proposition 2 (threshold targeting).} (i) The probability that a lab targets a language rises with market size
and with text. (ii) Targeting lowers relative error by $\eta\ln(\eta\,\omega_{jl}M_l)$. (iii) Across languages, the
slope of relative error on market size equals the response of targeting to market size times the effect of
targeting. It is small when few languages cross the threshold or when $\eta$ is small, even if targeting responds
strongly to demand.

Demand can fail to show up in quality for two reasons. Labs may not target a language, or targeting may do little. When
targeting is observed, the two links can be measured separately.

\subsection{Exposure}
Text affects a model through the text the model trains on. Let $x_{jl}$ be lab $j$'s exposure to language $l$, the
amount of text in $l$ in its training data, and let error depend on $\ln x_{jl}$ in place of $\ln D_l$ in
(\ref{eq:tech}). Exposure is a choice bounded by the stock. A lab that samples text as it finds it has
$x_{jl}=s_jD_l$, where $s_j$ is the share of available text it uses; a lab that upweights $l$ has
$x_{jl}=s_jD_l(1+u_{jl})$. Upweighting, by sampling more of a language or by continued pretraining on it, is a form of
targeted effort. Let it take the form $u_{jl}\in\{0,\bar u\}$: upweighting costs a fixed $K_l$ (collecting and cleaning
text, a training run) and lowers log error by $\delta\ln(1+\bar u)$, which is worth $\omega_{jl}M_l\,\delta\ln(1+\bar u)$
to the lab. The lab upweights $l$ if and only if
\begin{equation}
\omega_{jl}M_l\ \ge\ \hat M_l\equiv\frac{K_l}{\delta\ln(1+\bar u)}.
\label{eq:upweight}
\end{equation}

\textit{Proposition 3 (exposure).} (i) Under proportional sampling the coefficient on $\ln D_l$ across languages
identifies $\delta$, the elasticity of error with respect to exposure. (ii) Continued pretraining on $T$ tokens in
$l$ raises exposure from $x_0$ to $x_0+T$ and lowers relative error by $\delta\ln(1+T/x_0)$: the gain depends on the
dose relative to the text the model has already seen in $l$, not on $T$ alone. (iii) For every language below the
threshold in (\ref{eq:upweight}), a lab's training share equals the language's share of available text: its elasticity
is one with respect to $D_l$ and zero with respect to $M_l$. Demand moves exposure only by moving a language across the
threshold, so it moves quality through exposure, by $\delta\,\partial\ln x_{jl}/\partial\ln M_l$, only for the few
languages near the threshold. Labs whose access $\omega_{jl}$ to a language is high cross it first.

With both channels, the demand coefficient in Proposition~1 is the sum of the effect through targeted effort, $\eta$,
and the effect through exposure, $\delta\,\partial\ln x_{jl}/\partial\ln M_l$. Section~\ref{sec:mech} measures the first
with declared support and the second with disclosed training mixes.

Proposition~3 also explains why continued pretraining can work well and still leave demand with little influence.
Continued pretraining is targeted effort on exposure, and it works when a developer chooses it. Regional developers
choose it because their access to a language's market, often with public support, is high enough to cross the threshold
in (\ref{eq:upweight}). Whether demand steers capability in general depends on part (iii): whether the developers of
widely used models set exposure by demand or by the text that exists.

\subsection{Volume and information}
Text differs in how much it teaches. Write the stock as $D_l=H_l+\kappa B_l$, where $H_l$ is informative text written by
people and $B_l$ is templated or duplicated text with weight $\kappa\in[0,1]$.

\textit{Proposition 4 (shocks to text).} To first order, a shock that adds templated text lowers relative error by
$\delta\kappa\,\Delta B_l/D_l$, which is close to zero when $\kappa$ is small; a shock that only repackages text
already in labs' training data has no effect; and a shock that adds new informative text lowers relative error by
$\delta\ln(1+\Delta H_l/x_{jl})$, about $\delta\,\Delta H_l/x_{jl}$ for small additions, but only for models that are
trained on it.

\subsection{Text as a public good}
Any lab can add informative text in language $l$ at cost $c_l$ per log point of $D_l$, and published text is
available to all $N$ labs. A log point of text lowers relative error by $\delta$ in every lab's model, so its social
value is
\begin{equation}
V_l=\delta\Big(\sum_{k=1}^{N}\omega_{kl}M_l+S_l\Big),
\end{equation}
where $S_l$ is consumer surplus per unit of log error. Lab $j$ captures only $\delta\,\omega_{jl}M_l$. In the Nash
equilibrium of the resulting public-good game at most the lab with the largest stake invests, and only if
$\delta\max_j\omega_{jl}M_l>c_l$.

\textit{Proposition 5 (under-provision and the optimal subsidy).} Text in $l$ is under-provided when
$\delta\max_j\omega_{jl}M_l<c_l<V_l$. The subsidy per log point that implements the efficient stock is
\begin{equation}
\sigma^{*}_l=V_l-\delta\max_j\omega_{jl}M_l=\delta\Big(S_l+\sum_{k\neq j^{*}}\omega_{kl}M_l\Big).
\end{equation}
It is largest, relative to the cost of text, where no lab has a large stake and consumer surplus is large relative
to labs' profits.

\subsection{Mapping to the data}
The outcome $y_{jl}$ is the log ratio of a model's error rate in language $l$ to its error rate in English, with model
fixed effects absorbing $\ln\varepsilon_{j0}$. Text $D_l$ is measured by Common Crawl and Wikipedia; market size $M_l$ by
speakers, income, and direct measures of AI use; targeting by developers' declared supported languages; exposure by
disclosed training mixes and continued-pretraining corpora. Section~\ref{sec:lang} estimates $\delta$ and $\eta$
(Proposition~1). Section~\ref{sec:mech} tests Proposition~3 and Proposition~2. Section~\ref{sec:shocks} uses shocks to
text and the adaptation of open models to test Proposition~4, and Section~\ref{sec:calib} applies Proposition~5.

\section{Data}\label{sec:data}

\subsection{Capability by language}
Table~\ref{tab:bench} lists the benchmarks. The AA index scores \nModels{} models from \nLabs{} labs, released between
\relStart{} and \relEnd{}, on Global-MMLU-Lite \citep{singh2025globalmmlu}, a culturally balanced subset of the MMLU
knowledge test translated into 16 languages. I recover per-language scores from daily snapshots of the AA website and
API archived by the Internet Archive \citep{aa2026}, taking each model's most recent complete record. These are the most capable
models available, but they cover few languages and a short period.

Four external benchmarks add breadth and time. Global PIQA \citep{chang2025globalpiqa} is a physical-commonsense test
written natively by speakers of about one hundred language varieties. Its authors score 177 open and closed models
released from 2021 to 2026, base models by log-likelihood and instruction-tuned models by exact match, and they also
score a split translated from a common English set. MMLU-ProX \citep{xuan2025mmluprox} translates a ten-choice
knowledge test into 29 languages, Belebele \citep{bandarkar2024belebele} is a reading-comprehension test in more than
100 language variants, and M-GATE \citep{burkert2026mgate} tests grammar error detection in 29 languages. I take
per-language results from the authors' tables and files, average varieties of the same macrolanguage, and drop models
whose English accuracy is close to chance.

The outcome is
\begin{equation}
y_{ml}=\ln\frac{1-s_{ml}}{1-s_{m,\mathrm{en}}},
\end{equation}
the log ratio of model $m$'s error rate in language $l$ to its error rate in English. It is zero when the model is as
good in $l$ as in English and $\ln 2$ when it makes twice as many errors. The ratio does not shrink mechanically as
scores approach the ceiling, and chance-level accuracy cancels out of it.

\begin{table}[t]
\caption{Benchmarks}\label{tab:bench}
\centering\adjustbox{max width=\linewidth}{\begin{tabular}{llcccll}
\toprule
Benchmark & Task & Items & Languages & Models & Releases & Scoring\\
\midrule
AA multilingual index & Knowledge (Global-MMLU-Lite) & Translated & 16 & 113 & 2024--2026 & 4-choice accuracy\\
Global PIQA, base & Physical commonsense & Native & 99 & 67 & 2022--2026 & 2-choice, log-likelihood\\
Global PIQA, instruct & Physical commonsense & Native and translated & 99 & 72 & 2023--2026 & 2-choice, exact match\\
MMLU-ProX & Knowledge & Translated & 29 & 39 & 2024--2025 & 10-choice accuracy\\
Belebele & Reading comprehension & Translated & 109 & 3 & 2023 & 4-choice accuracy\\
M-GATE & Grammar error detection & Native & 29 & 17 & 2025--2026 & MCC\\
\bottomrule
\end{tabular}}
\tabnote{Languages and models after dropping models whose English accuracy is close to chance. Global PIQA's native
items are written by speakers of each language; its translated split is translated from a common English set. MCC:
Matthews correlation coefficient.}
\tabsource{Artificial Analysis (archived); \citet{chang2025globalpiqa}; \citet{xuan2025mmluprox};
\citet{bandarkar2024belebele}; \citet{burkert2026mgate}.}
\end{table}

\subsection{Text}
Text is measured by a language's share of pages in the six 2022 Common Crawl crawls \citep{commoncrawl}, the main
source of pretraining data. Alternatives are the 2018 share (the first year with language annotation), the number of
Wikipedia content pages created before 2016, before transformer language models existed, and document counts in
MADLAD-400 and FineWeb-2, which are filtered for templated text and cover individual languages. Across the 15
non-English AA languages, Common Crawl shares range from 0.001 percent for Yoruba to 5.6 percent for German (Online
Appendix Table~\oaref{tab:lang}).

\subsection{Demand}
I measure demand in five ways, all mapped from territories to languages with Unicode CLDR speaker shares
\citep{cldr45}: (i) speakers, including second-language speakers; (ii) internet users, and internet users times income
per head, in 2019, before ChatGPT and before any model in the sample \citep{wdi2026}; (iii) adults using generative AI in
2025 (Microsoft AI Diffusion Report), weighted by income per head; (iv) Claude.ai usage by country (Anthropic Economic
Index, August 2025); and (v) the language of real conversations with chatbots in WildChat (millions of ChatGPT
conversations through a public interface) \citep{zhao2024wildchat} and LMArena (about 140,000 conversations with many models) \citep{chiang2024arena}. The first two
are predetermined. The last three measure demand for AI directly but are recorded after many models were released, so
reverse causality would push their coefficients toward demand pull.

\subsection{Targeting, training data and adaptation}
Targeting is measured by the languages each developer officially declares as supported, trained on or evaluated in. I
collected these lists from model cards, technical reports and documentation for \nLines{} release lines covering
\nModelsG{} models. Closed developers publish shorter lists (OpenAI and Anthropic document the same 14 to 15
languages), and some open developers give only a count; I use explicit lists only. For each release line I also record
which corpora its training data include and, where disclosed, the share of each language (Online Appendix
Table~\oaref{tab:tm}). The coded table, with the source document for each entry, is part of the replication package.
Adaptation of open models is measured from the lineage, language tags and downloads of models on the Hugging Face Hub
(Section~\ref{sec:hf}).

\section{Text and Demand across Languages}\label{sec:lang}

\subsection{The horse race}
I estimate
\begin{equation}
y_{ml}=\mu_m+b_M\,\tilde M_l+b_D\,\tilde D_l+\varepsilon_{ml},
\end{equation}
where $\mu_m$ is a model fixed effect and $\tilde M_l$ and $\tilde D_l$ are standardized logs of demand and text. By
equation~(\ref{eq:rel}), $b_D$ estimates $-\delta$ and $b_M$ estimates $-\eta$, each times the standard deviation of the
log regressor. The
model fixed effect absorbs everything about a model that affects all languages equally, including its English error,
so the coefficients compare languages within the same model. Table~\ref{tab:main} reports standard errors clustered
by both language and model. Because the AA sample has only 15 non-English languages, significance is assessed with wild
cluster restricted bootstrap $p$-values clustered by language \citep{mackinnonwebb2017}. Clustering by language alone
gives almost the same standard errors (Online Appendix Table~\oaref{tab:robust}).

\begin{figure}[t]
\centering\includegraphics[width=\linewidth]{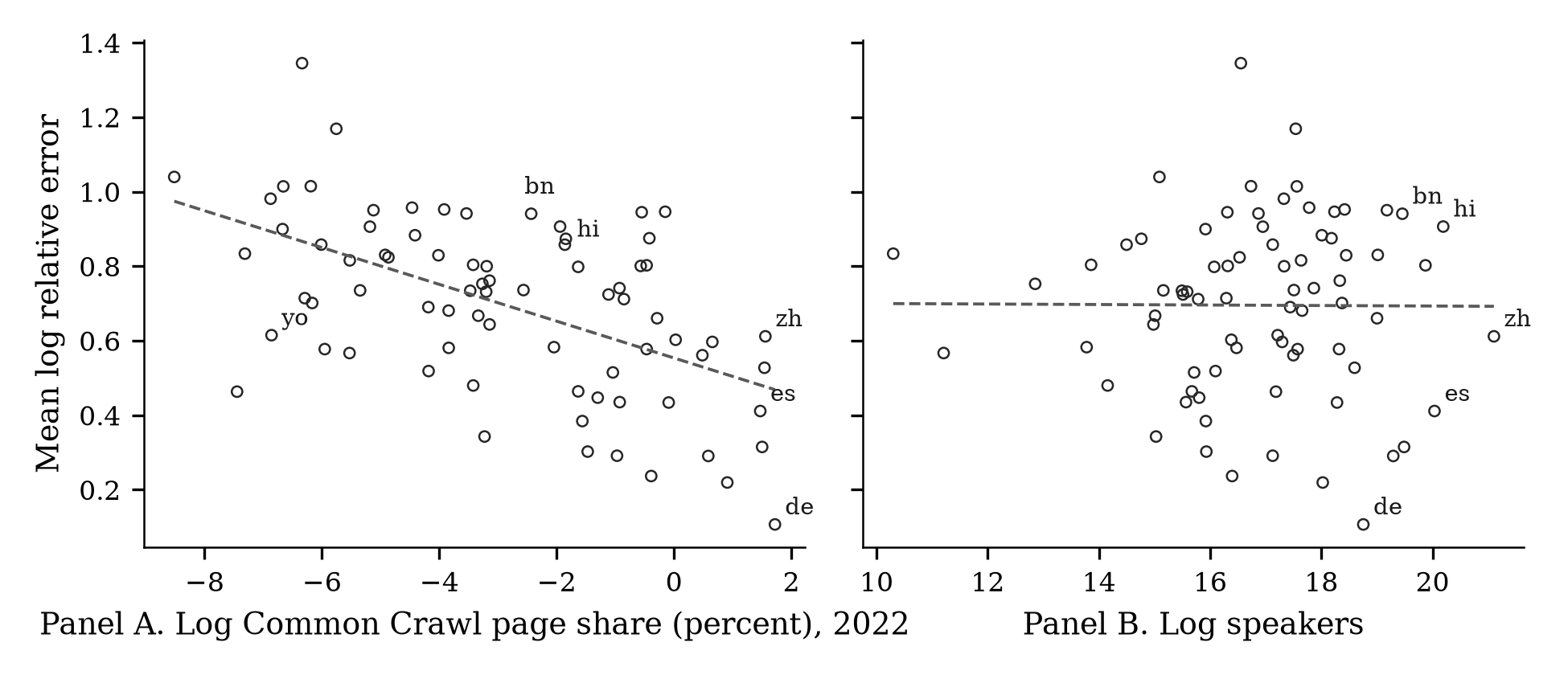}
\caption{Relative Error, Text and Speakers across Languages (Global PIQA)}\label{fig:piqa}
\tabnote{Each point is a language; mean log ratio of a model's error rate in the language to its error rate in English
across \nModelsPIQA{} base and instruction-tuned models. Items are written natively in each language. Dashed lines are
least-squares fits.}
\end{figure}

Table~\ref{tab:main} reports the main estimates and Figure~\ref{fig:piqa} shows the cross-section for natively written
items. Among frontier models, text alone explains most of the variation across languages. The text coefficient is
\tTwoCC{} and the speakers coefficient \tTwoSp{} (column 1). Hindi and Bengali illustrate the pattern. Each has more
speakers than German but a web footprint forty to sixty times smaller, and models make about 70 to 80 percent more
errors in them than in English, compared with about 25 percent more in German. With AI users weighted by income in
place of speakers, text still dominates (column 2). Pooling the external benchmarks over \nLangsX{} languages gives a
text coefficient of \xCC{} and a speakers coefficient of \xSp{} (column 3). The other demand measures give the same
answer: AI users weighted by income (\tOneAi{}), internet users times income in 2019 (\tOneInc{}), WildChat
conversations (\tOneWild{}) and LMArena conversations (\tOneArena{}). On its own, demand predicts smaller gaps, but only
because it is correlated with text. The speakers and AI-users coefficients in columns 3 and 4 are positive and
significant once text is held fixed; Section~\ref{sec:era} explains why, and shows that it is not evidence of demand
pull.

\begin{table}[t]
\caption{Text versus Demand}\label{tab:main}
\centering\adjustbox{max width=\linewidth}{\begin{tabular}{lccccccc}
\toprule
 & (1) & (2) & (3) & (4) & (5) & (6) & (7)\\
 & AA & AA & Pooled & Pooled & Pooled & Pooled & Pooled\\
 & Speakers & AI users & Speakers & AI users & Users 2019 & WildChat & LMArena\\
\midrule
Demand (std. log) & $-$0.016 & 0.042 & 0.048$^{**}$ & 0.060$^{**}$ & 0.053 & $-$0.001 & $-$0.020\\
 & {\footnotesize (0.032)} & {\footnotesize (0.068)} & {\footnotesize (0.017)} & {\footnotesize (0.025)} & {\footnotesize (0.032)} & {\footnotesize (0.025)} & {\footnotesize (0.032)}\\[2pt]
Text: Common Crawl share (std. log) & $-$0.308$^{***}$ & $-$0.355$^{***}$ & $-$0.175$^{***}$ & $-$0.201$^{***}$ & $-$0.200$^{***}$ & $-$0.165$^{***}$ & $-$0.135$^{***}$\\
 & {\footnotesize (0.033)} & {\footnotesize (0.083)} & {\footnotesize (0.027)} & {\footnotesize (0.035)} & {\footnotesize (0.042)} & {\footnotesize (0.046)} & {\footnotesize (0.036)}\\[2pt]
\midrule
Languages & 15 & 15 & 109 & 105 & 109 & 67 & 97\\
Observations & 1,695 & 1,695 & 6,855 & 6,728 & 6,855 & 5,052 & 6,536\\
\bottomrule
\end{tabular}}
\tabnote{Dependent variable: log ratio of the model's error rate in the language to its error rate in English. Model
fixed effects (benchmark-specific when pooled). Columns 1--2: AA index; columns 3--7: Global PIQA (base), MMLU-ProX,
Belebele and M-GATE pooled. Demand: speakers (CLDR); AI users weighted by income (Microsoft AI Diffusion Report,
2025H1, times PPP income per head); internet users times income in 2019; WildChat-4.8M and LMArena conversations by
language. Text: Common Crawl page share, 2022. Covariates standardized over each sample's languages. Standard errors
clustered two-way by language and model in parentheses. *** $p<0.01$, ** $p<0.05$,
* $p<0.1$, from wild cluster restricted bootstrap clustered by language (499 replications).}
\end{table}

\subsection{Precision and measurement}\label{sec:era}
A zero coefficient on demand means little unless it is precise and does not come from the way demand or capability is
measured. Table~\ref{tab:robsum} summarizes the checks, and Online Appendix~\oaref{app:robust} reports them in full. For
speakers and for AI users weighted by income, the 95 percent confidence intervals exclude any effect in the direction
of demand pull, and the minimum detectable effect for speakers is \mdeSp{}, about a quarter of the text effect. On the
\nCommon{} languages that have all six demand measures, none of the demand coefficients is negative. Measurement error
would bias the demand coefficient toward zero. Instrumenting one measure with another does not work (first-stage $F$
statistics of 0.7 to 2.8), and a latent demand factor, which averages out the error specific to each measure, has a
positive coefficient (\facD{}, standard error \facDse{}). Nor does the text gradient come from the way capability or text is measured. In Global PIQA it is the same for items
written natively and for items translated from English, which rules out poor translation into low-resource languages,
and it is, if anything, steeper among models released after the benchmark was published, which rules out training on
the test items. Measuring text in 2018 or by Wikipedia pages created before 2016, dropping any single language, varying
the threshold for English accuracy, or separating open from proprietary and reasoning from non-reasoning models leaves
the estimates essentially unchanged.

Why, then, do speakers and AI users enter with positive and significant coefficients in the pooled sample (columns 3
and 4 of Table~\ref{tab:main}), as does the latent factor? Rather than reflecting any adverse effect of market size,
this sign traces to two frictions in how the measures are built. Both map country data to languages in proportion to
speakers, so in multilingual countries such as India or Nigeria they credit local languages with demand that is in
practice met in English; and languages with many speakers but late digitization tend to have web text of lower quality
and need more tokens per word, so that a given Common Crawl share overstates their usable text, consistent with the
tokenizer premium's prediction of larger gaps for such languages (Online Appendix~\oaref{app:robust}). Measuring demand
instead by the language of real conversations in WildChat and LMArena, which bypasses the country mapping altogether,
removes the positive sign (coefficients \tOneWild{} and \tOneArena{} in columns 6 and 7) without producing any demand
pull in its place.

Reasoning models, synthetic data and machine-translated training data spread in 2025, and each could have made targeted
effort cheaper. An interaction with release in 2025 or later shows no change. The demand interaction is
\eraDemLo{} to \eraDemHi{} across three measures, and the text gradient does not flatten (interaction \eraTxtLo{} to
\eraTxtHi{}; Online Appendix~\oaref{app:era}). The one sudden rise in demand that can be studied, the surge of AI use in
Chinese after DeepSeek-R1 in early 2025, was not followed by better models in Chinese, although a test with one treated
language has little power. Models do only slightly better in their developer's home language (log relative error lower
by \homeAbs{}, not significant on its own, $p=\homeP{}$), and the pattern looks like regional training mixes rather than
a home-market effect. Mistral's models have no French
advantage, and the models of Korean labs are as much better in Japanese and Chinese as in Korean. Chinese developers'
models are relatively stronger in Chinese in human votes, but their benchmark advantage in Chinese is not significant
once each language has its own slope in capability and openness (Online Appendix~\oaref{app:robust}).

\begin{table}[t]
\caption{Robustness of the Main Estimates: Summary}\label{tab:robsum}
\centering\adjustbox{max width=\linewidth}{\begin{tabular}{llll}
\toprule
Check & Text & Demand & Detail\\
\midrule
\multicolumn{4}{l}{\textit{Baseline (Table~\ref{tab:main})}}\\
\quad Frontier models, AA index, 15 languages (speakers) & \tTwoCC{} & \tTwoSp{} & col.\ 1\\
\quad Five benchmarks, \nLangsX{} languages (speakers) & \xCC{} & \xSp{} & col.\ 3\\
\multicolumn{4}{l}{\textit{Demand measurement and power}}\\
\quad 95\% CI for demand excludes pull: lower bound, speakers / AI users & & \loSp{} / \loAi{} & \oaref{app:robust}\\
\quad Common sample of \nCommon{} languages, six demand measures & \commonTextMax{} to \commonTextMin{} & \commonDemMin{} to \commonDemMax{} & \oaref{tab:common}\\
\quad Latent demand factor (first principal component) & \facT{} & \facD{} & \oaref{tab:iv}\\
\multicolumn{4}{l}{\textit{Measurement of capability}}\\
\quad Global PIQA, native / translated items & \tNat{} / \tTr{} & & \oaref{tab:t}\\
\quad Models released before / after Global PIQA (contamination) & \conBefore{} / \conAfter{} & & \oaref{tab:rob8}\\
\quad English accuracy thresholds of 20--40\% above chance & \thrThi{} to \thrTlo{} & & \oaref{tab:rob8}\\
\multicolumn{4}{l}{\textit{Text measurement and samples (AA index)}}\\
\quad Common Crawl share in 2018 / Wikipedia pages before 2016 & \csCCeighteen{} / \csWikiFifteen{} & & \oaref{tab:r1}\\
\quad Leave one language out & \loloCCmax{} to \loloCCmin{} & & \oaref{app:robust}\\
\quad Randomization inference, $p$ & \riCCp{} & & \oaref{app:robust}\\
\multicolumn{4}{l}{\textit{Change over time (Global PIQA)}}\\
\quad Interaction with release in 2025 or later & \eraTxtLo{} to \eraTxtHi{} & \eraDemLo{} to \eraDemHi{} & \oaref{app:era}\\
\bottomrule
\end{tabular}}
\tabnote{Coefficients on standardized log text (Common Crawl share unless stated) and standardized log demand
(speakers unless stated) in the specification of Table~\ref{tab:main}; negative coefficients mean smaller gaps, so
demand pull predicts a negative demand coefficient. Ranges are across demand measures or samples. Detail: Online
Appendix table or section with the full estimates and standard errors.}
\end{table}

All of these comparisons are across languages. A fixed trait of a language that is correlated with its web text, such
as its script or the difficulty of its test items, could still load onto the text coefficient. The next section uses
designs that hold the language fixed.

\section{Why Market Size Fails to Steer Capability}\label{sec:mech}

In the model of Section~\ref{sec:framework}, demand can raise quality in two ways (Propositions~2 and~3). Labs can spend
more targeted effort on a language, which lowers error by $\eta$ per log point of demand, or they can train more on
languages with more demand. I first show that training on a language raises capability in it. I then show that, in the
models whose training data can be observed, training shares follow the text that exists, and that the targeted effort
that does respond to demand changes quality little.

\subsection{Training on text causes capability}\label{sec:within}
The first design uses developers' disclosures of how much of each language their models trained on (BLOOM, XGLM,
Llama 2, Falcon, GPT-SW3, Salamandra, EuroLLM, SEA-LION, Sailor and others), with model and language fixed effects
(Online Appendix Table~\oaref{tab:tm}). Languages that are in a model's disclosed training mix have relative errors
\tmInMixAbs{} log points lower than the same languages in other models (significant at 1 percent with language
clustering and at 10 percent with two-way clustering). A log point more training share lowers relative error by
\tmBAbs{} to \tmScratchAbs{}, close to the pooled cross-sectional elasticity of \deltaX{} but imprecise. Developers
choose their training mixes, so this design rules out fixed traits of languages but is not a natural experiment.

The second design holds the model itself fixed. Regional developers take an open model and continue pretraining it on
text in their target languages. AI Singapore built SEA-LION v3 on Llama 3.1 8B and Gemma 2 9B, Sea AI Lab built Sailor2
on Qwen2.5 7B and 14B, and LumiOpen built Poro 2 for Finnish on Llama 3.1 8B and 70B; ILSP's Llama-Krikri and Meltemi do
the same for Greek, and HyGPT for Armenian. Global PIQA scores both the adapted models and their base models. For each
of the \prPairs{} adapter--base pairs (base and instruction-tuned versions) I compute the change in log relative error
from base to adapter in every language and estimate
\begin{equation}
\Delta y_{pl}=\alpha_p+\nu_l+b\,\mathrm{target}_{pl}+\varepsilon_{pl},
\end{equation}
where $\mathrm{target}_{pl}$ marks the languages of the continued pretraining. The base model fixes the architecture and
the original pretraining data. The pair fixed effect absorbs everything else that the adaptation changes in all
languages, including English, and the language fixed effect absorbs changes common to a language across adaptations.

Training on text in a language improves that language (Table~\ref{tab:pairs}). On native items, the target languages'
relative error falls by \prAllAbs{} log points relative to the adapter's other languages, about a fifth (column 1).
Target languages started with smaller gaps than the other languages in the base models (mean log relative error
\prYbT{} against \prYbO{}), so regression toward the mean works against the estimate. Controlling for each language's
base level gives \prBaseLvl{} (column 2). The standard error is \prBaseLvlSe{} clustered by language, \prBaseLvlPair{} by
pair and \prBaseLvlTw{} two-way, and randomization inference that reassigns the same number of target languages at
random within each pair gives $p$ \prRiP{}. Languages in the same family as a target, such as Estonian for a Finnish
adaptation, do not improve (\prRel{}, standard error \prRelSe{}; column 3), so the gain is specific to the language
trained on. On translated items the effect is smaller (column 4).

The size of the corpus, which ranges from a few hundred million to several hundred billion tokens per language with a
median of about \prTokMed{} billion, does not predict the gain (\dsLnT{} per log point, standard error \dsLnTse{}).
Proposition~3(ii) says that the gain should depend instead on the dose relative to the text the base model had
already seen. Measured against each language's FineWeb-2 stock, this relative dose does predict the gain (\dsLnRel{}
per log point, $p=\dsLnRelP{}$), although the specification was formulated after the absence of a response to raw tokens
was known, and the coefficient is \drNoZh{} with $p=\drNoZhP{}$ once the Chinese cells, which several adapters use as
replay data, are dropped (Online Appendix~\oaref{app:dose}). The fitted dose relation implies an exposure elasticity
between \dsDeltaMin{} and \dsDeltaMax{}, of the same order as in the cross-section. In reading these estimates one should
keep in mind that only adaptations their developers chose to publish are observed, which favors successful runs, and
that the pairs cover mid-sized open models (7 to 70 billion parameters) and ten target languages. Within those limits, the pairs show that training on text in a language causes
capability in it.

\begin{table}[t]
\caption{Continued Pretraining: Adapted Models versus Their Base Models}\label{tab:pairs}
\centering\adjustbox{max width=\linewidth}{\begin{tabular}{lcccc}
\toprule
 & (1) & (2) & (3) & (4)\\
 & Native & Native & Native & Translated\\
 & baseline & base level & spillovers & instruct\\
\midrule
Target language of continued pretraining & $-$0.251$^{***}$ & $-$0.270$^{***}$ & $-$0.270$^{***}$ & $-$0.117$^{*}$\\
 & {\footnotesize (0.069)} & {\footnotesize (0.067)} & {\footnotesize (0.072)} & {\footnotesize (0.061)}\\
 & {\footnotesize [0.064]} & {\footnotesize [0.061]} & {\footnotesize [0.068]} & {\footnotesize [0.058]}\\[2pt]
Same family as a target &  &  & $-$0.003 & \\
 &  &  & {\footnotesize (0.060)} & \\
 &  &  & {\footnotesize [0.059]} & \\[2pt]
Base model's log relative error &  & $-$0.194$^{***}$ & $-$0.194$^{***}$ & $-$0.410$^{***}$\\
 &  & {\footnotesize (0.026)} & {\footnotesize (0.026)} & {\footnotesize (0.057)}\\
 &  & {\footnotesize [0.067]} & {\footnotesize [0.067]} & {\footnotesize [0.172]}\\[2pt]
\midrule
Randomization $p$ (target) & & $<$0.001 & & \\
Pair FE, language FE & Yes & Yes & Yes & Yes\\
Adapter--base pairs & 16 & 16 & 16 & 7\\
Observations & 1,560 & 1,560 & 1,560 & 672\\
\bottomrule
\end{tabular}}
\tabnote{Dependent variable: change in log relative error to English from the base model to the adapted model, by
language, in Global PIQA. Target language: a language of the adapter's continued-pretraining data, from its technical
report or model card. Pairs: SEA-LION v3 (on Llama 3.1 8B, Gemma 2 9B and Llama 3.1 70B), Sailor2 (on Qwen2.5 7B and 14B),
Poro 2 (on Llama 3.1 8B and 70B), Llama-Krikri (on Llama 3.1 8B), Meltemi v1.5 (on Mistral 7B) and HyGPT (on Gemma 2 9B),
in base and instruction-tuned versions where both are scored; pairs where either model's English accuracy is close to
chance are dropped. Column 3 adds an indicator for non-target languages in the same family as a target (Uralic,
Austronesian, Tai-Kadai, Austroasiatic, Sinitic). Column 4 uses the translated split, instruction-tuned pairs only (the
base-model translated split is scored on a different scale). Pair and language fixed effects. Standard errors clustered
by language in parentheses, two-way by language and pair in brackets. Stars: for the target indicator, from wild
cluster bootstrap by language; for other regressors, from the standard errors in parentheses.
Randomization $p$: share of 1,000 within-pair reassignments of target languages with an estimate at least as large in
absolute value.}
\end{table}

\subsection{Training shares follow text}
If training on a language is what raises capability, demand can improve quality through this channel only if labs give
more weight to languages with more demand (Proposition~3(iii)). The disclosed training mixes show whether they do.
Across \exCells{} line-language cells in \exLines{} release lines, with line fixed effects, a language's log training
share rises almost one for one with its log share of web text (elasticity \exElas{}, standard error \exElasSe{}), as
proportional sampling implies. Holding web text fixed, AI users weighted by income have no effect on training shares
(\exDem{}, standard error \exDemSe{}). Speakers have a small positive effect (\exDemSp{} per standard deviation,
$p=\exDemSpP{}$), about a twelfth of the effect of text (Online Appendix Table~\oaref{tab:expo}). Through this channel,
a standard deviation more speakers would lower log relative error by \exImpliedAbs{} to \exImpliedHiAbs{}. The
developers who disclose their mixes run open and mostly multilingual projects, and the large closed labs do not
disclose theirs. The evidence therefore describes how training mixes are built where they can be seen, and there they
follow the text that exists.

\subsection{Declared support follows demand but changes little}
Labs do target languages with more demand (Table~\ref{tab:g1}). At the level of a release line and a language,
declared support rises by \gTarget{} per standard deviation of income-weighted AI users, holding text and line fixed
effects constant. It also rises with text (\gTargetCC{}), as the fixed-cost model predicts, because evaluation sets and
instruction data are cheaper to build where text is abundant. The lists are short: the median release line declares 10 languages, and only Qwen3, Gemini and multilingual specialists such as Tiny Aya, BLOOM, EuroLLM and Salamandra declare
more than 30.

\begin{table}[t]
\caption{Do Declared Languages Follow Demand?}\label{tab:g1}
\centering\adjustbox{max width=\linewidth}{\begin{tabular}{lccccc}
\toprule
 & (1) & (2) & (3) & (4) & (5)\\
 & All & All & PIQA instr. & MMLU-ProX & AA\\
\midrule
AI users $\times$ income (std. log) & 0.063$^{***}$ &  & 0.073$^{***}$ & 0.147$^{***}$ & 0.164$^{*}$\\
 & {\footnotesize (0.016) [0.000]} &  & {\footnotesize (0.016) [0.000]} & {\footnotesize (0.035) [0.000]} & {\footnotesize (0.056) [0.060]}\\[2pt]
Speakers (std. log) &  & 0.039$^{***}$ &  &  & \\
 &  & {\footnotesize (0.010) [0.000]} &  &  & \\[2pt]
CC share (std. log) & 0.076$^{***}$ & 0.107$^{***}$ & 0.091$^{***}$ & 0.076$^{*}$ & 0.035\\
 & {\footnotesize (0.015)} & {\footnotesize (0.011)} & {\footnotesize (0.014)} & {\footnotesize (0.044)} & {\footnotesize (0.050)}\\[2pt]
\midrule
Release-line FE & Yes & Yes & Yes & Yes & Yes\\
Line $\times$ language cells & 2,811 & 2,811 & 2,025 & 392 & 345\\
Languages & 105 & 105 & 75 & 28 & 15\\
\bottomrule
\end{tabular}}
\tabnote{Linear probability model. Dependent variable: one if the language is in the release line's official list of
supported, trained or evaluated languages. One observation per release line and benchmark language; release-line fixed
effects. Standard errors clustered by language; bootstrap $p$-value for the first regressor in brackets. Stars: for the
first regressor, from the bootstrap; for the text control, from the clustered standard errors.}
\end{table}

It is harder to tell whether declaring a language improves the model, because developers may declare languages that
their models already handle well. Across models, log relative error is \gEffectAbs{} lower in declared languages
with model and language fixed effects, which is an upper bound (Online Appendix Table~\oaref{tab:g2}). Within model
families, where developers revise their lists across generations, the estimate is about half as large, \fdAll{}; it is
imprecise and changes when each family's latest generation is dropped (Online Appendix Table~\oaref{tab:fd}). Putting
the two links together, a standard deviation more demand lowers log relative error through declared support by at most
\gImpliedAbs{} with the cross-sectional effect of targeting, and by \gImpliedFamAbs{} with the within-family estimate. A
standard deviation more text lowers it by \mCCAbs{} in the same sample of benchmarks (Online Appendix
Table~\oaref{tab:m}).

Both channels lead to the same conclusion. Demand affects decisions that are cheap for a lab, such as which languages
to list and evaluate. It does not affect the amount of text a model trains on, which is what changes capability.
Proposition~2 explains why the reduced form is close to zero even though declared support responds to demand: few
languages cross the threshold, and those that do gain little.

\section{Can Policy Supply Text?}\label{sec:shocks}

If capability follows text, policy could work through text. This section studies three changes in text that are
unrelated to demand for AI, and then the adaptation of open models. Proposition~4 predicts that the effect of new text
depends on what it adds and on whether models train on it.

\subsection{Bot-generated text and repackaged web text}
Between 2012 and 2016 a program written by a Swedish volunteer, Lsjbot, created millions of templated stub articles
about species and places in the Swedish, Cebuano and Waray Wikipedias, and bots did the same in Vietnamese, Dutch and
other editions. Cebuano, spoken by about 20 million people, briefly had the second-largest Wikipedia in the world, with
6.1 million articles, of which about 24,000 were written by people. I regress relative error on standardized logs of
bot-created and human-created Wikipedia pages, web text and speakers, with model fixed effects (Online Appendix
Table~\oaref{tab:wb}). The coefficient on bot-created pages is close to zero in every sample (\wbBotBase{}, \wbBotTr{}
and \wbBotBele{}), while human-created pages carry the gradient (\wbHumBase{}, \wbHumTr{}, \wbHumBele{}). In the terms
of Proposition~4, $\kappa$ is small.

Releases of large open corpora (mC4, OSCAR, MADLAD-400, CulturaX, HPLT, FineWeb-2, FinePDFs) changed the amount of
text the public can download in each language at different dates. With model fixed effects and benchmark-by-language
fixed effects, models trained after the open stock of a language grew do no better in it. The coefficient on the log
open stock six months before release is \dLag{}, with a minimum detectable effect of \mdeOpen{} per log point, and the
twelve-month-ahead placebo is insignificant under the largest-open-stock measure (Online Appendix Table~\oaref{tab:d}).
Measured by the HPLT corpus alone the placebo is small but significantly negative, which a release-time trend does not
fully absorb; the result for the largest stock available, which pools every corpus in the list, is the one the paper
relies on. Every corpus in the list is filtered Common Crawl, which large labs crawl and filter themselves. The releases
changed what the public could download, not what large labs train on.

\subsection{Government language-data programs}
Several governments paid for new text at different dates: India's IndicCorp v2 (December 2022) and BPCC (May 2023),
Norway's National Library corpus (2022), the Nordic Pile (2023), Japan's LLM-jp corpus (2023), Korea's Modu corpora
(2023), Catalonia's CATalog (2023), Singapore's SEA-LION Pile (2024) and the Basque Latxa corpus (2024). Part of this text is new: Sangraha, the Indian corpus released in 2024, reports that about a quarter of its verified text came from
PDFs and speech transcripts rather than the web. I estimate a stacked difference-in-differences on Global PIQA
\citep{cengiz2019}. For each adoption cohort, languages that gained a corpus are compared with languages that never did,
among models released from 18 months before to 30 months after the release, with stack-specific model and language
fixed effects. A cell is treated if the model was released at least six months after the corpus.

\begin{figure}[t]
\centering\includegraphics[width=0.72\linewidth]{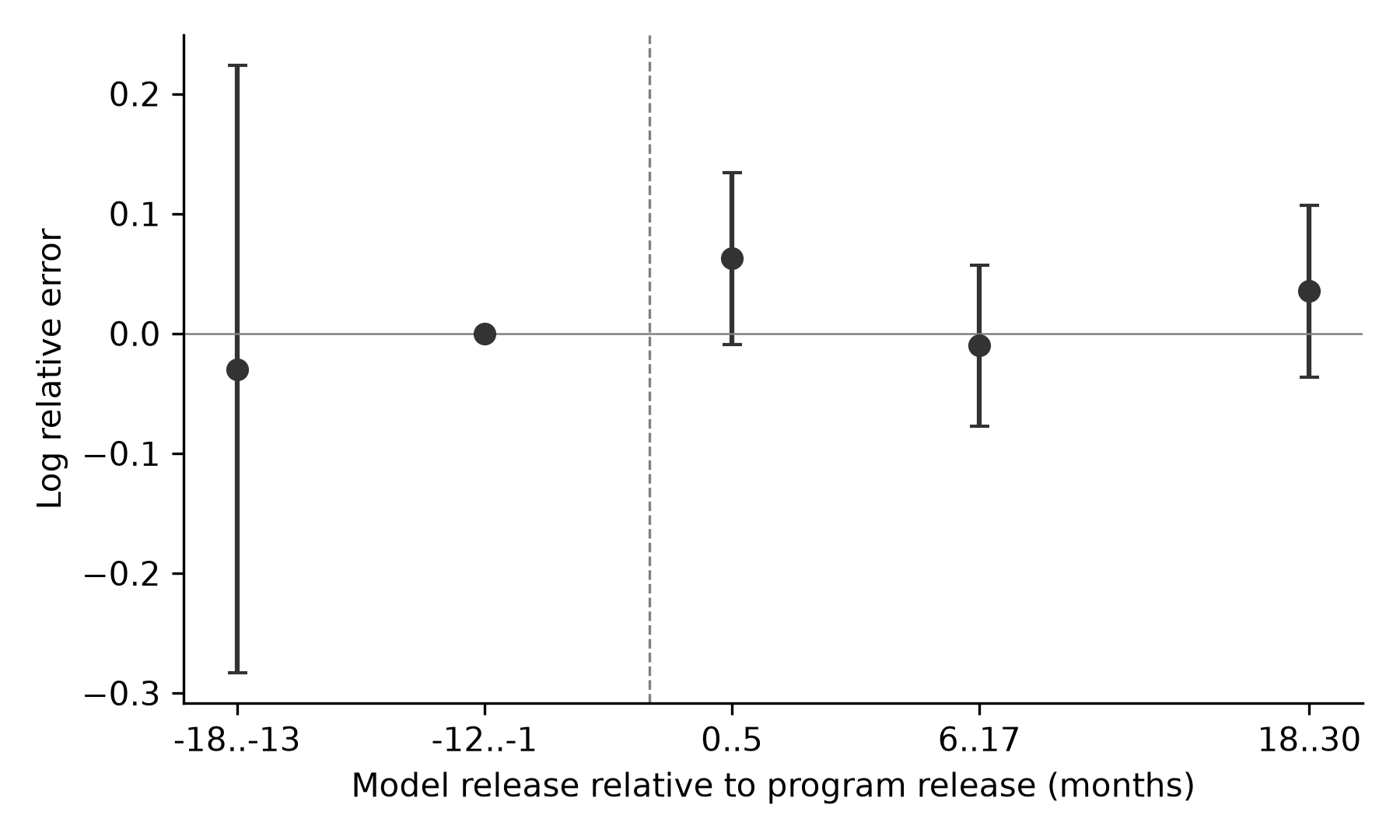}
\caption{Government Language-Data Programs: Stacked Event Study}\label{fig:gov}
\tabnote{Coefficients on bins of model release relative to the language's program release (omitted: 1--12 months
before), with 95 percent confidence intervals. Global PIQA base models; stack-specific model and language fixed effects.}
\end{figure}

Across adoption cohorts, these programs left no measurable mark on benchmark performance: the stacked estimate is
\stPost{} (standard error \stSe{}), with flat pre-trends and a minimum detectable effect of \mdeGov{}, about the effect
of doubling a language's text (Table~\ref{tab:gv2}, Figure~\ref{fig:gov}). Among Indian languages, though, there is
some evidence of a response where the new text was genuinely new: models improved more where a larger share of
Sangraha came from PDFs and transcripts (\sgNonweb{}, $p=\sgNonwebP{}$), which is what the last part of Proposition~4
predicts.

\begin{table}[t]
\caption{Government Language-Data Programs}\label{tab:gv2}
\centering\adjustbox{max width=\linewidth}{\begin{tabular}{lccccc}
\toprule
 & (1) & (2) & (3) & (4) & (5)\\
 & Stacked & Exposure & Exposure & Exposure & Exposure\\
 & PIQA base & PIQA base & PIQA base & PIQA instr. & PIQA transl.\\
\midrule
Program text available at training (stacked) & $-$0.020 &  &  &  & \\
 & {\footnotesize (0.028)} &  &  &  & \\[2pt]
Model trained on the program corpus &  & $-$0.131$^{***}$ & $-$0.001 & 0.026 & 0.096$^{***}$\\
 &  & {\footnotesize (0.053)} & {\footnotesize (0.044)} & {\footnotesize (0.056)} & {\footnotesize (0.026)}\\[2pt]
Declared supported language &  &  & $-$0.242$^{***}$ & $-$0.140$^{***}$ & $-$0.163$^{***}$\\
 &  &  & {\footnotesize (0.025)} & {\footnotesize (0.023)} & {\footnotesize (0.032)}\\[2pt]
\midrule
Observations & 36,696 & 6,381 & 6,381 & 7,128 & 4,608\\
\bottomrule
\end{tabular}}
\tabnote{Dependent variable: log relative error to English in Global PIQA. Column 1: stacked difference-in-differences;
treated if the model was released at least six months after the language's first government corpus; never-treated
languages as controls; stack-specific model and language fixed effects. Columns 2--5: exposure, equal to one if the
model's release line lists a government or organized corpus covering the language as a training source (from model
cards and technical reports); model and language fixed effects. Standard errors clustered by language. Stars from
wild cluster restricted bootstrap by language where available, otherwise from the clustered standard errors.}
\end{table}

\subsection{Why public text did not reach the models}
This null result is as much a finding about adoption as about text, since Proposition~4 says new text lowers error
only in models that train on it, and adoption here was narrow. Of the release lines in the panel that disclose their
training data, only regional models built for the program languages list any of these corpora: Sarvam and Airavata for
Indian languages, SEA-LION and Sahabat-AI for Southeast Asian languages, LLM-jp, GPT-SW3, NorMistral, Salamandra and
Latxa. None of the general-purpose model families that dominate use (Llama, Qwen, Gemma, Mistral, DeepSeek, and the
closed frontier models) lists them, most do not disclose their training data at all, and fewer than 3 percent of
model-language cells in program languages are exposed as a result.

Moreover, the regional models that did adopt these corpora attract negligible commercial traffic. OpenRouter
\citep{openrouter2026}, a marketplace that routes requests to hundreds of models, lists
\orCat{} models in its public catalog, and none of them is a regional or language-specialist model of this kind. In
the full weekly token panel assembled for \citet{companion2026worth}, before models are matched to Artificial
Analysis characteristics, which covers \orWeeks{} weeks and \orTokQuad{} quadrillion tokens from May 2023 to October
2026, \orRegPanel{} such models ever appear (two Swallow models for Japanese, two Typhoon models
for Thai and Sarvam-M for Indian languages). Together they account for \orRegPPM{} tokens per million, and for none in
the last 12 weeks. Most OpenRouter users are developers and the platform is only one channel, so these shares do not
measure national use. They do show that the models built on public corpora are not where demand is met.

Models that were exposed to a program corpus do better in the corpus languages (\exRaw{}, $p=\exRawP{}$, column 2 of
Table~\ref{tab:gv2}), and the difference disappears once declared support is controlled for (\exCtl{}, standard error
\exCtlSe{}). For a regional model, training on a program corpus and declaring the language are one decision, so the
two indicators are close to collinear and the data cannot separate the corpus from the model's focus on the language.
Column 3 should not be read as showing that the corpus had no effect. On the translated split the same regression turns
significantly positive (column 5). Translated items are scored on a smaller, noisier sample throughout the paper, and
exposure and declared support are just as collinear in that sample, so this sign is not informative either.

Why did the public corpora not travel further? They are small relative to the web text that labs already have in the
larger program languages, and they are released in many formats and under many licenses rather than through the
pretraining pipelines that large labs draw on, such as FineWeb or other Common Crawl derivatives. More fundamentally,
training capacity has an opportunity cost: with parameters and compute fixed, giving more weight to many small
languages lowers performance elsewhere, the ``curse of multilinguality'' \citep{chang2024curse}. General-purpose models
compete mainly on English, reasoning and code, and the share of code in use is rising, from \orShareFirst{} percent of
categorized OpenRouter tokens in May 2025 to about \orShareLate{} percent in 2026 (Online Appendix~\oaref{app:tasks}). A
lab that sells mostly in those markets has little reason to give more weight to a small language, which is the
threshold of Proposition~3.

To make Proposition~4 testable out of sample, Online Appendix Table~\oaref{tab:pred} records the predicted effect of each
program's corpus on a widely used model that trains on it. For Hindi, counting only the text that did not come from the
web, the predicted change in log relative error is \predHinNewLo{} to \predHinNewHi{}. No widely used model had
disclosed training on these corpora when the predictions were recorded.

\subsection{Adapting open models: communities and countries}\label{sec:hf}\label{sec:natl}
Open weights offer a cheaper route than training a new model or waiting for a large lab to adopt a public corpus.
Anyone can adapt a released model, at a cost far below that of pretraining. In terms of Proposition~2, this is
targeting with a low fixed cost, so it is where demand should matter most. I take the \hfRel{} text-generation base
releases of \hfOrgs{} developers from July 2023 to October 2025 that have at least 50 derivatives on Hugging Face. For
each release and each of \hfLangs{} languages, I count the distinct authors who publish a derivative targeted at the
language within a year of the release. A derivative is targeted if its model card, its training datasets or its name
identify one to three non-English languages. Derivatives published by the base model's own developer, such as its
instruction-tuned versions, are not adaptations and are excluded. With release fixed effects, a standard deviation more
speakers raises $\ln(1+\text{authors})$ by \hfDem{} (standard error \hfDemSe{}, $p<0.01$) and a standard deviation more
text by \hfTxt{} (\hfTxtSe{}); with AI users the demand coefficient is \hfDemAi{} (\hfDemAiSe{}) (Online Appendix
Table~\oaref{tab:hf}). Here demand pulls about half as hard as text, and the coefficient is positive in every half-year
cohort of releases. Authors choose their own language tags, and larger communities may tag more often, so the demand
coefficient may be an upper bound.

To see who adapts, I classify the \ocAuth{} authors as organizations or individuals with the Hub's public API, and I
coded by hand the \ocN{} organizations that published a derivative of a major developer's base, recording their type
and country from their names and Hub profiles. For \ocUnknown{} of them these sources do not settle the type, and they
are coded as unknown. Individuals author \shUsrDer{} percent of targeted derivatives, and public organizations
(universities, public research institutes and government bodies; \pubOrgsN{} of them, in \pubCty{} countries) author
\shPubDer{} percent. Several of the adapter pairs above, such as AI Singapore's SEA-LION and Poro 2 for Finnish, are
national projects of this kind. The first public adaptation of a language comes earlier where there is more text. In a
discrete-time hazard for \hzPubSpN{} languages from the second half of 2023 to the first half of 2026, with
\hzPubSpEv{} events and half-year fixed effects, a standard deviation more text raises the complementary log-log
hazard by \hzPubSpTxt{} (standard error \hzPubSpTxtSe{}) and a standard deviation more speakers by \hzPubSpDem{}
(\hzPubSpDemSe{}) (Online Appendix Table~\oaref{tab:hazard}). A test of whether demand matters less as
adaptation becomes cheaper is inconclusive (Online Appendix~\oaref{app:natl}).

Over time, adapters have changed the base models they build on. Of the first public adaptations of a language through
2024, \frPubEarlyLlMi{} of \frPubEarlyN{} were built on Llama or Mistral, whereas from the second half of 2025 to
mid-2026, \frPubLateQwen{} of \frPubLateN{} were built on Qwen, whose third generation declares more than a hundred
languages (Online Appendix Table~\oaref{tab:national} lists the largest public adapters). Adoption nonetheless remains
modest: targeted derivatives receive downloads in proportion to their number among derivatives, but in the 30 days
before the snapshot they were downloaded only \hfDlBase{} percent as often as the base releases they adapt. Open
weights have made adaptation cheaper and drawn national projects toward the base model with the widest language
coverage, yet which languages are adapted first still depends on the text that exists, and the adapted models rarely
reach mainstream users.

\section{Valuing the Gaps: Subsidizing Text and Model Inclusion}\label{sec:calib}

I take demand estimates for language-model APIs from \citet{companion2026worth}. The model is a random-coefficients
logit estimated on \blpN{} product-weeks of OpenRouter token shares, with product and week fixed effects and a random
taste for the AA Intelligence Index; Online Appendix~\oaref{app:blp} reports the specification and the estimates. The
coefficient on price is $-$\blpAlpha{} (standard error \blpAlphaSe{}, clustered by product), so price sensitivity is
$\alpha=\blpAlpha{}$. Mean taste for the index divided by $\alpha$ gives a willingness to pay of \$\wtpLo{} to
\$\wtpHi{} per million tokens per index point. I measure a frontier model's effective quality in a language by its index
scaled by its accuracy relative to English, and propagate uncertainty in the price coefficient, mean taste and $\delta$
over 2,000 draws. Users working in Spanish lose a median \$\lossEsMed{} per million tokens relative to English. Users
working in Yoruba lose \$\lossYoMed{}, or \$\lossYoInc{} when willingness to pay is scaled to local incomes relative to
the usage-weighted income of Claude.ai users, and users working in Hindi lose \$\lossHiInc{} on that basis (Online
Appendix Table~\oaref{tab:w2}). Annual totals require an assumption about OpenRouter's share of global use, and I report
them only in the Online Appendix.

Public intervention can operate on two distinct margins: funding training exposure, that is, getting the models people
use to train on a substantial corpus in a language, or funding the creation of new human-written text where little of
it exists. The adapter pairs measure the first margin directly. Applying the base-level estimate of Table~\ref{tab:pairs}
to frontier models, training on a corpus of about \wpTok{} billion tokens lowers a language's relative error by about
\wpPct{} percent, which is worth a median \$\wpEsV{} in Spanish, \$\wpHiV{} in Hindi and \$\wpYoV{} in Yoruba per
million tokens of use (Table~\ref{tab:wp}). Because the proportional improvement is the same in every language, the
value per token of use is highest where the gap is largest, while the value per corpus token is highest where use is
largest; funding this margin, however, runs into the adoption problem of Section~\ref{sec:shocks}.

\begin{table}[t]
\caption{The Value of Training Exposure, Anchored on the Adapter Pairs}\label{tab:wp}
\centering\adjustbox{max width=\linewidth}{\begin{tabular}{lrrrrr}
\toprule
 & Index points & Value per M tokens & Present value & \multicolumn{2}{c}{\$ million per billion corpus tokens}\\
Language & regained & of use (\$) & (\$ billion) & Unadjusted & Income-adjusted\\
\midrule
Yoruba & 2.59 & 2.44 [0.77, 8.82] & 12.8 & 490.7 & 82.4\\
Burmese & 1.71 & 1.61 [0.51, 5.84] & 0.1 & 2.4 & 0.3\\
Swahili & 1.52 & 1.43 [0.46, 5.19] & 28.4 & 1,091.2 & 76.5\\
Bengali & 1.23 & 1.16 [0.37, 4.18] & 58.8 & 2,262.1 & 405.2\\
Hindi & 1.22 & 1.14 [0.36, 4.14] & 184.8 & 7,107.8 & 1,310.9\\
Arabic & 1.19 & 1.12 [0.35, 4.04] & 185.2 & 7,123.5 & 2,873.3\\
Korean & 1.13 & 1.06 [0.34, 3.83] & 216.6 & 8,331.6 & 6,853.9\\
Japanese & 1.02 & 0.96 [0.30, 3.46] & 181.8 & 6,990.9 & 7,190.5\\
Chinese & 1.00 & 0.94 [0.30, 3.40] & 92.3 & 3,551.8 & 1,780.1\\
Indonesian & 0.99 & 0.93 [0.29, 3.36] & 61.2 & 2,355.2 & 696.7\\
Portuguese & 0.93 & 0.87 [0.28, 3.16] & 181.1 & 6,966.8 & 2,761.8\\
German & 0.91 & 0.86 [0.27, 3.10] & 220.0 & 8,460.9 & 11,580.7\\
Italian & 0.91 & 0.85 [0.27, 3.09] & 85.9 & 3,303.5 & 3,916.6\\
French & 0.90 & 0.85 [0.27, 3.06] & 254.6 & 9,790.7 & 6,330.5\\
Spanish & 0.83 & 0.78 [0.25, 2.81] & 346.0 & 13,307.7 & 7,806.1\\
\bottomrule
\end{tabular}}
\tabnote{Effect of training on a corpus of about \wpTok{} billion tokens in a language (Table~\ref{tab:pairs}, column 2),
applied to frontier models in each AA language. Index points regained: index times the change in accuracy relative to
English. Value per million tokens of use: index points times willingness to pay per index point (Online
Appendix Table~\oaref{tab:blp}); median and 90 percent interval over 2,000 draws of the effect, the price coefficient and mean taste. Present
value at 5 percent under the baseline aggregation (OpenRouter share of global tokens $\phi=1$ percent, share of use in
the own language $\theta=0.5$); present values and values per corpus token scale with $\theta/\phi$ (Online Appendix
Table~\oaref{tab:wsens}), while values per token of use and the ranking
of languages do not. Present value and value per corpus token use each language's share of Claude.ai usage to convert
the per-token value into a total, as in Table~\oaref{tab:w2}; Online Appendix Table~\oaref{tab:altweight} reports an
alternative usage weight. Income-adjusted: willingness to pay scaled by speakers' income relative to Claude.ai users. The
estimate comes from mid-sized open models; applying it to frontier models is an extrapolation.}
\end{table}

The second margin, funding new text itself, pays off on a different scale: at the cross-sectional elasticity, doubling
a language's text regains about \wRatioMed{} times as much quality as a tenfold rise in demand for AI. Proposition~5
turns this into a policy rule. Because consumer surplus accounts for most of the value of text and no lab has a large
stake in a small language, the optimal subsidy per log point of text is close to its full social value; since the
elasticity is the main source of uncertainty here, I report a range, with the upper end using the cross-sectional
elasticity and the lower end the pooled within-language elasticity from disclosed training mixes
(Online Appendix Table~\oaref{tab:wdelta}). Per word, the optimal subsidy is \$\wdBeSwLo{} to \$\beSwMed{} for Swahili
and \$\wdBeHiLo{} to \$\beHiMed{} for Hindi (\$\wdBeSwIncLo{} to \$\beSwInc{} and \$\wdBeHiIncLo{} to \$\beHiInc{} with
income adjustment), against \$\wdBeZhLo{} to \$\beZhMed{} for Chinese (\$\wdBeZhIncLo{} to \$\beZhInc{}). The levels
depend on the elasticity and on the aggregation assumptions, including how much of each language's use the aggregation
credits it with; Claude.ai, the source of those shares, is not offered in mainland China or Myanmar, so Chinese and
Burmese are the languages most likely to be underweighted. Reweighting by the Microsoft AI Diffusion Report's
income-weighted adoption, which is not tied to one platform's availability, raises Chinese's share from \altZhShare{} to
\altZhShareAi{} percent and its subsidy, over the same elasticity range, from \$\wdBeZhLo{}--\$\beZhMed{} to
\$\altBeZhAiLo{}--\$\altBeZhAi{} (Online Appendix Table~\oaref{tab:altweight}); at the cross-sectional elasticity, the
gap with Swahili narrows from \altSwZh{}-fold to \altSwZhAi{}-fold. Reweighting and the income adjustment partly offset
each other, since the languages this reweighting favors tend to have higher income: applying both at once, Swahili's
subsidy is \altSwZhBoth{} times Chinese's and Hindi's is \altHiZhBoth{} times Chinese's. The ranking survives every
combination of the two adjustments, but the size of the gap does not: it is at least an order of magnitude under either
adjustment alone, and five to six times under both together.

The results of Section~\ref{sec:shocks} put two conditions on how such a subsidy should be spent. It should buy
informative human text, such as digitized books, transcripts and human translations, and not templates or copies of
what the web already holds. And the text has to reach the models people use. That means releasing it under open
licenses through the pipelines large labs already draw on, rather than as stand-alone national corpora or national
adaptations that few people use. Proposition~5 prices only the nonrival input, the text itself, which any lab can read
once it is published; it does not price a lab's decision to train on it. Section~\ref{sec:shocks} shows why that
decision is not automatic: model capacity is rivalrous, so upweighting a small language has an opportunity cost in
English, reasoning and code that published text does not remove. A subsidy sized at the social value of text,
Proposition~5's rule, therefore buys the nonrival input without buying its use; closing the gaps may require paying
labs for inclusion in training as well as paying for the text.

\section{Discussion}\label{sec:discussion}

\textit{Why targeted effort is weak.} In these models, ability in a language is largely a by-product of pretraining on
whatever text exists. The tools that labs control language by language, such as instruction data, evaluation and
feedback from native speakers, act on top of what pretraining provides. They move relative error by a fraction of what
the underlying text does. Fixed costs keep each lab's list of languages short, and the lists favor languages that are
already well represented.

\textit{Machine translation and synthetic data.} Labs can create text in a language by translating English data or by
generating it with models, and demand could act through this channel without any new human writing. If labs translated
data in proportion to demand, the demand coefficient would be negative once web text is controlled for. It is not,
including among models released in 2025 and 2026. Synthetic data is the most likely way in which demand could start to
steer language capability, and the tests of Section~\ref{sec:lang} would detect it.

\textit{Knowledge and conversation.} The benchmarks measure knowledge and comprehension, mostly in multiple-choice
form. Human votes on conversations measure something broader, because they also reward post-training alignment, style
and instruction following. Within a language, a model's relative strength in LMArena votes rises with its relative
benchmark accuracy, but weakly and imprecisely (coefficient \arVal{}, standard error \arValSe{}; Online Appendix
Table~\oaref{tab:arena}). Chinese developers' models are preferred in Chinese conversations by \arCn{} (standard error
\arCnSe{}), although their benchmark advantage in Chinese is not significant once each language has its own slope.
This is consistent with labs responding to home demand in post-training, one of the cheap decisions of
Section~\ref{sec:mech}. Post-training can change how a model converses in a language. I find no evidence that it
supplies the knowledge and comprehension that come from pretraining text, and that is where the gaps across languages
are. The external benchmarks cover models that their authors chose to evaluate, but model fixed effects remove anything
common to all languages, and the text gradient is similar across five benchmarks with different sets of models.

\textit{Beyond languages.} The same question can be asked of tasks rather than languages. During the surge in demand
for coding, programming went from \orShareFirst{} percent of categorized OpenRouter tokens in May 2025 to about
\orShareLate{} percent in 2026, yet the coding frontier did not accelerate relative to other benchmarks; what did
respond was the input side, where verifiable and agentic coding datasets grew faster than datasets in any other domain
(Online Appendix~\oaref{app:tasks}). Demand reshaped what developers built well before it showed up in measured
capability.

\textit{Limitations.} Taken one at a time, each part of the evidence has clear limits. The cross-language gradient is
robust but observational. The adapter comparisons come closer to isolating the effect of exposure, but they rely on
mid-sized open models that developers chose to release, and they pin down the dose response only marginally. Direct
evidence on training shares is confined to open projects, so closed frontier labs, which serve most commercial traffic
and do not disclose their data, appear only in the cross-section. My demand measures capture consumer adoption and
public chat logs rather than enterprise spending by language, and I have no sharp shock to demand for AI in a
particular language; the shocks to text show more clearly which additions fail than which succeed; and the welfare
figures extrapolate willingness to pay from API users. Each of these limits, however, applies to a different piece of
the evidence. Because the cross-section, the within-model comparisons and the shocks to text rest on different
identifying assumptions, all three would have to be biased in the same direction for a substantial demand-pull effect
to go undetected.

\section{Conclusion}\label{sec:conclusion}

Demand for AI is large, measured almost in real time and uneven across languages, so induced-innovation theory predicts
that progress should follow it; across up to \nLangsX{} languages, it does not. What explains the quality of models in
a language instead is the amount of human-written text in it, because models learn a language by training on it and
how much a model trains on each language is set by the text that exists rather than by the market for it; labs do
respond to demand, but only on margins that change quality little. Nor have public efforts to add text closed these
gaps: templated text barely helps, repackaged web text does nothing, government corpora reached only the regional
models built for them, and the adaptations of open models that communities and public institutions publish follow the
same text and reach almost no one.

This is a specific failure of the mechanism Hicks and Acemoglu describe, not a general one. Market size steers
invention where the inputs that set its cost can be assembled on demand, as in pharmaceuticals or energy; here the
binding input is a stock of text accumulated over decades, available to every lab at once, and no firm's market alone
is large enough to justify adding to it. Because published text is a public good in this sense, its value to the users
of small languages is internalized by no one, and that value remains high in low-resource languages even after
adjusting for income. Changing the direction of AI progress therefore requires paying for new human text in those
languages and for its inclusion in the training data of the models people actually use, not waiting for demand to
direct it on its own.

\ifdefined\CombinedBuild\else
\singlespacing
\enlargethispage{2\baselineskip}
{\small
\bibliographystyle{aer}
\bibliography{references}
}

\end{document}
\fi

\clearpage
\singlespacing
{\small
\bibliographystyle{aer}
\bibliography{references}
}

\clearpage
\ifdefined\CombinedBuild\else
\documentclass[12pt]{article}

\fi
\renewcommand{\thesection}{\Alph{section}}
\renewcommand{\thesubsection}{\thesection.\arabic{subsection}}
\makeatletter\renewcommand{\p@subsection}{}\makeatother
\setcounter{section}{0}
\renewcommand{\theHsection}{Appendix.\arabic{section}}
\renewcommand{\theHsubsection}{Appendix.\arabic{section}.\arabic{subsection}}

\ifdefined\CombinedBuild\else
\begin{document}
\fi
\begin{center}
{\large\textbf{Online Appendix}}\\[0.6em]
{\normalsize\textit{Text, Not Demand: Why Market Size Does Not Steer AI Progress across Languages}}\\[0.3em]
{\normalsize \AuthorName}\\[0.3em]
{\normalsize December 2026}
\end{center}
\vspace{1em}
\ifdefined\CombinedBuild\else
\begin{singlespace}\small
\renewcommand{\contentsname}{Contents of the Online Appendix}
\renewcommand{\listtablename}{Tables of the Online Appendix}
\tableofcontents
\listoftables
\end{singlespace}
\fi
\clearpage
\onehalfspacing
\renewcommand{\thetable}{A\arabic{table}}\renewcommand{\thefigure}{A\arabic{figure}}
\renewcommand{\theequation}{A\arabic{equation}}
\setcounter{table}{0}\setcounter{figure}{0}\setcounter{equation}{0}
\renewcommand{\theHtable}{Appendix.\arabic{table}}
\renewcommand{\theHfigure}{Appendix.\arabic{figure}}
\renewcommand{\theHequation}{Appendix.\arabic{equation}}
\section{Additional Tables and Figures}\label{app:tables}

\begin{table}[H]
\caption{Within Languages: Training Mixes Disclosed by Developers}\label{tab:tm}
\centering\adjustbox{max width=\linewidth}{\begin{tabular}{lcccccc}
\toprule
 & (1) & (2) & (3) & (4) & (5) & (6)\\
 & Pooled & Pooled & Pooled & PIQA base & Belebele & Pooled\\
 & seen langs & excl. approx. & from scratch & seen langs & seen langs & all langs\\
\midrule
Log share of the language in the model's training data & $-$0.035 & $-$0.034 & $-$0.064$^{*}$ & $-$0.053$^{**}$ & 0.025 & 0.012\\
 & {\footnotesize (0.025)} & {\footnotesize (0.025)} & {\footnotesize (0.035)} & {\footnotesize (0.016)} & {\footnotesize (0.023)} & {\footnotesize (0.013)}\\[2pt]
Language in the training mix &  &  &  &  &  & $-$0.165$^{***}$\\
 &  &  &  &  &  & {\footnotesize (0.089)}\\[2pt]
\midrule
Model FE, language FE & Yes & Yes & Yes & Yes & Yes & Yes\\
Observations & 515 & 280 & 439 & 297 & 36 & 2,975\\
\bottomrule
\end{tabular}}
\tabnote{Dependent variable: log relative error to English. Model and language fixed effects (sample-specific when
pooled across Global PIQA base, instruct and translated items and Belebele). Share: the language's share of the model's
training data as disclosed in technical reports and model cards, using sampled or target training shares where
reported, then stage mixes, then corpus amounts; instruction-tuning mixes excluded. Columns 1--5: languages in the
model's training mix. Column 2 drops EuroLLM (shares read from a chart) and Apertus (source-corpus counts). Column 3
keeps lines trained from scratch. Column 6 includes every panel language for lines that disclose at least five
languages, with the log share set to zero for languages not in the mix. Two-way clustered standard errors (language and
model) in parentheses; stars from wild cluster bootstrap by language.}
\end{table}

\begin{table}[H]
\caption{Capability Slopes by Language}\label{tab:s}
\centering\adjustbox{max width=\linewidth}{\begin{tabular}{lccccc}
\toprule
 & (1) & (2) & (3) & (4) & (5)\\
 & PIQA base & MMLU-ProX & AA & PIQA base & AA\\
 & $\lambda_l$ & $\lambda_l$ & $\lambda_l$ & gap trend & gap trend\\
\midrule
Speakers (std. log) & $-$0.097 & 0.060 & 0.045 & 0.028 & $-$0.073\\
 & {\footnotesize (0.062)} & {\footnotesize (0.064)} & {\footnotesize (0.020)} & {\footnotesize (0.028)} & {\footnotesize (0.034)}\\[2pt]
CC share (std. log) & 0.462 & $-$0.358 & $-$0.261 & $-$0.133 & 0.203\\
 & {\footnotesize (0.054)} & {\footnotesize (0.062)} & {\footnotesize (0.020)} & {\footnotesize (0.027)} & {\footnotesize (0.029)}\\[2pt]
\midrule
Languages & 76 & 28 & 15 & 76 & 15\\
\bottomrule
\end{tabular}}
\tabnote{Columns 1--3: dependent variable is the language's capability slope $\lambda_l$, from regressing its
chance-corrected logit accuracy on the model's English logit accuracy across models. Columns 4--5: annual trend of the
logit gap to English across model release dates. One observation per language; heteroskedasticity-robust standard
errors.}
\end{table}

\begin{figure}[H]
\centering\includegraphics[width=\linewidth]{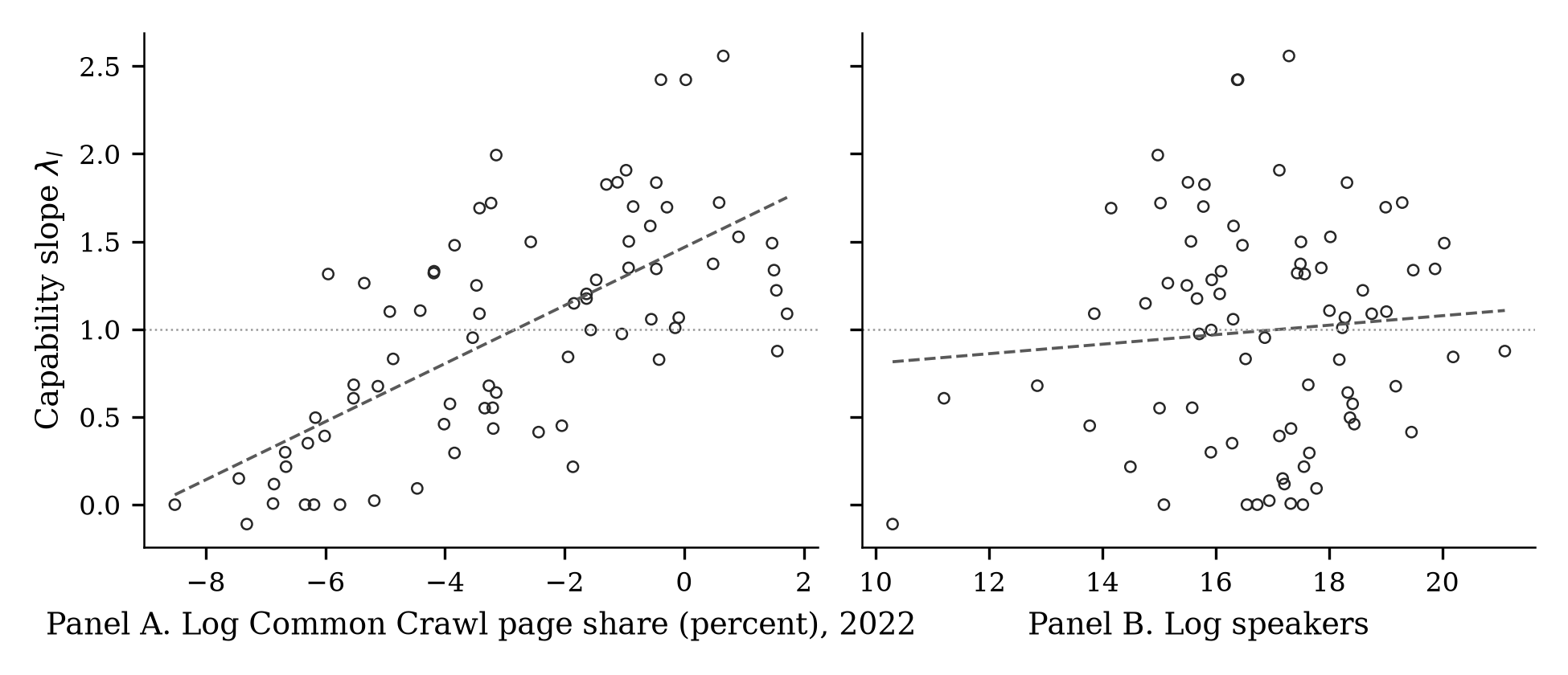}
\caption{Capability Slopes in Global PIQA}\label{fig:slopes}
\tabnote{Each point is a language. A slope of 1 means the language keeps pace with English as models improve.}
\end{figure}

\begin{table}[H]
\caption{Declared Support within Model Families}\label{tab:fd}
\centering\adjustbox{max width=\linewidth}{\begin{tabular}{lccccc}
\toprule
 & (1) & (2) & (3) & (4) & (5)\\
 & Pooled & Pooled & PIQA instr. & MMLU-ProX & PIQA base\\
\midrule
Declared supported language & $-$0.087$^{***}$ & 0.174$^{***}$ & $-$0.079$^{*}$ & $-$0.074$^{***}$ & $-$0.555$^{***}$\\
 & {\footnotesize (0.029)} & {\footnotesize (0.052)} & {\footnotesize (0.049)} & {\footnotesize (0.025)} & {\footnotesize (0.075)}\\[2pt]
Declared only in the next line (lead) &  & 0.079$^{**}$ &  &  & \\
 &  & {\footnotesize (0.045)} &  &  & \\[2pt]
\midrule
Model FE & Yes & Yes & Yes & Yes & Yes\\
Family $\times$ language FE & Yes & Yes & Yes & Yes & Yes\\
Observations & 6,921 & 2,608 & 5,049 & 924 & 4,497\\
\bottomrule
\end{tabular}}
\tabnote{Dependent variable: log relative error to English. Model fixed effects and family-by-language fixed effects;
the declared-support coefficient is identified from languages whose status changes across a family's release lines.
Column 2 restricts to lines that have a successor and adds an indicator for languages that the next line declares but
the current one does not. Standard errors clustered by language; *** $p<0.01$, ** $p<0.05$, * $p<0.1$ from wild
cluster bootstrap. The sign change in column 2 shows that the within-family estimate depends on which generations
identify it. With only lines that have a successor, identification comes from languages that an earlier line declared,
and the positive coefficient on the lead indicates that developers add to the next line languages in which the current
line is weak. Declarations respond to performance, so neither column identifies the causal effect of targeting; the
paper uses the cross-model estimate only as an upper bound.}
\end{table}

\begin{table}[H]
\caption{Bot-Generated Wikipedia Articles}\label{tab:wb}
\centering\adjustbox{max width=\linewidth}{\begin{tabular}{lcccccc}
\toprule
 & (1) & (2) & (3) & (4) & (5) & (6)\\
 & PIQA base & PIQA instr. & PIQA transl. & Belebele & Belebele & PIQA transl.\\
\midrule
Bot-created Wikipedia pages (std. log) & 0.012 & $-$0.050 & $-$0.009 & $-$0.042 &  & \\
 & {\footnotesize (0.030) [0.731]} & {\footnotesize (0.075) [0.527]} & {\footnotesize (0.023) [0.713]} & {\footnotesize (0.033) [0.190]} &  & \\[2pt]
Bot-inflated edition &  &  &  &  & $-$0.158 & $-$0.016\\
 &  &  &  &  & {\footnotesize (0.095) [0.178]} & {\footnotesize (0.034) [0.679]}\\[2pt]
Human-created pages (std. log) & $-$0.265$^{***}$ & 0.030 & $-$0.139$^{***}$ & $-$0.152$^{**}$ & $-$0.171$^{***}$ & $-$0.145$^{***}$\\
 & {\footnotesize (0.057)} & {\footnotesize (0.124)} & {\footnotesize (0.047)} & {\footnotesize (0.062)} & {\footnotesize (0.054)} & {\footnotesize (0.040)}\\[2pt]
Web documents (std. log) & 0.091$^{*}$ & $-$0.206$^{**}$ & $-$0.109$^{***}$ & $-$0.192$^{***}$ & $-$0.198$^{***}$ & $-$0.108$^{***}$\\
 & {\footnotesize (0.052)} & {\footnotesize (0.097)} & {\footnotesize (0.040)} & {\footnotesize (0.052)} & {\footnotesize (0.053)} & {\footnotesize (0.039)}\\[2pt]
Speakers (std. log) & 0.033 & $-$0.038 & $-$0.006 & 0.031 & 0.032 & $-$0.005\\
 & {\footnotesize (0.022)} & {\footnotesize (0.047)} & {\footnotesize (0.020)} & {\footnotesize (0.031)} & {\footnotesize (0.030)} & {\footnotesize (0.020)}\\[2pt]
\midrule
Languages & 61 & 61 & 59 & 72 & 72 & 59\\
Observations & 4,024 & 4,392 & 2,832 & 216 & 216 & 2,832\\
\bottomrule
\end{tabular}}
\tabnote{Dependent variable: log relative error to English at the level of individual languages. Wikipedia pages are
content pages created by bots and by people through 2022 (Wikimedia REST API). Web documents: MADLAD-400 (clean).
Bot-inflated editions in the samples: Swedish, Cebuano and Waray (Lsjbot), Vietnamese and Dutch. Model fixed effects;
standard errors clustered by language; bootstrap $p$-value for the first regressor.}
\end{table}

\begin{table}[H]
\caption{Welfare Cost of Language Gaps and the Value of Text}\label{tab:w2}
\centering\adjustbox{max width=\linewidth}{\begin{tabular}{lrrrrr}
\toprule
 & \multicolumn{2}{c}{Loss per M tokens (\$)} & \multicolumn{2}{c}{Break-even \$ per word} & Income\\
Language & Median [90\% interval] & Income-adjusted & Median [90\% interval] & Income-adjusted & ratio\\
\midrule
Yoruba & 7.54 [2.69, 23.86] & 1.27 & 81.72 [28.30, 264] & 13.72 & 0.17\\
Burmese & 4.01 [1.43, 12.69] & 0.47 & 0.02 [0.01, 0.07] & 0.00 & 0.12\\
Swahili & 3.19 [1.14, 10.10] & 0.22 & 16.12 [5.58, 52.03] & 1.13 & 0.07\\
Bengali & 2.00 [0.71, 6.32] & 0.36 & 3.26 [1.13, 10.52] & 0.58 & 0.18\\
Hindi & 1.95 [0.70, 6.16] & 0.36 & 5.44 [1.88, 17.56] & 1.00 & 0.18\\
Arabic & 1.81 [0.65, 5.74] & 0.73 & 1.72 [0.60, 5.56] & 0.70 & 0.40\\
Korean & 1.54 [0.55, 4.88] & 1.27 & 1.44 [0.50, 4.66] & 1.19 & 0.82\\
Japanese & 1.11 [0.40, 3.51] & 1.14 & 0.43 [0.15, 1.39] & 0.44 & 1.03\\
Chinese & 1.04 [0.37, 3.30] & 0.52 & 0.10 [0.03, 0.31] & 0.05 & 0.50\\
Indonesian & 1.01 [0.36, 3.20] & 0.30 & 0.34 [0.12, 1.09] & 0.10 & 0.30\\
Portuguese & 0.77 [0.27, 2.43] & 0.30 & 0.54 [0.19, 1.75] & 0.21 & 0.40\\
German & 0.69 [0.24, 2.17] & 0.94 & 0.30 [0.10, 0.95] & 0.40 & 1.37\\
Italian & 0.67 [0.24, 2.12] & 0.80 & 0.21 [0.07, 0.68] & 0.25 & 1.19\\
French & 0.66 [0.23, 2.08] & 0.42 & 0.39 [0.13, 1.25] & 0.25 & 0.65\\
Spanish & 0.37 [0.13, 1.16] & 0.21 & 0.45 [0.15, 1.44] & 0.26 & 0.59\\
\bottomrule
\end{tabular}}
\tabnote{Frontier models (top quartile of the AA Intelligence Index). Loss per million tokens: index points lost
(index times one minus accuracy relative to English) times willingness to pay per index point. Break-even price:
present value at 5 percent of the annual surplus gain from doubling the language's text, divided by its FineWeb-2 word
count, under the aggregation assumptions in the paper; it estimates the optimal subsidy per word (Proposition~5 of the paper).
Medians and 90 percent intervals over 2,000 draws of the price coefficient, mean taste and $\delta$.
Income-adjusted: willingness to pay scaled by income per head of the language's speakers relative to Claude.ai users
(income ratio in the last column). Burmese has almost no measured Claude.ai usage, so its break-even price is close
to zero.}
\end{table}

\begin{table}[H]
\caption{AA Languages: Market Size, Text and Model Performance}\label{tab:lang}
\centering\adjustbox{max width=\linewidth}{\begin{tabular}{llrrrrrrr}
\toprule
 & Language & Speakers & Internet & Online GDP & CC share & Wikipedia & Mean & ln rel.\\
 & & (m) & users (m) & (\$bn PPP) & (\%) & articles (k) & score & error\\
\midrule
en & English & 1,703 & 1,144 & 47,105 & 46.628 & 7,264 & 0.880 & --\\
de & German & 140 & 128 & 7,992 & 5.590 & 3,166 & 0.849 & 0.236\\
zh & Chinese & 1,321 & 1,007 & 23,208 & 4.748 & 1,566 & 0.833 & 0.339\\
ja & Japanese & 119 & 101 & 4,736 & 4.675 & 1,528 & 0.827 & 0.371\\
fr & French & 291 & 180 & 7,342 & 4.493 & 2,790 & 0.846 & 0.248\\
es & Spanish & 502 & 400 & 11,351 & 4.353 & 2,150 & 0.859 & 0.166\\
it & Italian & 67 & 58 & 3,131 & 2.481 & 1,996 & 0.851 & 0.208\\
pt & Portuguese & 239 & 176 & 3,391 & 1.795 & 1,189 & 0.846 & 0.250\\
id & Indonesian & 179 & 119 & 1,603 & 0.750 & 805 & 0.833 & 0.333\\
ko & Korean & 79 & 74 & 2,842 & 0.657 & 774 & 0.815 & 0.451\\
ar & Arabic & 427 & 306 & 6,707 & 0.628 & 1,340 & 0.805 & 0.490\\
hi & Hindi & 586 & 328 & 2,755 & 0.144 & 172 & 0.791 & 0.549\\
bn & Bengali & 282 & 134 & 1,103 & 0.088 & 193 & 0.778 & 0.598\\
my & Burmese & 35 & 16 & 85 & 0.011 & 113 & 0.691 & 0.919\\
sw & Swahili & 181 & 39 & 136 & 0.007 & 134 & 0.709 & 0.873\\
yo & Yoruba & 30 & 12 & 89 & 0.001 & 41 & 0.553 & 1.348\\
\bottomrule
\end{tabular}}
\tabnote{Speakers include second-language speakers (CLDR territory shares times World Bank population). Online GDP is
PPP GDP times the speaker share times the internet share. CC share: average page share in the six 2022 Common Crawl
crawls. Mean score and mean log relative error over \nModels{} AA models.}
\end{table}

\begin{figure}[H]
\centering\includegraphics[width=\linewidth]{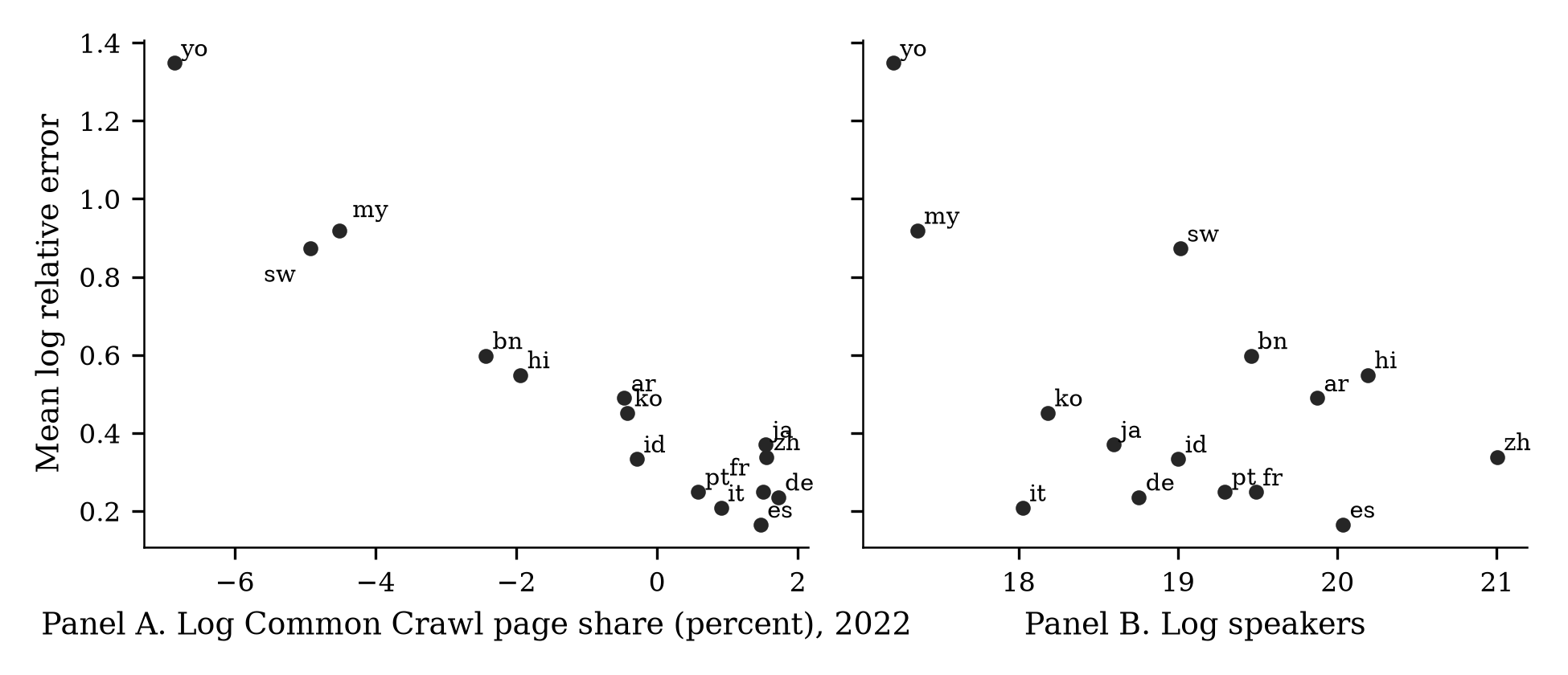}
\caption{Relative Error by Language in the AA Index}\label{fig:aa}
\tabnote{Each point is a language; mean log relative error across \nModels{} frontier models.}
\end{figure}

\begin{table}[H]
\caption{Text versus Demand on a Common Set of Languages}\label{tab:common}
\centering\adjustbox{max width=\linewidth}{\begin{tabular}{lcccccc}
\toprule
 & (1) & (2) & (3) & (4) & (5) & (6)\\
 & Speakers & AI users & Claude usage & Users 2019 & WildChat & LMArena\\
\midrule
Demand (std. log) & 0.048$^{**}$ & 0.068$^{***}$ & 0.070$^{*}$ & 0.086$^{**}$ & 0.008 & 0.028\\
 & {\footnotesize (0.021)} & {\footnotesize (0.030)} & {\footnotesize (0.031)} & {\footnotesize (0.040)} & {\footnotesize (0.028)} & {\footnotesize (0.047)}\\[2pt]
Text: Common Crawl share (std. log) & $-$0.201$^{***}$ & $-$0.234$^{***}$ & $-$0.232$^{***}$ & $-$0.256$^{***}$ & $-$0.185$^{***}$ & $-$0.210$^{***}$\\
 & {\footnotesize (0.036)} & {\footnotesize (0.044)} & {\footnotesize (0.043)} & {\footnotesize (0.055)} & {\footnotesize (0.050)} & {\footnotesize (0.071)}\\[2pt]
\midrule
MDE for demand (80\% power) & 0.058 & 0.085 & 0.088 & 0.112 & 0.079 & 0.131\\
Languages & 61 & 61 & 61 & 61 & 61 & 61\\
Observations & 4,799 & 4,799 & 4,799 & 4,799 & 4,799 & 4,799\\
\bottomrule
\end{tabular}}
\tabnote{Pooled external benchmarks (Global PIQA base, MMLU-ProX, Belebele, M-GATE), restricted to languages with every demand measure. Benchmark-specific model fixed effects; standard errors clustered by language. MDE: minimum detectable demand effect at 80 percent power.}
\end{table}

\begin{table}[H]
\caption{Welfare: Point Estimates}\label{tab:w}
\centering\adjustbox{max width=\linewidth}{\begin{tabular}{lrrrrrr}
\toprule
 & Index points & Loss per & Index points & Index points & Break-even & Usage\\
Language & lost & M tokens (\$) & regained: & regained: & \$ per word & share\\
 & & & 2$\times$ text & 10$\times$ demand & (permanent) & (\%)\\
\midrule
Yoruba & 7.89 & 4.90--11.25 & 0.81 & 0.098 & 53.63--123.23 & 0.08\\
Burmese & 4.19 & 2.60--5.98 & 0.54 & 0.065 & 0.01--0.03 & 0.00\\
Swahili & 3.34 & 2.07--4.76 & 0.48 & 0.058 & 10.58--24.30 & 0.32\\
Bengali & 2.09 & 1.30--2.98 & 0.38 & 0.047 & 2.14--4.91 & 0.82\\
Hindi & 2.04 & 1.26--2.91 & 0.38 & 0.046 & 3.57--8.20 & 2.61\\
Arabic & 1.90 & 1.18--2.70 & 0.37 & 0.045 & 1.13--2.60 & 2.68\\
Korean & 1.61 & 1.00--2.30 & 0.35 & 0.043 & 0.95--2.18 & 3.31\\
Japanese & 1.16 & 0.72--1.65 & 0.32 & 0.039 & 0.28--0.65 & 3.07\\
Chinese & 1.09 & 0.68--1.56 & 0.31 & 0.038 & 0.06--0.15 & 1.59\\
Indonesian & 1.06 & 0.66--1.51 & 0.31 & 0.037 & 0.22--0.51 & 1.07\\
Portuguese & 0.80 & 0.50--1.15 & 0.29 & 0.035 & 0.36--0.82 & 3.35\\
German & 0.72 & 0.44--1.02 & 0.28 & 0.035 & 0.19--0.44 & 4.16\\
Italian & 0.70 & 0.44--1.00 & 0.28 & 0.034 & 0.14--0.32 & 1.63\\
French & 0.69 & 0.43--0.98 & 0.28 & 0.034 & 0.25--0.58 & 4.87\\
Spanish & 0.38 & 0.24--0.55 & 0.26 & 0.031 & 0.29--0.67 & 7.20\\
\bottomrule
\end{tabular}}
\tabnote{Point estimates underlying Table~\ref{tab:w2}: index points lost and regained, loss per million tokens at low and high willingness to pay, break-even price per word, and Claude.ai usage share.}
\end{table}

\begin{table}[H]
\caption{AA Sample: Market Size, Text and Relative Error}\label{tab:cross}
\centering\adjustbox{max width=\linewidth}{\begin{tabular}{lcccccccc}
\toprule
 & (1) & (2) & (3) & (4) & (5) & (6) & (7) & (8)\\
 & All & All & All & All & All & Open & Closed & Top 25\%\\
\midrule
Speakers (std. log) & $-$0.171 &  & $-$0.018 &  &  & $-$0.012 & $-$0.026 & $-$0.023\\
 & {\footnotesize (0.092) [0.218]} &  & {\footnotesize (0.032) [0.617]} &  &  & {\footnotesize (0.030) [0.713]} & {\footnotesize (0.036) [0.538]} & {\footnotesize (0.032) [0.552]}\\[2pt]
Internet users (std. log) &  &  &  & $-$0.014 &  &  &  & \\
 &  &  &  & {\footnotesize (0.039) [0.745]} &  &  &  & \\[2pt]
Online market GDP (std. log) &  &  &  &  & 0.057 &  &  & \\
 &  &  &  &  & {\footnotesize (0.067) [0.431]} &  &  & \\[2pt]
Common Crawl share (std. log) &  & $-$0.316$^{***}$ & $-$0.307$^{***}$ & $-$0.306$^{***}$ & $-$0.369$^{***}$ & $-$0.327$^{***}$ & $-$0.277$^{***}$ & $-$0.256$^{***}$\\
 &  & {\footnotesize (0.033) [0.001]} & {\footnotesize (0.032) [0.001]} & {\footnotesize (0.040) [0.000]} & {\footnotesize (0.080) [0.003]} & {\footnotesize (0.029) [0.001]} & {\footnotesize (0.037) [0.002]} & {\footnotesize (0.036) [0.002]}\\[2pt]
\midrule
Model FE & Yes & Yes & Yes & Yes & Yes & Yes & Yes & Yes\\
Observations & 1,695 & 1,695 & 1,695 & 1,695 & 1,695 & 1,020 & 675 & 435\\
Models & 113 & 113 & 113 & 113 & 113 & 68 & 45 & 29\\
\bottomrule
\end{tabular}}
\tabnote{Model fixed effects; standard errors clustered by language; wild cluster bootstrap $p$-values in brackets.
Columns 6--8: open-weight models, proprietary models, top quartile of the Intelligence Index. Speakers are taken from
the 15-language covariate file of the AA sample, whereas Table~\mref{tab:main} of the paper uses the covariate file
for all languages; the coefficients therefore differ in the third decimal.}
\end{table}

\begin{table}[H]
\caption{External Benchmarks}\label{tab:x}
\centering\adjustbox{max width=\linewidth}{\begin{tabular}{lcccccc}
\toprule
 & (1) & (2) & (3) & (4) & (5) & (6)\\
 & Global PIQA & Global PIQA & MMLU-ProX & Belebele & M-GATE & Pooled\\
 & base & instruct &  &  & grammar & (1),(3)--(5)\\
\midrule
Speakers (std. log) & 0.047$^{**}$ & $-$0.014 & 0.031 & 0.043$^{*}$ & $-$0.010 & 0.048$^{**}$\\
 & {\footnotesize (0.020) [0.026]} & {\footnotesize (0.047) [0.754]} & {\footnotesize (0.019) [0.166]} & {\footnotesize (0.025) [0.086]} & {\footnotesize (0.043) [0.804]} & {\footnotesize (0.017) [0.010]}\\[2pt]
Common Crawl share (std. log) & $-$0.141$^{***}$ & $-$0.213$^{***}$ & $-$0.210$^{***}$ & $-$0.323$^{***}$ & $-$0.034 & $-$0.175$^{***}$\\
 & {\footnotesize (0.028) [0.000]} & {\footnotesize (0.036) [0.000]} & {\footnotesize (0.020) [0.000]} & {\footnotesize (0.027) [0.000]} & {\footnotesize (0.052) [0.527]} & {\footnotesize (0.025) [0.000]}\\[2pt]
\midrule
Languages & 76 & 76 & 28 & 100 & 28 & 109\\
Models & 67 & 72 & 39 & 3 & 17 & --\\
Observations & 4,987 & 5,472 & 1,092 & 300 & 476 & 6,855\\
\bottomrule
\end{tabular}}
\tabnote{Model fixed effects; column 6 pools columns 1 and 3--5. Standard errors clustered by language; bootstrap
$p$-values in brackets. M-GATE scores (MCC) mapped to $(\mathrm{MCC}+1)/2$.}
\end{table}

\begin{table}[H]
\caption{Direct Measures of AI Demand}\label{tab:m}
\centering\adjustbox{max width=\linewidth}{\begin{tabular}{lcccccccc}
\toprule
 & (1) & (2) & (3) & (4) & (5) & (6) & (7) & (8)\\
 & AA & PIQA base & PIQA instr. & MMLU-ProX & Belebele & Pooled & Pooled & Pooled\\
\midrule
AI users $\times$ income (std. log) & 0.042 & 0.052$^{**}$ & $-$0.007 & 0.063$^{**}$ & $-$0.033 & 0.056$^{**}$ &  & 0.049$^{**}$\\
 & {\footnotesize (0.069) [0.571]} & {\footnotesize (0.027) [0.038]} & {\footnotesize (0.070) [0.926]} & {\footnotesize (0.022) [0.030]} & {\footnotesize (0.032) [0.381]} & {\footnotesize (0.026) [0.030]} &  & {\footnotesize (0.025) [0.036]}\\[2pt]
Claude usage share (std. log) &  &  &  &  &  &  & 0.025 & \\
 &  &  &  &  &  &  & {\footnotesize (0.031) [0.461]} & \\[2pt]
Common Crawl share (std. log) & $-$0.355$^{***}$ & $-$0.163$^{***}$ & $-$0.214$^{***}$ & $-$0.247$^{***}$ & $-$0.288$^{***}$ & $-$0.236$^{***}$ & $-$0.212$^{***}$ & $-$0.204$^{***}$\\
 & {\footnotesize (0.083) [0.000]} & {\footnotesize (0.035) [0.000]} & {\footnotesize (0.058) [0.000]} & {\footnotesize (0.027) [0.000]} & {\footnotesize (0.034) [0.000]} & {\footnotesize (0.033) [0.000]} & {\footnotesize (0.032) [0.000]} & {\footnotesize (0.038) [0.000]}\\[2pt]
Tokenizer premium (std. log) &  &  &  &  &  &  &  & 0.063$^{***}$\\
 &  &  &  &  &  &  &  & {\footnotesize (0.018) [0.000]}\\[2pt]
\midrule
Languages & 15 & 75 & 75 & 28 & 97 & 105 & 105 & 104\\
Observations & 1,695 & 4,920 & 5,400 & 1,092 & 291 & 8,423 & 8,423 & 8,356\\
\bottomrule
\end{tabular}}
\tabnote{AI users $\times$ income: working-age adults using generative AI (Microsoft, 2025H1) times PPP income per head,
mapped to languages. Claude usage share: Anthropic Economic Index, August 2025. Tokenizer premium: cl100k tokens
relative to English on FLORES-200 \citep{petrov2023tokenizers}. Columns 6--8 pool the AA index and the external
benchmarks except instruction-tuned Global PIQA, with benchmark-specific model fixed effects, over the languages that
have all direct demand measures; Table~\mref{tab:main} of the paper, column 4, pools the external benchmarks only, so
its text coefficient differs. Standard errors clustered by language.}
\end{table}

\begin{table}[H]
\caption{Native versus Translated Items in Global PIQA}\label{tab:t}
\centering\adjustbox{max width=\linewidth}{\begin{tabular}{lcccccc}
\toprule
 & (1) & (2) & (3) & (4) & (5) & (6)\\
 & Native & Translated & Stacked & Native & Translated & Stacked\\
 & instruct & instruct & instruct & base & base & base\\
\midrule
Speakers (std. log) & $-$0.050 & 0.014 & $-$0.050 & 0.045$^{**}$ & 0.000 & 0.045\\
 & {\footnotesize (0.042) [0.253]} & {\footnotesize (0.015) [0.353]} & {\footnotesize (0.042)} & {\footnotesize (0.020) [0.048]} & {\footnotesize (0.003) [0.910]} & {\footnotesize (0.020)}\\[2pt]
CC share (std. log) & $-$0.218$^{***}$ & $-$0.224$^{***}$ & $-$0.218 & $-$0.123$^{***}$ & $-$0.021$^{***}$ & $-$0.123\\
 & {\footnotesize (0.038) [0.000]} & {\footnotesize (0.011) [0.000]} & {\footnotesize (0.038)} & {\footnotesize (0.029) [0.000]} & {\footnotesize (0.004) [0.000]} & {\footnotesize (0.029)}\\[2pt]
Speakers $\times$ translated &  &  & 0.065$^{*}$ &  &  & $-$0.045$^{**}$\\
 &  &  & {\footnotesize (0.035) [0.068]} &  &  & {\footnotesize (0.019) [0.030]}\\[2pt]
CC share $\times$ translated &  &  & $-$0.006 &  &  & 0.101$^{***}$\\
 &  &  & {\footnotesize (0.034) [0.880]} &  &  & {\footnotesize (0.030) [0.000]}\\[2pt]
\midrule
Observations & 4,544 & 4,544 & 9,088 & 5,568 & 5,652 & 11,220\\
\bottomrule
\end{tabular}}
\tabnote{Same models and languages in both splits; stacked columns interact covariates with an indicator for the
translated split. Base-model scores on the translated split have median English accuracy of 0.36 on a two-choice
task, so columns 4--6 are shown for completeness.}
\end{table}

\begin{table}[H]
\caption{Robustness of the AA Results}\label{tab:robust}
\centering\adjustbox{max width=\linewidth}{\begin{tabular}{lccccccccc}
\toprule
 & (1) & (2) & (3) & (4) & (5) & (6) & (7) & (8) & (9)\\
 & ln rel. err. & Logit gap & Gap & No revisions & Drop 3 lowest & ln rel. err. & Logit gap & Gap & Drop 3 lowest\\
\midrule
Speakers (std. log) & $-$0.018 & $-$0.036 & $-$0.010 & $-$0.018 & 0.019 &  &  &  & \\
 & {\footnotesize (0.032) [0.617]} & {\footnotesize (0.046) [0.488]} & {\footnotesize (0.009) [0.354]} & {\footnotesize (0.031) [0.603]} & {\footnotesize (0.027) [0.588]} &  &  &  & \\[2pt]
CC share (std. log) & $-$0.307$^{***}$ & $-$0.421$^{***}$ & $-$0.074$^{***}$ & $-$0.315$^{***}$ & $-$0.230$^{***}$ &  &  &  & \\
 & {\footnotesize (0.032) [0.001]} & {\footnotesize (0.049) [0.002]} & {\footnotesize (0.010) [0.002]} & {\footnotesize (0.031) [0.001]} & {\footnotesize (0.032) [0.003]} &  &  &  & \\[2pt]
Release year $\times$ speakers &  &  &  &  &  & 0.002 & $-$0.006 & $-$0.002 & 0.004\\
 &  &  &  &  &  & {\footnotesize (0.007) [0.748]} & {\footnotesize (0.013) [0.706]} & {\footnotesize (0.003) [0.538]} & {\footnotesize (0.008) [0.707]}\\[2pt]
Release year $\times$ CC share &  &  &  &  &  & $-$0.065$^{***}$ & $-$0.011 & 0.012$^{***}$ & $-$0.064$^{***}$\\
 &  &  &  &  &  & {\footnotesize (0.007) [0.001]} & {\footnotesize (0.012) [0.484]} & {\footnotesize (0.002) [0.000]} & {\footnotesize (0.010) [0.006]}\\[2pt]
\midrule
Observations & 1,695 & 1,695 & 1,695 & 1,335 & 1,356 & 1,695 & 1,695 & 1,695 & 1,356\\
\bottomrule
\end{tabular}}
\tabnote{Columns 1--5: cross-section with model fixed effects; columns 6--9: cohort interactions with model and
language fixed effects. Logit gap: $\mathrm{logit}(s_{\mathrm{en}})-\mathrm{logit}(s_l)$; gap: $s_{\mathrm{en}}-s_l$.
Standard errors clustered by language; bootstrap $p$-values in brackets. Speakers and text from the 15-language
covariate file, as in Table~\ref{tab:cross}.}
\end{table}

\begin{table}[H]
\caption{Predetermined Text Stocks and Model Families}\label{tab:r1}
\centering\adjustbox{max width=\linewidth}{\begin{tabular}{lccccc}
\toprule
 & (1) & (2) & (3) & (4) & (5)\\
 &  &  &  &  & Families\\
\midrule
Speakers (std. log) & $-$0.015 & $-$0.080 &  &  & $-$0.018\\
 & {\footnotesize (0.033) [0.669]} & {\footnotesize (0.048) [0.148]} &  &  & {\footnotesize (0.032) [0.609]}\\[2pt]
Internet users (std. log) &  &  & $-$0.014 & $-$0.099 & \\
 &  &  & {\footnotesize (0.042) [0.747]} & {\footnotesize (0.056) [0.154]} & \\[2pt]
CC share 2018 (std. log) & $-$0.309$^{***}$ &  & $-$0.307$^{***}$ &  & \\
 & {\footnotesize (0.030) [0.001]} &  & {\footnotesize (0.040) [0.000]} &  & \\[2pt]
Wikipedia pages by 2015 (std. log) &  & $-$0.264$^{***}$ &  & $-$0.234$^{***}$ & \\
 &  & {\footnotesize (0.040) [0.001]} &  & {\footnotesize (0.040) [0.006]} & \\[2pt]
CC share 2022 (std. log) &  &  &  &  & $-$0.308$^{***}$\\
 &  &  &  &  & {\footnotesize (0.032) [0.001]}\\[2pt]
\midrule
Fixed effects & Model & Model & Model & Model & Family\\
Observations & 1,695 & 1,695 & 1,695 & 1,695 & 1,350\\
\bottomrule
\end{tabular}}
\tabnote{CC share 2018: first year with language annotation. Wikipedia pages by 2015: content pages created through
December 2015. Column 5 averages variants of the same model family.}
\end{table}

\begin{table}[H]
\caption{Declared Support and Relative Error across Models}\label{tab:g2}
\centering\adjustbox{max width=\linewidth}{\begin{tabular}{lccccccc}
\toprule
 & (1) & (2) & (3) & (4) & (5) & (6) & (7)\\
 & All & All & All & PIQA base & PIQA instr. & MMLU-ProX & AA\\
\midrule
Declared supported language & $-$0.178$^{***}$ & $-$0.178$^{***}$ & $-$0.215$^{***}$ & $-$0.267$^{***}$ & $-$0.130$^{***}$ & $-$0.074$^{***}$ & $-$0.042$^{*}$\\
 & {\footnotesize (0.021) [0.000]} & {\footnotesize (0.034) [0.000]} & {\footnotesize (0.025) [0.000]} & {\footnotesize (0.029) [0.000]} & {\footnotesize (0.025) [0.000]} & {\footnotesize (0.024) [0.004]} & {\footnotesize (0.023) [0.078]}\\[2pt]
CC share (std. log) &  &  & $-$0.202$^{***}$ &  &  &  & \\
 &  &  & {\footnotesize (0.029)} &  &  &  & \\[2pt]
AI users $\times$ income (std. log) &  &  & 0.066$^{***}$ &  &  &  & \\
 &  &  & {\footnotesize (0.024)} &  &  &  & \\[2pt]
\midrule
Language FE & Yes & Yes &  & Yes & Yes & Yes & Yes\\
Clusters & Language & Line & Language & Language & Language & Language & Language\\
Observations & 5,800 & 5,800 & 5,800 & 3,460 & 3,825 & 924 & 825\\
\bottomrule
\end{tabular}}
\tabnote{Model fixed effects in all columns; language fixed effects where indicated. The coefficient is an upper bound
on the effect of targeting. Standard errors clustered as indicated in parentheses; bootstrap $p$-value for declared
support in brackets. Stars: for declared support, from the bootstrap; for the controls in column 3, from the clustered
standard errors.}
\end{table}

\begin{table}[H]
\caption{Home-Market Effects}\label{tab:home}
\centering\adjustbox{max width=\linewidth}{\begin{tabular}{lccccccc}
\toprule
 & (1) & (2) & (3) & (4) & (5) & (6) & (7)\\
 &  &  & Placebos &  & Placebos & Families & EU langs\\
\midrule
Home language (pooled) & $-$0.091 &  & $-$0.113$^{***}$ &  & $-$0.109$^{***}$ & $-$0.095$^{***}$ & \\
 & {\footnotesize (0.039) [0.120]} &  & {\footnotesize (0.035) [0.001]} &  & {\footnotesize (0.038) [0.001]} & {\footnotesize (0.030) [0.000]} & \\[2pt]
Home: Chinese labs in Chinese &  & $-$0.066$^{**}$ &  & $-$0.058 &  &  & \\
 &  & {\footnotesize (0.025) [0.024]} &  & {\footnotesize (0.035) [0.136]} &  &  & \\[2pt]
Home: Mistral in French &  & $-$0.014 &  & $-$0.007 &  &  & 0.014\\
 &  & {\footnotesize (0.018) [0.535]} &  & {\footnotesize (0.025) [0.786]} &  &  & {\footnotesize (0.015) [0.536]}\\[2pt]
Home: Korean labs in Korean &  & $-$0.236$^{**}$ &  & $-$0.237$^{**}$ &  &  & \\
 &  & {\footnotesize (0.051) [0.018]} &  & {\footnotesize (0.037) [0.028]} &  &  & \\[2pt]
Home: UAE lab in Arabic &  & $-$0.146 &  & $-$0.127 &  &  & \\
 &  & {\footnotesize (0.010) [0.446]} &  & {\footnotesize (0.014) [0.435]} &  &  & \\[2pt]
Chinese labs in Japanese, Korean &  &  & $-$0.035 &  & $-$0.015 &  & \\
 &  &  & {\footnotesize (0.030) [0.317]} &  & {\footnotesize (0.034) [0.694]} &  & \\[2pt]
Korean labs in Japanese, Chinese &  &  & $-$0.228$^{**}$ &  & $-$0.222$^{**}$ &  & \\
 &  &  & {\footnotesize (0.029) [0.029]} &  & {\footnotesize (0.029) [0.034]} &  & \\[2pt]
Mistral in de, es, it, pt &  &  & $-$0.041 &  &  &  & \\
 &  &  & {\footnotesize (0.026) [0.437]} &  &  &  & \\[2pt]
\midrule
Model (family) and language FE & Yes & Yes & Yes & Yes & Yes & Yes & Yes\\
Language $\times$ capability, openness &  &  &  & Yes & Yes &  & \\
Observations & 1,695 & 1,695 & 1,695 & 1,695 & 1,695 & 1,350 & 565\\
\bottomrule
\end{tabular}}
\tabnote{Home indicators equal one for a model from a lab headquartered in China, France (Mistral), Korea or the United
Arab Emirates scored in that country's language. Column 1 is the simplest specification, the four labs pooled into a
single home indicator with no placebo terms, clustered by language; it is the number quoted in the text. Columns 2--7
estimate home effects separately by lab (adding neighbor-language placebo terms in columns 3 and 5) and are clustered
by lab. Columns 4--5 add language-specific slopes in capability and openness.}
\end{table}

\begin{table}[H]
\caption{Human Preferences by Language (LMArena)}\label{tab:arena}
\centering{\small\adjustbox{max width=\linewidth}{\begin{tabular}{lcc}
\toprule
 & (1) & (2)\\
 & Validation & Home markets\\
\midrule
Benchmark: $-$log relative error & 0.330 & \\
 & {\footnotesize (0.373)} & \\[2pt]
Chinese developer $\times$ Chinese & & 0.204$^{**}$\\
 & & {\footnotesize (0.081)}\\[2pt]
Mistral $\times$ French & & 0.028\\
 & & {\footnotesize (0.102)}\\[2pt]
\midrule
Fixed effects & Benchmark $\times$ language & Model, language\\
Model--language cells & 101 & 487\\
Models & 12 & 51\\
\bottomrule
\end{tabular}}}
\tabnote{Dependent variable: a model's Bradley--Terry strength in a language minus its strength in English, each
centered across the models present in both (LMArena arena-human-preference-140k, \arVotes{} votes, April--July 2025;
ties and ``both bad'' count as half a win; ridge penalty 0.5; models with at least 30 votes in the language; \arLangs{}
languages with at least 900 votes). Column 1: regressor is minus the model's log relative error to English in the same
language on the AA index, MMLU-ProX or Global PIQA, for models matched by name; benchmark-by-language fixed effects.
Column 2: Chinese developers are Alibaba (Qwen), DeepSeek, MiniMax, Moonshot (Kimi) and Tencent (Hunyuan); model and
language fixed effects. Standard errors clustered by model; stars from the wild cluster bootstrap.}
\end{table}

\begin{table}[H]
\caption{Government Programs: Two-Way Fixed Effects and Sangraha Intensity}\label{tab:gv}
\centering\adjustbox{max width=\linewidth}{\begin{tabular}{lccccccc}
\toprule
 & (1) & (2) & (3) & (4) & (5) & (6) & (7)\\
 & PIQA base & PIQA base & PIQA base & PIQA base & PIQA base & PIQA instr. & PIQA transl.\\
 & gov. & gov. & gov. & gov.+org. & India & India & India\\
\midrule
Program text available at training & $-$0.009 & $-$0.017 & 0.080 & $-$0.007 &  &  & \\
 & {\footnotesize (0.029) [0.758]} & {\footnotesize (0.023) [0.497]} & {\footnotesize (0.060) [0.253]} & {\footnotesize (0.020) [0.752]} &  &  & \\[2pt]
Released 0--12 months before availability &  &  & 0.104 &  &  &  & \\
 &  &  & {\footnotesize (0.063) [0.158]} &  &  &  & \\[2pt]
After Sangraha (Indic languages) &  &  &  &  & 0.004 & $-$0.074 & 0.017\\
 &  &  &  &  & {\footnotesize (0.018) [0.850]} & {\footnotesize (0.084) [0.437]} & {\footnotesize (0.043) [0.756]}\\[2pt]
$\times$ non-web share of new text &  &  &  &  & 0.001 & $-$0.499$^{*}$ & $-$0.340$^{*}$\\
 &  &  &  &  & {\footnotesize (0.048) [0.990]} & {\footnotesize (0.308) [0.074]} & {\footnotesize (0.147) [0.052]}\\[2pt]
\midrule
Release-time trends &  & Yes & Yes & Yes & Yes & Yes & Yes\\
Languages & 87 & 87 & 87 & 87 & 76 & 76 & 74\\
Observations & 5,724 & 5,724 & 5,724 & 5,724 & 5,029 & 5,472 & 3,552\\
\bottomrule
\end{tabular}}
\tabnote{Two-way fixed-effects version of the government-program design and, in columns 5--7, Indian languages after
Sangraha interacted with the share of its verified text from PDFs and transcripts.}
\end{table}

\begin{table}[H]
\caption{Open Corpus Releases}\label{tab:d}
\centering\adjustbox{max width=\linewidth}{\begin{tabular}{lcccccccc}
\toprule
 & (1) & (2) & (3) & (4) & (5) & (6) & (7) & (8)\\
 & All & All & PIQA base & AA & MMLU-ProX & All & All & Open weights\\
 & max stock & max stock & max stock & max stock & max stock & HPLT & HPLT & HPLT\\
\midrule
ln open stock, 6 months before release & 0.032$^{**}$ & 0.032$^{**}$ & $-$0.003 & 0.121$^{*}$ & 0.038$^{*}$ & 0.013 & 0.011 & 0.005\\
 & {\footnotesize (0.011) [0.030]} & {\footnotesize (0.011) [0.030]} & {\footnotesize (0.005) [0.525]} & {\footnotesize (0.030) [0.070]} & {\footnotesize (0.007) [0.070]} & {\footnotesize (0.006) [0.140]} & {\footnotesize (0.007) [0.154]} & {\footnotesize (0.004) [0.338]}\\[2pt]
ln open stock, 12 months after release (placebo) &  & $-$0.017 & 0.001 & $-$0.030 & $-$0.023 & $-$0.016$^{***}$ & $-$0.022$^{**}$ & $-$0.010$^{**}$\\
 &  & {\footnotesize (0.014) [0.192]} & {\footnotesize (0.011) [0.940]} & {\footnotesize (0.151) [0.858]} & {\footnotesize (0.045) [0.619]} & {\footnotesize (0.005) [0.000]} & {\footnotesize (0.008) [0.010]} & {\footnotesize (0.005) [0.017]}\\[2pt]
\midrule
Outcome & ln rel. err. & ln rel. err. & ln rel. err. & ln rel. err. & ln rel. err. & ln rel. err. & logit gap & ln rel. err.\\
Language clusters & 85 & 85 & 73 & 15 & 27 & 84 & 84 & 84\\
Observations & 13,182 & 13,182 & 4,735 & 1,695 & 1,026 & 12,490 & 12,490 & 10,912\\
\bottomrule
\end{tabular}}
\tabnote{Log of the largest open corpus available for the language six months before the model's release, and twelve
months after as a placebo. Model and benchmark-by-language fixed effects; release-time trends interacted with baseline
text and speakers.}
\end{table}

\begin{table}[H]
\caption{Minimum Detectable Effects}\label{tab:mde}
\centering\adjustbox{max width=\linewidth}{\begin{tabular}{lccc}
\toprule
Design & Estimate & Standard error & MDE (80\% power)\\
\midrule
Bot pages, Belebele (per SD) & $-$0.042 & 0.033 & 0.092\\
Bot pages, PIQA translated (per SD) & $-$0.009 & 0.023 & 0.064\\
Bot pages, PIQA base (per SD) & 0.012 & 0.030 & 0.085\\
Open corpus stock (per log point) & 0.032 & 0.011 & 0.030\\
Government programs, stacked DiD & $-$0.020 & 0.028 & 0.079\\
\bottomrule
\end{tabular}}
\tabnote{Minimum detectable effect at 80 percent power and 5 percent two-sided size: 2.8 times the standard error.
For reference, doubling a language's text lowers log relative error by about 0.078.}
\end{table}

\begin{table}[H]
\caption{Welfare Aggregates under Alternative Assumptions}\label{tab:wsens}
\centering\adjustbox{max width=\linewidth}{\begin{tabular}{lrrrr}
\toprule
Share of use in own language $\theta$ & \multicolumn{4}{c}{OpenRouter share of global tokens $\phi$}\\
 & 0.5\% & 1\% & 2\% & 5\%\\
\midrule
\multicolumn{5}{l}{\textit{Loss from gaps (\$ billion per year)}}\\
0.25 & 114 & 57 & 28 & 11\\
0.5 & 228 & 114 & 57 & 23\\
0.75 & 342 & 171 & 86 & 34\\
\multicolumn{5}{l}{\textit{Loss, income-adjusted (\$ billion per year)}}\\
0.25 & 68 & 34 & 17 & 7\\
0.5 & 136 & 68 & 34 & 14\\
0.75 & 204 & 102 & 51 & 20\\
\multicolumn{5}{l}{\textit{Gain from doubling text (\$ billion per year)}}\\
0.25 & 33 & 17 & 8 & 3\\
0.5 & 66 & 33 & 17 & 7\\
0.75 & 100 & 50 & 25 & 10\\
\bottomrule
\end{tabular}}
\tabnote{Median annual values over the 15 AA languages (\$ billion). $\phi$: OpenRouter's share of global tokens; $\theta$: share of
each language community's use conducted in its own language. The baseline in the paper is $\phi=1$ percent and
$\theta=0.5$. Aggregates scale with $\theta/\phi$; per-token losses and the ranking of languages do not depend on
either parameter.}
\end{table}

\begin{table}[H]
\caption{The Value of Text under Alternative Elasticities}\label{tab:wdelta}
\centering\adjustbox{max width=\linewidth}{\begin{tabular}{lrrr}
\toprule
 & Cross-section (AA) & Within language, trained from scratch & Within language, pooled\\
Elasticity $\delta$ & 0.112 & 0.064 & 0.035\\
\midrule
Gain from doubling text, 15 languages (\$ bn/yr) & 33.2 & 19.3 & 10.7\\
Break-even per word: Swahili (\$) & 16.1 & 9.35 & 5.17\\
\quad income-adjusted & 1.13 & 0.66 & 0.36\\
Break-even per word: Hindi (\$) & 5.44 & 3.16 & 1.75\\
\quad income-adjusted & 1.00 & 0.58 & 0.32\\
Break-even per word: Chinese (\$) & 0.10 & 0.06 & 0.03\\
\quad income-adjusted & 0.05 & 0.03 & 0.02\\
\bottomrule
\end{tabular}}
\tabnote{Medians from the Monte Carlo of Table~\ref{tab:w2}, rescaled exactly by $(1-2^{-\delta})$: cross-sectional
elasticity per log point of Common Crawl share (AA sample), and the within-language training-share elasticities of
Table~\ref{tab:tm} for models trained from scratch and pooled.}
\end{table}

\begin{table}[H]
\caption{Measurement Error in Demand: Instruments and a Latent Factor}\label{tab:iv}
\centering\adjustbox{max width=\linewidth}{\begin{tabular}{lcccc}
\toprule
Demand measure (instrument) & OLS demand & 2SLS demand & 2SLS text & First-stage $F$\\
\midrule
AI users (instr. WildChat) & 0.069 & 0.044 & $-$0.215$^{*}$ & 2.8\\
 & (0.031) & (0.136) & (0.127) & \\[2pt]
Claude usage (instr. WildChat) & 0.069 & 0.089 & $-$0.244 & 0.7\\
 & (0.031) & (0.271) & (0.224) & \\[2pt]
Users 2019 (instr. LMArena) & 0.083 & $-$0.103 & $-$0.065 & 2.4\\
 & (0.033) & (0.203) & (0.180) & \\[2pt]
WildChat (instr. Claude usage) & 0.009 & 0.558 & $-$0.728 & 0.8\\
 & (0.028) & (0.708) & (0.769) & \\[2pt]
LMArena (instr. AI users) & $-$0.022 & 0.692 & $-$0.877 & 1.8\\
 & (0.034) & (0.651) & (0.670) & \\[2pt]
\midrule
Latent demand factor & \multicolumn{2}{c}{0.079 (0.038)} & $-$0.256 (0.057) & \\
\bottomrule
\end{tabular}}
\tabnote{Pooled external benchmarks; model fixed effects; covariates standardized. 2SLS instruments each demand
measure with a measure whose errors come from a different source (chat logs do not use speaker shares). First-stage
$F$: squared cluster-robust $t$ on the excluded instrument. Latent factor: first principal component of six standardized
demand measures on the \nCommon{} languages that have all of them; two-way clustered standard error. Standard errors
clustered by language.}
\end{table}

\begin{table}[H]
\caption{Contamination, Sample Construction and Reasoning Models}\label{tab:rob8}
\centering\adjustbox{max width=\linewidth}{\begin{tabular}{lccc}
\toprule
Sample & Speakers & Text (CC share) & Models\\
\midrule
PIQA base, released before Oct 2025 & 0.046 (0.020) & $-$0.137 (0.030) & 60\\
PIQA base, released after & 0.058 (0.025) & $-$0.180 (0.039) & 7\\
PIQA instruct, released before & $-$0.040 (0.041) & $-$0.193 (0.033) & 59\\
PIQA instruct, released after & 0.105 (0.095) & $-$0.305 (0.075) & 13\\
Pooled, chance threshold 0.2 & 0.045 (0.017) & $-$0.172 (0.028) & 121\\
Pooled, chance threshold 0.3 & 0.045 (0.018) & $-$0.183 (0.028) & 109\\
Pooled, chance threshold 0.4 & 0.049 (0.019) & $-$0.200 (0.029) & 94\\
AA, reasoning $\times$ text & \multicolumn{2}{c}{$-$0.011 (0.025)} & 113\\
\bottomrule
\end{tabular}}
\tabnote{Global PIQA was released in October 2025. Chance thresholds: models are dropped if English accuracy is below
chance plus the stated share of the distance from chance to perfect. Last row: interaction of standardized Common Crawl
share with an indicator for reasoning models in the AA sample, with model fixed effects. Two-way clustered standard
errors (language and model).}
\end{table}

\section{Robustness of the Main Result and Home Markets}\label{app:robust}
This section reports in full the checks that Table~\mref{tab:robsum} of the paper summarizes.

\subsection{Power and a common sample}
A zero coefficient is informative only if it is precise. The pooled estimates are. For speakers, the 95 percent
confidence interval runs from \loSp{} upward, and for AI users weighted by income from \loAi{}: both exclude any effect
in the direction of demand pull. The minimum detectable effect at 80 percent power is \mdeSp{} for speakers, about a
quarter of the text coefficient. The demand measures cover different sets of languages, so the columns of
Table~\mref{tab:main} are not estimated on the same sample. Table~\ref{tab:common} re-estimates the horse race on the
\nCommon{} languages that have every measure. The text coefficient ranges from \commonTextMin{} to \commonTextMax{}
across the six demand measures, and the demand coefficient from \commonDemMin{} to \commonDemMax{}; none is negative.
Minimum detectable demand effects range from \mdeCommonMin{} to \mdeCommonMax{}, between a quarter and three-fifths of
the text effect.

\subsection{Measurement error in demand}
Each demand measure maps country data to languages with speaker shares, or counts conversations in samples of chatbot
users, and each is measured with error. Classical error would attenuate the demand coefficient, and because demand
and text are correlated, part of a true demand effect could load onto text. Two approaches address this. First, I
instrument each measure with another whose errors come from a different source, for example AI users from the
Microsoft survey with WildChat conversation counts, which do not use speaker shares at all. These instruments are weak:
conditional on text, first-stage $F$ statistics range from 0.7 to 2.8, so the independent components of the measures
share little common signal, and the 2SLS estimates are uninformative (Table~\ref{tab:iv}). Second, I average out
measure-specific error with a latent demand factor, the first principal component of the six standardized measures,
which captures \facShare{} percent of their variance. Its coefficient is \facD{} (standard error \facDse{}), positive like
the individual measures, and the text coefficient is \facT{}. A residual risk remains: all six measures except the chat
logs pass through country-level data and speaker shares, so errors common to that mapping survive in the factor, and a
better measure of language-level demand, such as spending on AI services by language, could show some demand pull.

\subsection{Benchmark contamination}
Test items that appear in training data inflate scores. The AA index and MMLU-ProX derive from MMLU, whose English items
are widely available online, so contamination may be stronger in English and in languages with much web text, which
would steepen the text gradient. On the same 15 languages, the gradient per log point of Common Crawl share is
\aaPerLog{} in the AA index and \pqPerLog{} in Global PIQA, whose items were written natively and released in October
2025. Part of the difference may be contamination and part a difference between knowledge and commonsense tasks; the
text effect is present in both. Within Global PIQA, models released before the benchmark existed show a text
coefficient of \conBefore{}, and models released after show \conAfter{}; if training on the released items had shrunk
gaps, the later gradient would be flatter, and it is not (Table~\ref{tab:rob8}).

\subsection{Translation, timing and samples}
Translated tests could make low-resource languages look worse because translations into them are poorer. Global PIQA
allows a direct test: the same instruction-tuned models answer native and translated items in the same languages, and
the text gradient is \tNat{} on native items and \tTr{} on translated items (difference \tDiff{}, $p=\tDiffP{}$;
Table~\ref{tab:t}). Web text in 2022 could reflect early demand for text by AI developers, but the result is unchanged
with text measured in 2018 (\csCCeighteen{}) or by Wikipedia pages created before 2016 (\csWikiFifteen{}). With 15
languages in the AA sample a single language could drive the fit, but dropping any one leaves the text coefficient
between \loloCCmax{} and \loloCCmin{}, and randomization inference that permutes text across languages gives $p$
\riCCp{} (Tables~\ref{tab:robust} and~\ref{tab:r1}). The estimates are similar for open and proprietary models, for
models in the top quartile of the Intelligence Index, after collapsing reasoning-effort variants into \nFamilies{} model
families, and in a 2024 version of the AA index. Dropping models whose English accuracy is within 20, 30 or 40 percent
of the distance from chance to perfect gives text coefficients between \thrThi{} and \thrTlo{}, and the text gradient
does not differ between reasoning and non-reasoning models (interaction \reasX{}, standard error \reasXse{};
Table~\ref{tab:rob8}). The tokenizer premium, the number of tokens a language needs relative to English, predicts larger
gaps but leaves the text coefficient almost unchanged (Table~\ref{tab:m}). The rate at which a language shares in
general progress, its capability slope across models, also follows text and not demand (Appendix~\ref{app:speed}).

\subsection{Home markets and human preferences}
A lab may favor its home market through access, regulation or attention, which Proposition~1 of the paper shows is
another test of $\eta$. Models do slightly better in their developer's home language on average, by \homeAbs{} log points
with model and language fixed effects, not significant on its own ($p=\homeP{}$, Table~\ref{tab:home}, column 1), and the
pattern does not look like a home-market effect.
Mistral's models have no French advantage, even relative to other Western European languages. Korean labs' models are
as much better in Japanese and Chinese as in Korean, which points to the language mix of their training data. The
Chinese advantage of Chinese labs, \homeZhLang{} log points, falls to \homeZhCtrl{} ($p=\homeZhCtrlP{}$) once each
language is allowed its own slope in capability and openness. Human preferences point the same way for Chinese and not
for French. In \arVotes{} LMArena votes (April--July 2025), with a Bradley--Terry model fitted language by language,
Chinese developers' models are relatively stronger in Chinese conversations by \arCn{} (standard error \arCnSe{}), about
five percentage points in the probability of winning a vote, and Mistral's models are no stronger in French
(Table~\ref{tab:arena}). After DeepSeek-R1 raised AI use in Chinese in January 2025, models released from April 2025
did not improve in Chinese relative to other languages, including those of Chinese developers (\dsCn{}, placebo
$p=\dsCnP{}$); with one treated language the test has little power (Appendix~\ref{app:era}).

\subsection{The value of new text}
Doubling the stock of text in a language lowers its error ratio by about 7.5 percent at the cross-sectional
elasticity. A tenfold rise in AI demand lowers it by the demand effect implied by targeting; per language, doubling text
regains about \wRatioMed{} times as much quality. The figure needs qualifying in two respects. First, $\delta$ is estimated per log point
of Common Crawl share, and ``doubling text'' means doubling a language's stock of informative text; for low-resource
languages, whose shares are tiny, doubling the stock doubles the share. Second, the within-language elasticities from
disclosed training mixes are smaller. Table~\ref{tab:wdelta} recomputes the gains and break-even prices with the
elasticity for models trained from scratch (\tmScratchAbs{}) and the pooled within-language elasticity (\tmBAbs{}). The
gains fall by up to two-thirds, but the ranking of languages and the gap between low-resource languages and Chinese are
unchanged. Whether the break-even price covers the cost of text depends on the source: digitizing existing books and
records is far cheaper per word than commissioning new writing or translation.

The break-even prices also depend on how much use the aggregation credits each language with. The baseline weights use
each language's share of Claude.ai usage from the Anthropic Economic Index, the only language-by-usage breakdown
available for actual API traffic; Claude.ai is not offered in mainland China or Myanmar, so this share is \altZhShare{}
percent for Chinese and \altMyShare{} percent for Burmese, both likely understated. Table~\ref{tab:altweight}
recomputes the shares and break-even prices with each language's share of the Microsoft AI Diffusion Report's
income-weighted adoption of generative AI, which is not tied to one platform's availability: Chinese's share rises to
\altZhShareAi{} percent and Burmese's to \altMyShareAi{} percent, and over the same elasticity range as
Table~\ref{tab:wdelta} its subsidy rises from \$\wdBeZhLo{}--\$\beZhMed{} to \$\altBeZhAiLo{}--\$\altBeZhAi{}. At the
cross-sectional elasticity, the gap with Swahili narrows from \altSwZh{}-fold to \altSwZhAi{}-fold. Reweighting and the
income adjustment of Table~\ref{tab:w2} partly offset each other, because the languages that gain the most from
reweighting also tend to have higher income: with both applied, Swahili's subsidy is \altSwZhBoth{} times Chinese's
and Hindi's is \altHiZhBoth{} times Chinese's (\$\altBeSwBoth{} and \$\altBeHiBoth{} against \$\altBeZhBoth{} in the
final column). The ranking survives every combination; the size of the gap does not, and the smallest, five- to
six-fold, is the one combining both adjustments.

\begin{table}[H]
\caption{Break-Even Prices under an Alternative Usage Weight}\label{tab:altweight}
\centering\adjustbox{max width=\linewidth}{\begin{tabular}{lrrrrr}
\toprule
 & \multicolumn{2}{c}{Share of aggregate use (\%)} & \multicolumn{2}{c}{Break-even \$ per word} & Both\\
Language & Claude.ai & AI Diffusion Report & Claude.ai weight & AI Diffusion Report weight & reweightings\\
 & & & (elasticity range) & (elasticity range) & (\$, income-adj.)\\
\midrule
Swahili & 0.32 & 0.81 & 5.17--16.12 & 13.02--40.59 & 2.84\\
Hindi & 2.61 & 5.43 & 1.75--5.44 & 3.63--11.31 & 2.09\\
Yoruba & 0.08 & 0.17 & 26.22--81.72 & 52.46--163 & 27.44\\
Bengali & 0.82 & 1.78 & 1.05--3.26 & 2.26--7.03 & 1.26\\
Chinese & 1.59 & 14.90 & 0.03--0.10 & 0.29--0.90 & 0.45\\
Burmese & 0.00 & 0.19 & 0.01--0.02 & 2.16--6.74 & 0.80\\
\bottomrule
\end{tabular}}
\tabnote{Baseline break-even prices (Table~\ref{tab:w2}) use each language's share of Claude.ai usage to convert the
per-token value of doubling text into an annual total; columns 4--5 reweight by each language's share of the Microsoft
AI Diffusion Report's income-weighted generative-AI adoption instead, holding the per-token value and all other
assumptions fixed. Both ranges rescale the Monte Carlo median at the cross-sectional elasticity by the same factor
Table~\ref{tab:wdelta} uses for the pooled within-language elasticity, so they are directly comparable to
Table~\ref{tab:w2}'s and Table~\ref{tab:wdelta}'s ranges; neither is income-adjusted. Column 6 applies both the
Diffusion-Report weight and Table~\ref{tab:w2}'s income adjustment to the cross-sectional median.}
\end{table}

\section{Tasks: The Coding Demand Shock}\label{app:tasks}
\begin{figure}[H]
\centering\includegraphics[width=\linewidth]{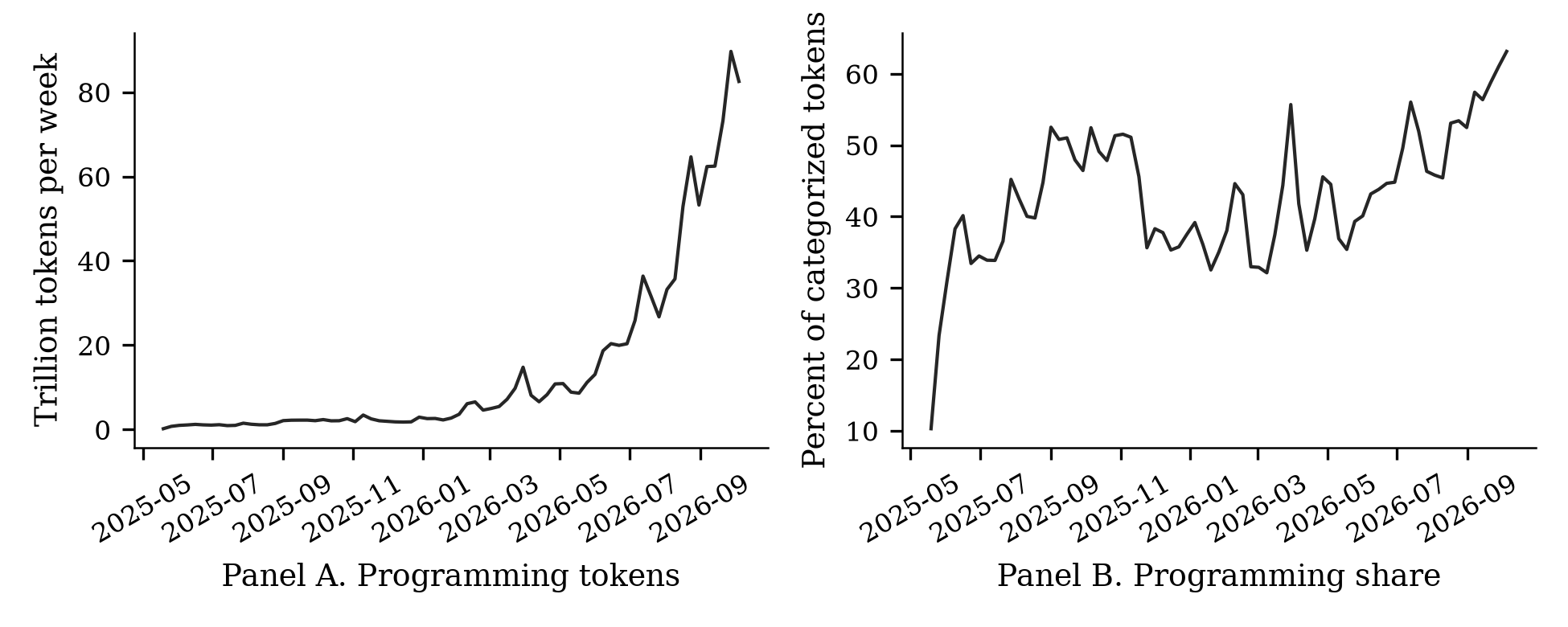}
\caption{The Coding Demand Shock}\label{fig:coding}
\tabnote{OpenRouter programming tokens per week and programming share of categorized tokens. The series ends on 5
October 2026; the three following weeks are omitted because the Wayback-based panel is still being backfilled there,
and total tokens across every category, not only programming, fall by half over them.}
\end{figure}

\begin{figure}[H]
\centering\includegraphics[width=0.75\linewidth]{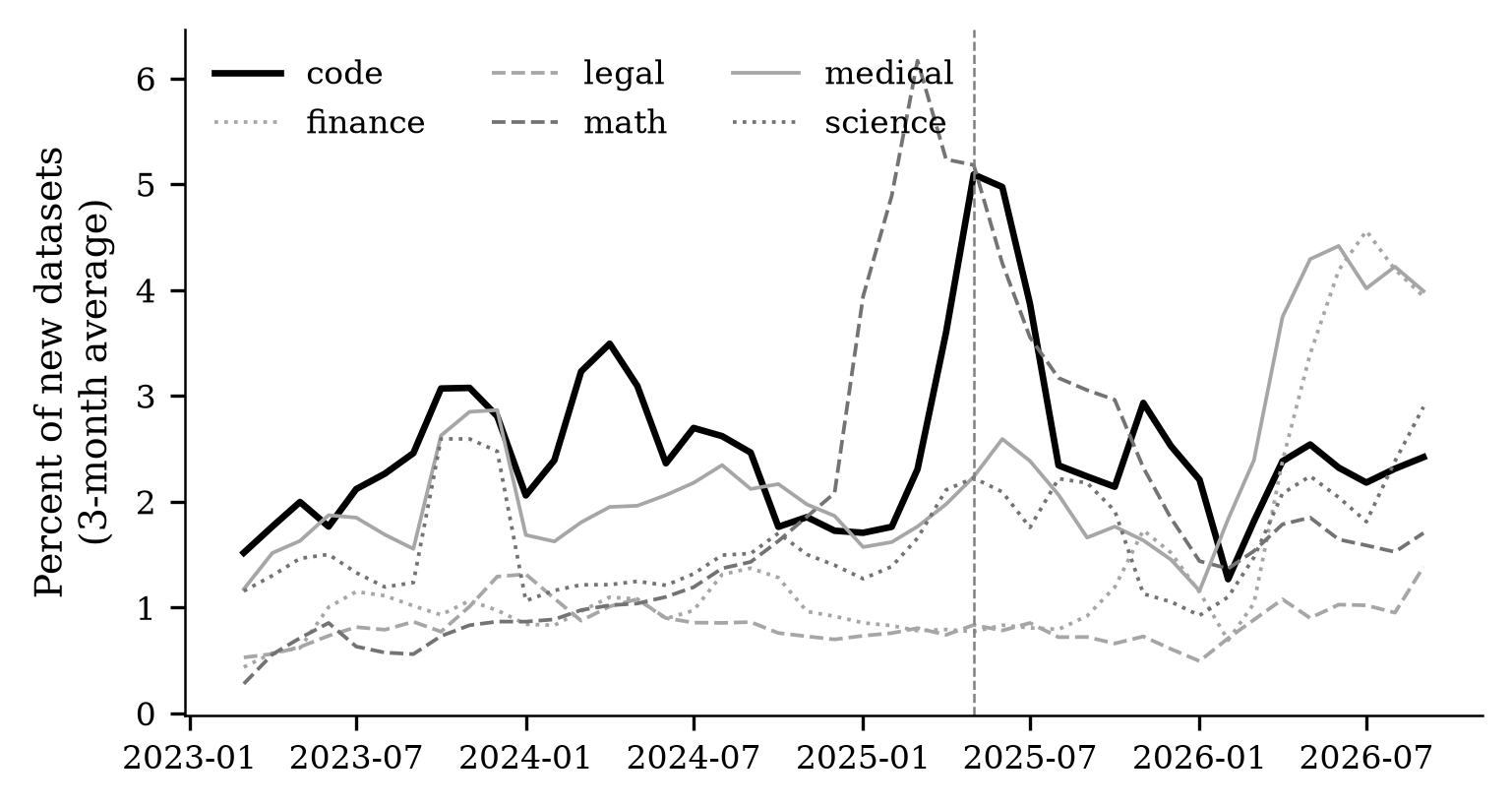}
\caption{Share of New Hugging Face Datasets by Domain}\label{fig:hf}
\tabnote{Three-month moving average; dashed line at May 2025.}
\end{figure}

Demand for coding on OpenRouter rose from \orShareFirst{} percent of categorized tokens in May 2025 to about
\orShareLate{} percent in 2026 (Figure~\ref{fig:coding}). In trend-break regressions on the Epoch AI benchmark frontier \citep{epoch2026}
with benchmark-specific trends, the slope of the coding frontier did not change relative to other benchmarks after May
2025 (\bCoding{}, $p=\bCodingP{}$; Table~\ref{tab:b}). Confidence intervals are wide, and too few benchmarks are judged
rather than machine-verified to test whether verifiability matters. On the input side, code did not gain a larger
share of new Hugging Face datasets (\eAll{} log points), but within code, verifiable and agentic datasets grew faster
than datasets in any other domain (\eVerif{} and \eAgentic{}; Table~\ref{tab:e} and Figure~\ref{fig:hf}), so the surge
in demand reshaped the kind of data researchers built for coding well before any such shift reached the frontier
itself.

\begin{table}[H]
\caption{Frontier Progress after the Coding Demand Shock}\label{tab:b}
\centering\adjustbox{max width=\linewidth}{\begin{tabular}{lccccc}
\toprule
 & (1) & (2) & (3) & (4) & (5)\\
 &  &  &  & Placebo & Verifiable only\\
\midrule
Coding $\times$ years after 2025-05 & 0.036 &  & 0.054 & 0.080 & 0.077\\
 & {\footnotesize (0.349) [0.920]} &  & {\footnotesize (0.354) [0.888]} & {\footnotesize (0.362) [0.842]} & {\footnotesize (0.363) [0.839]}\\[2pt]
Verifiable $\times$ years after 2024-09 &  & $-$0.597 & $-$0.610 &  & \\
 &  & {\footnotesize (0.217) [0.415]} & {\footnotesize (0.267) [0.435]} &  & \\[2pt]
Verifiable $\times$ years after 2025-05 &  &  &  & $-$0.468 & \\
 &  &  &  & {\footnotesize (0.235) [0.203]} & \\[2pt]
\midrule
Benchmark FE, month FE & Yes & Yes & Yes & Yes & Yes\\
Benchmark-specific trends & Yes & Yes & Yes & Yes & Yes\\
Benchmark-months & 747 & 747 & 747 & 747 & 674\\
Benchmarks & 27 & 27 & 27 & 27 & 24\\
\bottomrule
\end{tabular}}
\tabnote{Dependent variable: log frontier error (one minus best score to date), Epoch benchmark-months. Benchmark and
month fixed effects and benchmark-specific trends; standard errors clustered by benchmark; bootstrap $p$-values.}
\end{table}

\begin{table}[H]
\caption{Hugging Face Dataset Creation after the Coding Demand Shock}\label{tab:e}
\centering\adjustbox{max width=\linewidth}{\begin{tabular}{lccccc}
\toprule
 & (1) & (2) & (3) & (4) & (5)\\
 & All new & Share of & Verifiable & Agentic & Benchmark\\
 & datasets & all new & datasets & datasets & datasets\\
\midrule
Code $\times$ after May 2025 & $-$0.284 & $-$0.291 & 1.006 & 0.791 & 0.160\\
 & {\footnotesize (0.122) [0.386]} & {\footnotesize (0.124) [0.382]} & {\footnotesize (0.220) [0.329]} & {\footnotesize (0.145) [0.335]} & {\footnotesize (0.086) [0.406]}\\[2pt]
\midrule
Rank of code among 6 domains & 5 & 5 & 1 & 1 & 2\\
Domain-months & 270 & 270 & 270 & 270 & 270\\
\bottomrule
\end{tabular}}
\tabnote{Dependent variable: log(1 + new datasets) by domain and month, or the log share of all new datasets. Domain
and month fixed effects; standard errors clustered by domain.}
\end{table}

\section{The Speed of Progress}\label{app:speed}
Directed technical change is about where new progress goes, which levels of relative error could hide. This section adds
the model's prediction for the rate at which a language shares in general progress and the evidence on it.

\subsection{Model}
When general capability improves, a language shares in the gain at rate $\lambda_l$ in equation~(\mref{eq:tech}) of the paper. Directed
technical change concerns this rate. If transfer depends on how much of the language a model has seen,
$\lambda_l=\lambda(D_l)$; if labs steer progress toward large markets, $\lambda_l$ rises with $M_l$.

\textit{Proposition \ref{app:speed}1 (speed).} Under text push the capability slope $\lambda_l$ varies with $D_l$ and not with $M_l$;
under demand pull it rises with $M_l$ given $D_l$. The sign of $\lambda'(D)$ can change with the level of capability:
languages with much text gain first, and languages with little text catch up once well-represented languages
approach the ceiling.

\subsection{Evidence}
Proposition~\ref{app:speed}1 gives a measure: the capability slope $\lambda_l$ from regressing a language's chance-corrected logit
accuracy on the model's English logit accuracy across models. It follows text and not demand (Table~\ref{tab:s} and
Figure~\ref{fig:slopes}). Among the open models of
Global PIQA, text-rich languages share more in general progress (\sPiqaCC{} per standard deviation of text; speakers
\sPiqaSp{}); among frontier models low-text languages catch up (\sAACC{}), as Proposition~\ref{app:speed}1 allows once text-rich languages
approach the ceiling. Neither stage is organized by market size.

\section{Has the Direction Changed?}\label{app:era}

\subsection{Models released in 2025 and 2026}
\begin{figure}[H]
\centering\includegraphics[width=\linewidth]{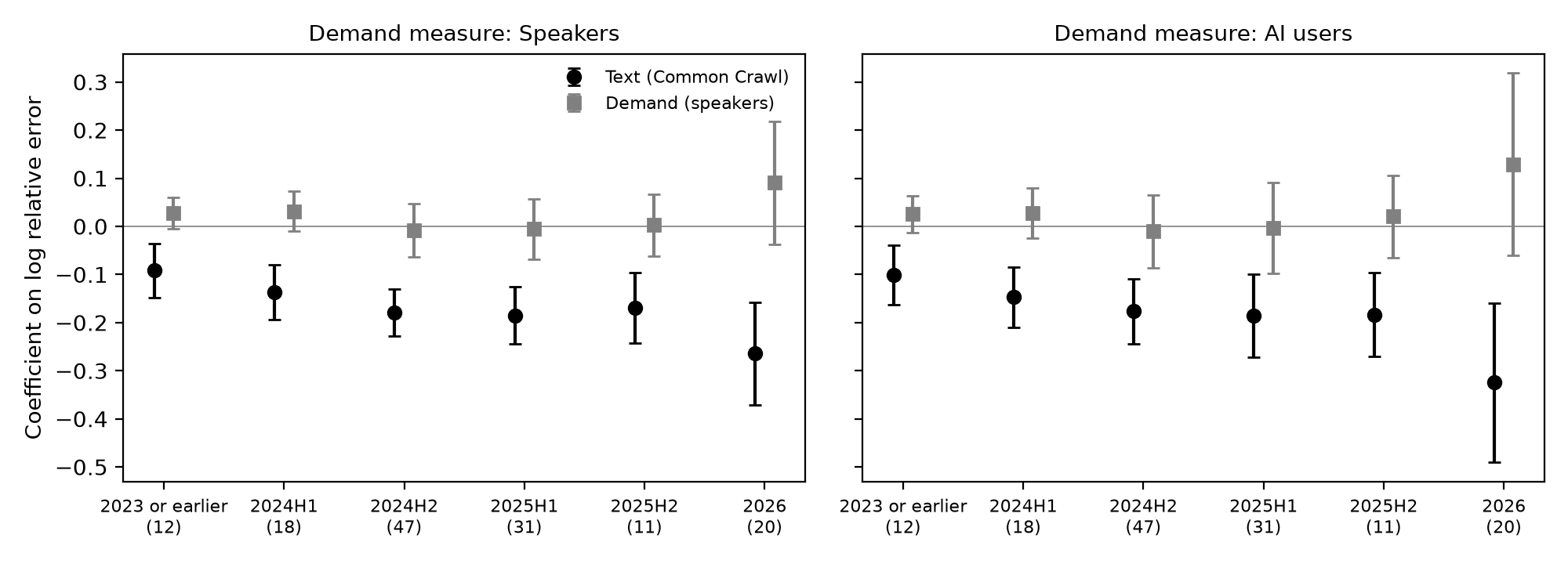}
\caption{Text and Demand Coefficients by Release Period (Global PIQA)}\label{fig:era}
\tabnote{Coefficients on standardized log Common Crawl share (text) and log demand interacted with half-year bins of model
release, with model fixed effects; number of models in parentheses; 95 percent confidence intervals from standard errors
clustered two-way by language and model.}
\end{figure}

Reasoning models, synthetic data and machine-translated training data spread in 2025 and could let labs target languages
more cheaply. Table~\ref{tab:era} adds to the horse race of Table~\mref{tab:main} in the paper interactions of demand and
text with three definitions of a new era: release in 2025 or later, release in July 2025 or later, and a linear trend in
release date. Demand interactions are close to zero or positive in every
sample, definition and demand measure; under demand pull they would be negative. The only negative and significant one,
for reasoning models in the AA index with speakers as the demand measure, is \eraAAreas{}, about a tenth of the text
effect, and it is not present with the other demand measures. Text interactions are negative, so the text gradient
steepens rather than flattens, but the steepening shrinks with controls for English accuracy, which rises across
releases and could make gaps in high-text languages close faster, and it is not significant among the seven developers
with models in both periods. Figure~\ref{fig:era} shows the coefficients by half-year of release.

\begin{table}[H]
\caption{Has the Direction Changed? Interactions with a New Era}\label{tab:era}
\centering\adjustbox{max width=\linewidth}{\begin{tabular}{lcccccc}
\toprule
 & \multicolumn{2}{c}{Speakers} & \multicolumn{2}{c}{AI users} & \multicolumn{2}{c}{Users 2019}\\
\cmidrule(lr){2-3}\cmidrule(lr){4-5}\cmidrule(lr){6-7}
Sample and definition of the new era & Demand $\times$ era & Text $\times$ era & Demand $\times$ era & Text $\times$ era & Demand $\times$ era & Text $\times$ era\\
\midrule
Global PIQA: released 2025 or later & $0.020$ & $-0.051^{**}$ & $0.039$ & $-0.071^{**}$ & $0.045$ & $-0.080^{**}$\\
 & {\footnotesize (0.025)} & {\footnotesize (0.027)} & {\footnotesize (0.037)} & {\footnotesize (0.036)} & {\footnotesize (0.039)} & {\footnotesize (0.039)}\\[1pt]
Global PIQA: released July 2025 or later & $0.056^{*}$ & $-0.066^{**}$ & $0.088^{**}$ & $-0.109^{***}$ & $0.092^{*}$ & $-0.119^{***}$\\
 & {\footnotesize (0.036)} & {\footnotesize (0.034)} & {\footnotesize (0.047)} & {\footnotesize (0.046)} & {\footnotesize (0.053)} & {\footnotesize (0.052)}\\[1pt]
Global PIQA: trend (per year) & $0.015$ & $-0.052^{***}$ & $0.028$ & $-0.066^{**}$ & $0.034$ & $-0.073^{***}$\\
 & {\footnotesize (0.021)} & {\footnotesize (0.018)} & {\footnotesize (0.031)} & {\footnotesize (0.028)} & {\footnotesize (0.033)} & {\footnotesize (0.031)}\\
\bottomrule
\end{tabular}}
\tabnote{Dependent variable: log relative error to English. Each row and pair of columns is a regression of log relative
error on standardized demand and text and their interactions with the era variable in the row, with model fixed effects
(benchmark-specific when pooled); the main effects are not shown. Era variables: indicators for release on or after the
date, or years since January 2024 (trend). Ceiling controls: interactions of demand and text with the model's
chance-corrected English accuracy. Developers in both eras: the seven developers with models released before and after
January 2025. AA index: models released from July 2024 to March 2026; ``reasoning'' as classified by AA. Standard errors
clustered two-way by language and model in parentheses; *** $p<0.01$, ** $p<0.05$, * $p<0.1$ from wild cluster restricted
bootstrap by language (499 replications).}
\end{table}

\subsection{The DeepSeek shock}
DeepSeek-R1, released on 20 January 2025 with a free app, raised AI use in Chinese abruptly in a market that the leading
US services do not serve. If demand steers capability, models released afterward should improve in Chinese relative to
other languages, especially those of Chinese developers. The specification regresses log
relative error on an indicator for Chinese times an indicator for release after the shock, with model and language fixed
effects and interactions of standardized text and speakers with the post-shock indicator, which absorb the change in
gradients across eras documented above. Chinese developers are Alibaba (including DAMO), DeepSeek, Moonshot, Shanghai AI
Lab and Z.ai. With a single treated language, inference uses placebo permutations: each other language in turn is
treated as if it had received the shock.

No estimate points to demand pull (Table~\ref{tab:ds}). In Global PIQA the Chinese interaction is positive, meaning that
Chinese improved less than other languages, and it is unremarkable among the placebos. For Chinese developers it is
between \dsCnLo{} and \dsCnHi{}. In the raw data, the mean log relative error of Chinese developers' models in Chinese
fell by less than their mean across all languages. The test is weak for two reasons: Chinese is a high-text language that all
developers had already optimized, which left little room for improvement, and with one treated language the placebo
distribution is wide enough that only large effects could be detected. OpenRouter token data begin in the second quarter of
2025, so they show the continued rise of demand for Chinese developers' models (from \dsShFirst{} to \dsShLast{} percent
of tokens) but not the jump at the shock itself.

\begin{table}[H]
\caption{The DeepSeek Shock: Chinese after January 2025}\label{tab:ds}
\centering{\small\adjustbox{max width=\linewidth}{\begin{tabular}{llcccc}
\toprule
Sample & Released from & All developers & Chinese developers & Other developers & Models after (Chinese)\\
\midrule
Global PIQA & April 2025 & 0.166 & $-$0.021 & 0.251 & 45 (14)\\
 & & {\footnotesize (0.067) [0.36]} & {\footnotesize (0.068) [0.91]} & {\footnotesize (0.078) [0.20]} & \\[1pt]
Global PIQA & February 2025 & 0.179 & 0.000 & 0.245 & 59 (16)\\
 & & {\footnotesize (0.062) [0.32]} & {\footnotesize (0.062) [1.00]} & {\footnotesize (0.068) [0.19]} & \\[1pt]
Global PIQA & July 2025 & 0.184 & $-$0.075 & 0.274 & 31 (8)\\
 & & {\footnotesize (0.080) [0.35]} & {\footnotesize (0.089) [0.67]} & {\footnotesize (0.085) [0.29]} & \\[1pt]
MMLU-ProX & April 2025 & 0.088 & 0.063 & 0.189 & 15 (12)\\
 & & {\footnotesize (0.043) [0.37]} & {\footnotesize (0.044) [0.56]} & {\footnotesize (0.093) [0.15]} & \\[1pt]
MMLU-ProX & February 2025 & 0.087 & 0.074 & 0.108 & 21 (13)\\
 & & {\footnotesize (0.043) [0.30]} & {\footnotesize (0.047) [0.52]} & {\footnotesize (0.057) [0.22]} & \\[1pt]
\bottomrule
\end{tabular}}}
\tabnote{Dependent variable: log relative error to English. Coefficient on Chinese times release on or after the date
shown, for all models and separately for Chinese and other developers. Model and language fixed effects; interactions of
standardized log Common Crawl share and log speakers with the post-shock indicator. Standard errors clustered by model in
parentheses; placebo $p$-values in brackets, the share of placebo estimates (each other language treated in turn) at
least as large in absolute value. MMLU-ProX scores no model released after June 2025, so the July 2025 cut is not
estimable there.}
\end{table}

\section{Exposure, Dose and Predictions}\label{app:dose}
This section reports the tests of Proposition~3 of the paper and the predictions of
Proposition~4. The propositions imply four predictions: (P1) in the adapter pairs, the gain in a target language rises
with the continued-pretraining dose relative to the language's text stock and not with the dose alone; (P2) the implied
exposure elasticity lies in the range of the cross-sectional and training-mix estimates; (P3) in disclosed training
mixes, training shares rise with web text and not with demand; (P4) a widely used model that trains on a government
corpus would gain $\delta\ln(1+H/cW_l)$ from its new human text. P1 to P3 were formulated after the absence of a dose
response in tokens was known, so they are tests of the model's consistency rather than blind tests. P1 holds in size
in every variant but is only marginally significant once Chinese replay cells are excluded (Table~\ref{tab:dose_rob});
P2 holds for small $c$, while for $c$ near one the pairs imply an elasticity about two and a half times the
cross-sectional one; P3 holds for AI users, and speakers have a small positive effect. P4 concerns events that have not
happened; Table~\ref{tab:pred} records it so that it can be tested when such a model appears.

\begin{table}[H]
\caption{Relative Dose: Robustness}\label{tab:dose_rob}
\centering{\small\adjustbox{max width=\linewidth}{\begin{tabular}{lcccccc}
\toprule
 & $\ln$ relative dose & $\delta$, $c=0.01$ & $\delta$, $c=0.3$ & Target & Language & Target\\
 & (with target indicator) & & & languages & clusters & cells\\
\midrule
Baseline & $-$0.044$^{**}$ & 0.048 & 0.098 & 11 & 99 & 61\\
 & {\footnotesize (0.015)} & {\footnotesize (0.010)} & {\footnotesize (0.022)} & & & \\[1pt]
Chinese as non-target & $-$0.045$^{*}$ & 0.049 & 0.099 & 10 & 99 & 46\\
 & {\footnotesize (0.022)} & {\footnotesize (0.011)} & {\footnotesize (0.022)} & & & \\[1pt]
Chinese dropped & $-$0.045$^{*}$ & 0.049 & 0.099 & 10 & 98 & 46\\
 & {\footnotesize (0.022)} & {\footnotesize (0.011)} & {\footnotesize (0.022)} & & & \\[1pt]
Chinese and Sailor2 Malay dropped & $-$0.052$^{*}$ & 0.050 & 0.113 & 9 & 98 & 42\\
 & {\footnotesize (0.029)} & {\footnotesize (0.013)} & {\footnotesize (0.031)} & & & \\[1pt]
Chinese dropped; dose in content units & $-$0.041 & 0.054 & 0.111 & 10 & 98 & 46\\
 & {\footnotesize (0.023)} & {\footnotesize (0.012)} & {\footnotesize (0.028)} & & & \\[1pt]
Chinese dropped; stock = Common Crawl share & $-$0.048$^{*}$ & 0.049 & 0.099 & 10 & 98 & 46\\
 & {\footnotesize (0.021)} & {\footnotesize (0.010)} & {\footnotesize (0.021)} & & & \\[1pt]
\bottomrule
\end{tabular}}}
\tabnote{Native Global PIQA pairs. Column 1: coefficient on the log relative dose $\ln(T/W_l)$, centered over target cells,
with the target indicator in the regression; columns 2 and 3: $\delta$ from the fit of $-\ln(1+T/cW_l)$. Chinese cells:
several adapters (SEA-LION v3, Poro 2, Llama-Krikri, Meltemi, Sailor2) include Chinese in continued pretraining as replay
data. Content units: tokens divided by the tokenizer premium of the base model's tokenizer from FLORES counts
\citep{petrov2023tokenizers}, using the closest available tokenizer (cl100k\_base for Llama 3.1, Qwen for Qwen2.5, mT5 for
Gemma 2, LLaMA for Mistral). Common Crawl share: the stock measured by the 2022 page share, rescaled to the median
FineWeb-2 stock of target languages. Pair and language fixed effects; standard errors clustered by language; stars from
wild cluster restricted bootstrap by language (999 replications). Dropping the Chinese cells, the main pair estimate is
\drMainNoZh{} (\drMainNoZhSe{}) against \drMainPub{} as published.}
\end{table}

\begin{table}[H]
\caption{Adapter Pairs: Gain and Relative Dose}\label{tab:dose}
\centering\adjustbox{max width=\linewidth}{\begin{tabular}{lccccc}
\toprule
Scale of base exposure $c$ & 0.01 & 0.03 & 0.1 & 0.3 & 1\\
\midrule
$\delta$ (slope on $-\ln(1+T/cW)$) & 0.048$^{***}$ & 0.059$^{***}$ & 0.076$^{***}$ & 0.098$^{***}$ & 0.138$^{**}$\\
 & {\footnotesize (0.010)} & {\footnotesize (0.013)} & {\footnotesize (0.016)} & {\footnotesize (0.022)} & {\footnotesize (0.035)}\\
$R^2$ & 0.672 & 0.672 & 0.672 & 0.671 & 0.669\\
Mean $\ln(1+T/cW)$, target cells & 4.42 & 3.42 & 2.43 & 1.67 & 1.00\\
\bottomrule
\end{tabular}}
\tabnote{Native Global PIQA items, base and instruction-tuned pairs. Dependent variable: change in log relative error from
the base model to the adapter. Regressor: $-\ln(1+T/cW_l)$ for target languages and zero otherwise, where $T$ is the
continued-pretraining tokens in the language (developer documentation) and $W_l$ the FineWeb-2 word count of the language;
$c$ scales the base model's unobserved exposure. Pair and language fixed effects; standard errors clustered by language;
stars from wild cluster bootstrap. With the target indicator included, $\ln T$ has a coefficient of \dsLnT{}
(\dsLnTse{}) and $\ln(T/W_l)$ of \dsLnRel{} (\dsLnRelSe{}).}
\end{table}

\begin{table}[H]
\caption{Do Training Shares Follow Text or Demand?}\label{tab:expo}
\centering\adjustbox{max width=\linewidth}{\begin{tabular}{lcccc}
\toprule
 & \multicolumn{2}{c}{Speakers} & \multicolumn{2}{c}{AI users}\\
\cmidrule(lr){2-3}\cmidrule(lr){4-5}
 & All lines & 20+ languages & All lines & 20+ languages\\
\midrule
Text: Common Crawl share (std. log) & 2.662$^{***}$ & 2.802$^{***}$ & 2.910$^{***}$ & 3.027$^{***}$\\
 & {\footnotesize (0.254)} & {\footnotesize (0.231)} & {\footnotesize (0.223)} & {\footnotesize (0.193)}\\[2pt]
Demand (std. log) & 0.218$^{*}$ & 0.220$^{**}$ & $-$0.036 & $-$0.001\\
 & {\footnotesize (0.110)} & {\footnotesize (0.127)} & {\footnotesize (0.078)} & {\footnotesize (0.078)}\\[2pt]
\midrule
Elasticity to web share & 0.878 & 0.924 & 0.942 & 0.980\\
Release lines & 23 & 6 & 23 & 6\\
Line--language cells & 309 & 265 & 299 & 256\\
\bottomrule
\end{tabular}}
\tabnote{Dependent variable: log share of the language in the release line's disclosed pretraining or continued-pretraining
mix (English excluded; instruction-tuning mixes excluded). Release-line fixed effects. Columns 2 and 4: lines whose mixes
cover 20 or more languages. Elasticity to web share: coefficient on the log Common Crawl share (not standardized) in the
same regression. Standard errors clustered two-way by language and line; stars from wild cluster bootstrap by language.}
\end{table}

\begin{table}[H]
\caption{Predicted Effects of Government Corpora if Adopted by a Widely Used Model}\label{tab:pred}
\centering{\footnotesize\adjustbox{max width=\linewidth}{\begin{tabular}{llrrcc}
\toprule
 & & & & \multicolumn{2}{c}{Predicted change in log relative error}\\
\cmidrule(lr){5-6}
Language & Corpora & Corpus (bn) & New text (bn) & All corpus text & New text only\\
\midrule
Sanskrit & {\footnotesize IndicCorp, Sangraha} & 1.5 & 1.3 & $-$0.42 to $-$0.53$^\dagger$ & $-$0.42 to $-$0.52$^\dagger$\\
Arabic & {\footnotesize ALLaM pretraining data, ArabicWeb24} & 568.0 & -- & $-$0.32 to $-$0.33 & --\\
Bodo & {\footnotesize IndicCorp, Sangraha} & 0.004 & $<$0.001 & $-$0.30 to $-$0.31 & $-$0.04 to $-$0.14$^\dagger$\\
Santali & {\footnotesize IndicCorp, Sangraha} & 0.004 & $<$0.001 & $-$0.29 to $-$0.30 & $-$0.07 to $-$0.16\\
Lao & {\footnotesize SEA-LION-Pile, SEA-PILE} & 0.9 & -- & $-$0.28 to $-$0.30 & --\\
Tamil & {\footnotesize IndicCorp, SEA-LION-Pile, SEA-PILE, Sangraha} & 17.8 & -- & $-$0.28 to $-$0.29 & --\\
\bottomrule
\end{tabular}}}
\tabnote{Corpus: latest release of each program corpus, human-written components only (machine-translated components
excluded), in billions of tokens or words as reported. New text: components from PDFs, books, speech transcripts or
other non-web sources, where the corpus documentation reports them (-- where it does not). Predicted change in log
relative error: $-\delta\ln(1+H/cW_l)$, from $c=\dsC{}$ with $\delta=\dsDelta{}$ to $c=\dsChi{}$ with $\delta=\dsDeltaHi{}$
(Table~\ref{tab:dose}). ``All corpus text'' assumes none of the corpus is already in the model's training data, an upper
bound for web-crawled corpora, which Proposition~4 predicts add nothing to models that crawl the web. $^\dagger$: the
ratio of the corpus (or of its new text) to the language's stock lies outside the range of relative doses observed in
the adapter pairs (\supLo{} to \supHi{}, Chinese replay cells excluded), so the prediction is an extrapolation.}
\end{table}

\section{Community Adaptation on Hugging Face}\label{app:hf}
This section reports the analysis in Section~\mref{sec:hf} of the paper. The sample consists of the text-generation
root repositories of \hfOrgs{} major developers that were created from July 2023 to October 2025, so that each has
twelve months of follow-up, and that have at least 50 derivatives in any language; derivatives are fine-tunes, adapters
and merges, and quantizations are excluded. \hfRel{} releases qualify. The languages are the \hfLangs{} languages that
have a Common Crawl share and a speaker count in the paper's covariates.

A derivative is targeted if three sources together name one to three non-English languages: the language field of its
model card, from which the codes aa, ab and ae are dropped because they are the first entries of the Hub's language
menu and appear as template defaults; the language tags of the training datasets its card lists, counting only datasets
tagged with one to three non-English languages; and English language names in the repository name. Derivatives whose author is the developer of their own root model, that is, the same Hub namespace,
with CohereForAI and CohereLabs and with THUDM and zai-org treated as one developer, are excluded throughout, both from
targeted derivatives and from all derivatives. They are a developer's own versions of its model, not adaptations, and
they carry a large share of downloads; \hfSelfN{} targeted derivatives are dropped. Of \hfDerivN{} language-model
derivatives, \hfTgtN{} are targeted, in \hfTgtLangs{} languages. The outcome is the number of distinct authors who publish
a targeted derivative of the release in the language within 365 days of the release; the sample has \hfLinks{}
derivative-language links.

Panel A of Table~\ref{tab:hf} regresses $\ln(1+\text{authors})$ on standardized text and demand with release fixed
effects, which absorb the popularity of a release and the rate at which its cohort tags languages. Demand enters with
about half the coefficient of text with either measure. Poisson pseudo-maximum likelihood on the count gives a larger
demand coefficient (\hfPpmlDem{} against \hfPpmlTxt{} for text with speakers); with AI users the text coefficient is
imprecise (\hfPpmlTxtAi{}, standard error \hfPpmlTxtAiSe{}). The demand coefficient is positive in each half-year
cohort of releases (\hfCohLo{} to \hfCohHi{} with speakers). Panel B tests whether a base model that is better in a
language attracts more adaptation to it. Base quality is minus the base model's log relative error in the language in
native Global PIQA items, standardized, available for \hfQrel{} releases. With release and language fixed effects,
neither its level nor its interactions with demand and text are distinguishable from zero.

Use of these derivatives is small. Targeted derivatives are \hfShare{} percent of language-model derivatives and receive \hfDlShare{} percent
of their downloads in the 30 days before the snapshot; their downloads equal \hfDlBase{} percent of those of the
\hfRel{} sample base releases. The median targeted derivative was downloaded \hfMedT{} times in those 30 days, against
\hfMedAll{} for all derivatives. Targeted derivatives are therefore used about as much as other derivatives; what is
small is their use relative to the base models they adapt. Self-derivatives must be excluded for this comparison: developers' own
instruction-tuned versions, Qwen's above all, are a small share of derivatives but carry a large share of downloads,
and counting them would understate the use of targeted derivatives relative to other derivatives.

Language tags are chosen by authors, so if larger communities tag more often, the demand coefficient overstates
targeting; and counts of authors measure effort rather than quality, since the paper's capability benchmarks do not
score these derivatives.

\begin{table}[H]
\caption{Community Adaptation of Open Models on Hugging Face}\label{tab:hf}
\centering\adjustbox{max width=\linewidth}{\begin{tabular}{lcccc}
\toprule
 & \multicolumn{2}{c}{Speakers} & \multicolumn{2}{c}{AI users}\\
\cmidrule(lr){2-3}\cmidrule(lr){4-5}
 & OLS & PPML & OLS & PPML\\
\midrule
\multicolumn{5}{l}{\textit{A. Release fixed effects}}\\
Text (std. log) & 0.084$^{***}$ & 0.772 & 0.074$^{***}$ & 0.265\\
 & {\footnotesize (0.019)} & {\footnotesize (0.223)} & {\footnotesize (0.018)} & {\footnotesize (0.350)}\\[2pt]
Demand (std. log) & 0.040$^{***}$ & 1.480 & 0.050$^{***}$ & 1.527\\
 & {\footnotesize (0.013)} & {\footnotesize (0.429)} & {\footnotesize (0.018)} & {\footnotesize (0.559)}\\[2pt]
Release--language cells & 19,932 & 19,932 & 17,952 & 17,952\\
\midrule\multicolumn{5}{l}{\textit{B. Release and language fixed effects; releases scored in Global PIQA}}\\
Base quality in the language & $-$0.019 &  & $-$0.019 & \\
 & {\footnotesize (0.024)} &  & {\footnotesize (0.024)} & \\[2pt]
Base quality $\times$ demand & 0.008 &  & 0.007 & \\
 & {\footnotesize (0.027)} &  & {\footnotesize (0.027)} & \\[2pt]
Base quality $\times$ text & $-$0.022 &  & $-$0.024 & \\
 & {\footnotesize (0.020)} &  & {\footnotesize (0.016)} & \\[2pt]
Release--language cells (releases) & 2,194 (29) &  & 2,165 (29) & \\
\bottomrule
\end{tabular}}
\tabnote{One observation per base release and language. Dependent variable: $\ln(1+\text{authors})$ in the OLS columns and
the number of authors in the PPML columns, where authors are distinct authors of derivatives targeted at the language
within 365 days of the release. Text: log Common Crawl share in 2022; demand: log speakers or log AI users weighted by
income; both standardized across languages. Panel A: release fixed effects. Panel B: release and language fixed
effects, releases scored in native Global PIQA items. OLS standard errors clustered two-way by language and release,
stars from wild cluster restricted bootstrap by language (499 replications); PPML standard errors clustered by language.}
\end{table}

\section{Who Adapts: Organizations and National Projects}\label{app:natl}
This section reports the analysis in Section~\mref{sec:natl} of the paper. The samples, outcomes, regressors, hazard
model and predictions were set out in a specification file (included in the replication package) before the estimates
were computed. The hazard with text $\times$ time in columns 2 and 4 of Table~\ref{tab:hazard} and the list in
Table~\ref{tab:national} were added afterwards and are exploratory and descriptive.

For each of the \ocAuth{} authors of targeted derivatives, the Hub's public organization endpoint returns a profile for
organizations and nothing for user accounts; \ocOrgs{} authors are organizations.

I coded the \ocN{} organizations that published a derivative of a major developer's base by hand, by type and by
headquarters country. Each is classified as public (government body, public research institute or university, including
student projects and courses), company, community (nonprofit or open-source collective) or unknown, on the basis of its
Hub display name and profile description and, for well-documented organizations, what is publicly known about it;
model cards and homepages were not consulted. Where these sources do not settle the type, as for joint
university--company laboratories, the code is unknown. Of the \ocN{} organizations, \ocPublic{} are public,
\ocCompany{} are companies, \ocCommunity{} are community organizations and \ocUnknown{} are unknown. Two of the
public organizations, the Technology Innovation Institute and Shanghai AI Laboratory's InternLM team, published
only versions of their own base models, which are not adaptations, so \pubOrgsN{} public organizations remain in the
analysis. Each row of the coding file records its basis.

\textit{Who adapts in the release--language panel.} Table~\ref{tab:layers} repeats Panel A of Table~\ref{tab:hf} with
authors split by account and organization type. Demand enters positively for organizations and for individuals, with a
smaller ratio to text for organizations (\lyOrgRatioSp{} with speakers) than for individuals (\lyUsrRatioSp{}). The comparison of public organizations with companies gives ratios of \lyPubRatioSp{} and \lyComRatioSp{} with
speakers and \lyPubRatioAi{} and \lyComRatioAi{} with AI users; the coefficients are small and the two groups cannot be
distinguished.

\textit{First adaptation.} Table~\ref{tab:hazard} reports the hazard of the first targeted derivative of a major
developer's base authored by an organization (columns 1--2) or a public organization (columns 3--4), by language and
half-year from 2023H2 to 2026H1. No language had such a derivative before 2023H2. Time is the half-year index minus its
mean. In the baseline specification the predicted negative demand $\times$ time interaction holds for all organizations; once text
$\times$ time is added the interaction with demand is close to zero and the decline is in text, the pattern that
dynamic selection on unobserved heterogeneity produces for every covariate.

\textit{Use.} Public organizations author \shPubDer{} percent of targeted derivatives and receive \shPubDl{} percent
of their downloads in the last 30 days; companies \shComDer{} and \shComDl{} percent; individuals \shUsrDer{} and
\shUsrDl{} percent. The 20 organizations in Table~\ref{tab:national} receive \pubTopTwentyShare{} percent of the
downloads of the \pubOrgsN{} public organizations.

\begin{table}[H]
\caption{Who Adapts: Authors by Account and Organization Type}\label{tab:layers}
\centering\adjustbox{max width=\linewidth}{\begin{tabular}{lcccc}
\toprule
 & Organizations & Individuals & Public & Companies\\
\midrule
\multicolumn{5}{l}{\textit{Demand measured by speakers}}\\
Text (std. log) & 0.030$^{***}$ & 0.071$^{***}$ & 0.009$^{***}$ & 0.008$^{***}$\\
 & {\footnotesize (0.008)} & {\footnotesize (0.016)} & {\footnotesize (0.002)} & {\footnotesize (0.003)}\\[2pt]
Demand (std. log) & 0.011$^{***}$ & 0.036$^{***}$ & 0.002$^{*}$ & 0.003$^{**}$\\
 & {\footnotesize (0.005)} & {\footnotesize (0.012)} & {\footnotesize (0.002)} & {\footnotesize (0.002)}\\[2pt]
Demand / text & 0.36 & 0.51 & 0.28 & 0.39\\
Share of cells with any author & 0.025 & 0.063 & 0.008 & 0.007\\[4pt]
\multicolumn{5}{l}{\textit{Demand measured by AI users weighted by income}}\\
Text (std. log) & 0.026$^{***}$ & 0.061$^{***}$ & 0.007$^{***}$ & 0.007$^{**}$\\
 & {\footnotesize (0.007)} & {\footnotesize (0.015)} & {\footnotesize (0.002)} & {\footnotesize (0.003)}\\[2pt]
Demand (std. log) & 0.016$^{***}$ & 0.045$^{***}$ & 0.004$^{**}$ & 0.005$^{***}$\\
 & {\footnotesize (0.007)} & {\footnotesize (0.016)} & {\footnotesize (0.002)} & {\footnotesize (0.002)}\\[2pt]
Demand / text & 0.60 & 0.73 & 0.63 & 0.71\\
Share of cells with any author & 0.027 & 0.069 & 0.009 & 0.008\\[4pt]
\bottomrule
\end{tabular}}
\tabnote{As Panel A of Table~\ref{tab:hf}, with the dependent variable $\ln(1+\text{authors})$ computed separately for
organization accounts, individual accounts, public organizations and companies. OLS with release fixed effects;
standard errors clustered two-way by language and release; stars from wild cluster restricted bootstrap by language
(499 replications).}
\end{table}

\begin{table}[H]
\caption{First Adaptation of a Language by an Organization}\label{tab:hazard}
\centering\adjustbox{max width=\linewidth}{\begin{tabular}{lcccc}
\toprule
 & \multicolumn{2}{c}{All organizations} & \multicolumn{2}{c}{Public organizations}\\
\cmidrule(lr){2-3}\cmidrule(lr){4-5}
 & Baseline & Exploratory & Baseline & Exploratory\\
 & (1) & (2) & (3) & (4)\\
\midrule
\multicolumn{5}{l}{\textit{Demand measured by speakers}}\\
Text & 0.686$^{***}$ & 0.746$^{***}$ & 0.962$^{***}$ & 1.072$^{***}$\\
 & {\footnotesize (0.199)} & {\footnotesize (0.195)} & {\footnotesize (0.218)} & {\footnotesize (0.213)}\\[2pt]
Demand & 0.475$^{**}$ & 0.373$^{*}$ & 0.193 & 0.091\\
 & {\footnotesize (0.218)} & {\footnotesize (0.212)} & {\footnotesize (0.226)} & {\footnotesize (0.202)}\\[2pt]
Demand $\times$ time & $-$0.207$^{***}$ & $-$0.038 & $-$0.113 & 0.029\\
 & {\footnotesize (0.063)} & {\footnotesize (0.114)} & {\footnotesize (0.076)} & {\footnotesize (0.137)}\\[2pt]
Text $\times$ time &  & $-$0.249$^{***}$ &  & $-$0.188$^{*}$\\
 &  & {\footnotesize (0.095)} &  & {\footnotesize (0.104)}\\[2pt]
Languages / events & 151 / 78 & 151 / 78 & 151 / 52 & 151 / 52\\[4pt]
\multicolumn{5}{l}{\textit{Demand measured by AI users weighted by income}}\\
Text & 0.651$^{***}$ & 0.777$^{***}$ & 0.789$^{**}$ & 0.971$^{**}$\\
 & {\footnotesize (0.244)} & {\footnotesize (0.263)} & {\footnotesize (0.319)} & {\footnotesize (0.382)}\\[2pt]
Demand & 0.295 & 0.136 & 0.299 & 0.119\\
 & {\footnotesize (0.298)} & {\footnotesize (0.318)} & {\footnotesize (0.406)} & {\footnotesize (0.446)}\\[2pt]
Demand $\times$ time & $-$0.241$^{***}$ & $-$0.043 & $-$0.133 & 0.077\\
 & {\footnotesize (0.085)} & {\footnotesize (0.201)} & {\footnotesize (0.094)} & {\footnotesize (0.267)}\\[2pt]
Text $\times$ time &  & $-$0.262 &  & $-$0.236\\
 &  & {\footnotesize (0.183)} &  & {\footnotesize (0.226)}\\[2pt]
Languages / events & 136 / 75 & 136 / 75 & 136 / 50 & 136 / 50\\[4pt]
\bottomrule
\end{tabular}}
\tabnote{Discrete-time hazard (complementary log-log) of the first targeted derivative of a major developer's base
authored by an organization (columns 1--2) or a public organization (columns 3--4); one observation per language and
half-year at risk, 2023H2--2026H1; half-year fixed effects. Text and demand standardized across languages; time is the
half-year index minus its mean. Columns 1 and 3: baseline specification; columns 2 and 4 add text $\times$ time and are exploratory. Standard errors clustered by language.}
\end{table}

\begin{table}[H]
\caption{Public Organizations Adapting Open Models}\label{tab:national}
\centering\adjustbox{max width=\linewidth}{\begin{tabular}{llllrr}
\toprule
Organization & Country & Languages & Base & Derivatives & Downloads (30 days)\\
\midrule
tokyotech-llm & JP & jpn & Llama, Qwen & 35 & 15,124\\
OpenMOSS & CN & zho & Qwen, Other & 6 & 6,891\\
Nasjonalbiblioteket AI Lab & NO & nor & Gemma, Llama & 15 & 6,193\\
HiTZ zentroa & ES & spa, eus, cat & Llama, Qwen & 29 & 5,348\\
FreedomAI & CN & zho & Qwen, Llama & 13 & 4,107\\
SWAP Research Group@UNIBA & IT & ita, lat, spa & Llama & 13 & 3,776\\
HKUST Audio & HK & zho & Llama & 7 & 3,304\\
Conversational AI (CoAI) group from Tsinghua ... & CN & zho & Qwen & 6 & 2,897\\
Applied-Innovation-Center & EG & ara & Qwen & 3 & 2,326\\
SNUH Healthcare AI Research Institute & KR & kor & Qwen & 4 & 2,221\\
AI Sweden Model Hub & SE & dan, swe & Llama, Other & 3 & 1,805\\
Institute of Smart Systems and Artificial Int... & KZ & kaz & Qwen, Gemma & 6 & 1,677\\
TartuNLP & EE & est, ukr, liv & Llama, Other & 23 & 1,674\\
LatamGPT & CL & por & Llama & 1 & 1,641\\
MLP-LAB & KR & kor & Llama & 1 & 1,634\\
GPLSI UA & ES & cat, spa & Other, Llama & 14 & 1,543\\
USTC-KnowledgeComputingLab & CN & zho & Qwen & 2 & 1,521\\
NLP \& AI - Korea University & KR & kor & Other, Qwen & 2 & 1,503\\
Yildiz Technical University Computer Engineer... & TR & tur & Llama & 3 & 1,289\\
MBZUAI-IFM Paris Lab & FR & ara & Gemma & 3 & 1,125\\
\bottomrule
\end{tabular}}
\tabnote{The 20 public organizations with the most downloads of their targeted derivatives in the 30 days before the
snapshot. Languages: the three most frequent targets; base: the developers of the bases most often adapted (Other:
bases outside Llama, Qwen, Gemma, Mistral and DeepSeek). Country: headquarters; organization type and country coded by
hand from Hub names and profiles.}
\end{table}

\section{Demand Estimates Used in the Welfare Calculations}\label{app:blp}
The welfare calculations in Section~\mref{sec:calib} of the paper take willingness to pay for quality from the demand
model of \citet{companion2026worth}. This section reports the specification and the estimates used, so that the
calculations can be checked without that paper.

\textit{Data and units.} A market is an ISO week on OpenRouter, a platform that routes requests to hundreds of language
models; the sample has \blpN{} product-weeks in \blpT{} weeks (12 February 2024 to 12 October 2026) and \blpProducts{}
products. A product is a model, with its free tier as a separate product. Quantities are tokens processed, from archived
captures of OpenRouter's public rankings pages and its public data API. Market size is twice the platform's weekly
tokens, so the outside option, which also absorbs models without Artificial Analysis characteristics, has a share of
at least one half (0.57 on average). The price is the model's list price in dollars per million
tokens, blended at three input tokens per output token, and zero for free tiers. Quality is the Artificial Analysis
Intelligence Index, in units of 10 points.

\textit{Specification.} The utility of user $i$ from product $j$ in week $t$ is
\begin{equation}
u_{ijt}=-\alpha p_{jt}+\beta' w_{jt}+\xi_j+\tau_t+\sigma\nu_i x_j+\Delta\xi_{jt}+\varepsilon_{ijt},
\end{equation}
where $w_{jt}$ collects time-varying characteristics (log of one plus weeks since release, log output speed and log
latency), $\xi_j$ and $\tau_t$ are product and week fixed effects, $x_j$ is the Intelligence Index, $\nu_i$ is a standard
normal taste shock and $\varepsilon_{ijt}$ is type-I extreme value. The model is estimated by two-step GMM with 300
Halton draws. Price is treated as predetermined conditional on the product and week effects, because the companion
paper finds within-product price instruments unstable; the variance $\sigma$ is identified by instruments built from
the characteristics of rival products (differentiation instruments, sums of rivals' characteristics, and cost
shifters: log parameter count and the number of the creator's other products), reduced to principal components.
Standard errors are clustered by product. In a second step the estimated product effects are projected on
time-invariant characteristics with creator fixed effects, weighted by product-weeks; the coefficient on the index is
the mean taste for quality. A variant with a log-normal taste for the index gives a price coefficient of
$-$\blpLogAlpha{} (standard error \blpLogAlphaSe{}) and a mean taste of \blpIdxMean{} per 10 points.

\textit{Willingness to pay.} Willingness to pay per index point is mean taste divided by the price coefficient of the
same specification and by 10. The projection gives \$\blpWtpLo{} per million tokens and the log-normal variant \$\blpWtpHi{}; the paper uses this
range, and its Monte Carlo draws the price coefficient and mean taste from their estimated sampling distributions. The
estimate describes API users on one platform, who are richer and more technical than the typical speaker of a
low-resource language; the paper therefore also reports income-adjusted values.

\begin{table}[H]
\caption{Demand for Language-Model APIs: Estimates Used in the Paper}\label{tab:blp}
\centering\adjustbox{max width=\linewidth}{\begin{tabular}{lc}
\toprule
 & Estimate (standard error)\\
\midrule
\multicolumn{2}{l}{\textit{A. Demand (product and week fixed effects)}}\\
Price (\$ per million tokens) & $-$0.186 (0.076)\\
Age (log of 1 + weeks since release) & 0.286 (0.066)\\
Output speed (log tokens per second) & 0.045 (0.031)\\
Latency (log seconds to first token) & 0.048 (0.040)\\
Standard deviation of taste for the index (per 10 points) & 1.81 (0.42)\\
\multicolumn{2}{l}{\textit{B. Product fixed effects on characteristics}}\\
Intelligence Index (per 10 points) & 1.153 (0.288)\\
Context window (log) & 0.596 (0.143)\\
Open weights & 0.156 (0.455)\\
Reasoning model & $-$0.435 (0.964)\\
Free tier & $-$1.279 (0.296)\\
\midrule
Product-weeks / weeks / products & 15,390 / 138 / 448\\
$R^2$ of the projection (Panel B) & 0.37\\
\multicolumn{2}{l}{\textit{C. Willingness to pay per index point (\$ per million tokens)}}\\
Mean taste from Panel B $/$ price coefficient & 0.621\\
Log-normal variant: mean taste $/$ its price coefficient & 1.43\\
\bottomrule
\end{tabular}}
\tabnote{Random-coefficients logit of weekly OpenRouter token shares (\citealp{companion2026worth}, main
specification). Panel A: coefficients on time-varying characteristics with product and week fixed effects, and the
standard deviation of the random taste for the index; standard errors clustered by product. Panel B: weighted least
squares of the estimated product effects on characteristics with creator fixed effects; heteroskedasticity-robust
standard errors. Panel C: willingness to pay per index point used in Section~\mref{sec:calib} of the paper.}
\end{table}

\section{Data Sources and Construction}\label{app:data}

Table~\ref{tab:sources} lists the sources. Five steps in the construction need explanation.

\textit{Model scores.} AA scores come from the daily archive of the AA website and API; for each model I use the most
recent snapshot with all 16 language scores, and check that the 24 models whose scores were revised give the same
results when dropped. External benchmark scores come from the authors' tables and files. Language varieties are
mapped to ISO 639-3 codes and folded into the macrolanguage codes used by Common Crawl's language detector (for
example, Egyptian and Moroccan Arabic into Arabic) except in the Wikipedia analysis, which keeps individual languages.
Models whose English accuracy is less than 30 percent of the way from chance to perfect are dropped, which removes
instruction-tuned checkpoints that fail the output format.

\textit{Text.} Common Crawl shares are averages over the crawls of a year of the share of pages whose primary
language is the given language. Wikipedia counts are content pages created through December 2022 (or 2015 for the
predetermined measure) by registered bots and by people, from the Wikimedia REST API; two known campaigns, in
Egyptian Arabic and Minangkabau, were run from accounts not flagged as bots and are recorded as human, which affects
neither estimation sample. Corpus sizes are document counts from dataset cards and papers.

\textit{Demand.} Country-level measures are mapped to languages with CLDR's estimates of the share of each territory's
population that speaks each language, including second-language speakers, so a country's AI use is attributed to all
languages its residents speak in proportion to those shares. Chat-log counts use the language labels assigned by the
dataset providers.

\textit{Declared languages and training data.} For each release line I record the languages its developer lists as
supported, trained on or evaluated in, with the source document and a short quotation, and code which corpora the
documentation lists as training sources. Lines whose documentation gives only a count of languages are excluded from
the targeting analysis.

\textit{Hugging Face.} Model metadata, parent-child links and downloads come from the public hub-stats snapshot of the
Hub's model metadata (revision of 6 November 2026); lineage follows the base-model field of model cards, and each
derivative is assigned to its root. Dataset language tags were fetched one dataset at a time from the Hub's public
API, through a public mirror of that API (hf-mirror.com), which returns the same metadata. Of the \hfNeed{} datasets
linked by derivatives of the sample releases, \hfGot{} (\hfCovPct{} percent) were retrieved: \hfOk{} returned their
metadata, \hfGated{} returned an authorization error, which the Hub gives for private and some removed datasets, and
\hfGone{} were not found. No dataset terms were accepted and only
dataset identifiers and language tags are stored. Account types and the public profiles of organizations come from the
Hub's organization endpoint through the same mirror; for user accounts only the account name is stored.

\textit{Data availability and replication.} The replication package that accompanies this paper contains all code, a master script that runs it
in order, and every derived language-level variable; its README maps each table, figure and number in the paper to the
script that produces it. Three groups of data are treated differently. (i) Artificial Analysis scores cannot be
redistributed, nor can files that contain them; they can be re-collected from the Internet Archive's captures of the
AA website and API, and the README lists the capture source and the scripts that rebuild the panel. (ii) Public data are
included as derived files or fetched by script: the benchmark results published by the authors of Global PIQA,
MMLU-ProX, Belebele and M-GATE; Common Crawl language statistics; Wikimedia page counts; CLDR speaker shares; World Bank
indicators; the Anthropic Economic Index and the Microsoft AI Diffusion Report; and the vote columns of LMArena's
arena-human-preference-140k (CC BY 4.0). No conversation text is stored: WildChat and LMArena enter only as counts by
language or as votes. (iii) The OpenRouter token panel and the demand estimates come from \citet{companion2026worth} (Appendix~\ref{app:blp}),
built from Internet Archive captures of OpenRouter's public pages and its public API. Developers' declarations of
supported languages and training data are recorded with the source document and the quoted passage used for coding.

\begin{table}[H]
\caption{Data Sources}\label{tab:sources}
\centering{\footnotesize\adjustbox{max width=\linewidth}{\begin{tabular}{p{3.6cm}p{5.2cm}p{2.6cm}p{3.2cm}}
\toprule
Source & Used for & Access & Replication package\\
\midrule
Artificial Analysis & Multilingual index scores, Intelligence Index, release dates & Archived website and API snapshots (Internet Archive) & Code and snapshot index only; terms do not allow redistribution\\
Global PIQA & Native and translated scores, 2022--2026 models & Authors' public results files & Derived panel\\
MMLU-ProX, Belebele, M-GATE & Per-language scores & Published paper tables & Derived panel\\
Epoch AI Benchmarking Hub & Benchmark frontiers (Appendix~\ref{app:tasks}) & Public download & Derived panel\\
Common Crawl statistics & Language page shares, 2018--2025 & Public statistics & Derived variables\\
Wikimedia REST API & Content pages by bots and people & Public API & Derived variables\\
Corpus dataset cards and papers & Per-language sizes and release dates of open and government corpora & Public & Derived table\\
Unicode CLDR v45, World Bank WDI & Speaker shares, population, income, internet use & Public & Derived variables\\
Anthropic Economic Index; Microsoft AI Diffusion Report & AI use by country & Public data and reports & Derived variables\\
WildChat, LMArena & Conversations by language & Public datasets (counts only) & Counts by language\\
OpenRouter & Token shares by model and category & Archived pages and public data API & Via \citet{companion2026worth}; estimates in Appendix~\ref{app:blp}\\
Model cards and technical reports & Declared languages, training corpora & Public documents & Coded table with sources\\
Hugging Face Hub & Lineage, language tags and downloads of open-model derivatives (Appendix~\ref{app:hf}) & hub-stats snapshot (6 Nov 2026); public dataset API & Derived release--language counts\\
\bottomrule
\end{tabular}}}
\end{table}

\ifdefined\CombinedBuild\else
\singlespacing
{\small
\bibliographystyle{aer}
\bibliography{references}
}
\end{document}
\fi

\end{document}